\documentclass[11pt,a4paper]{article}
\usepackage[utf8]{inputenc}
\usepackage[T1]{fontenc}
\usepackage[english]{babel}
\usepackage{amsmath,amssymb,amsthm}
\usepackage{booktabs}
\usepackage{xcolor}
\usepackage{enumitem}
\usepackage{longtable}
\usepackage[margin=2.6cm]{geometry}
\usepackage{graphicx}
\usepackage{tikz}
\usetikzlibrary{arrows.meta,positioning,calc,fit,backgrounds}
\usepackage{hyperref}
\usepackage{natbib}
\usepackage{orcidlink}
\newcommand{\carola}{\textcolor{black}}

\allowdisplaybreaks
\theoremstyle{plain}
\newtheorem{theorem}{Theorem}
\newtheorem{definition}{Definition}
\newtheorem{proposition}{Proposition}

\newtheorem{example}{Example}
\newtheorem{lemma}{Lemma}
\newtheorem*{lemA}{Lemma A}
\newtheorem*{lemB}{Lemma B}
\newtheorem*{lemC}{Lemma C}
\theoremstyle{remark}
\newtheorem{remark}{Remark}

\newcommand{\E}{\mathbb{E}}
\newcommand{\pr}{\mathbb{P}}
\newcommand{\FD}{\mathrm{FD}}
\newcommand{\PD}{\mathrm{PD}}
\newcommand{\dd}{\,\mathrm{d}}

\newcommand{\cS}{\mathcal S}

\newcommand{\supp}{Appendix}
\usepackage{comment}

\title{Phylogenetic diversity underestimates the loss of feature diversity, even when extinctions are correlated}

\author{Carola Sophia Heinzel$^{a, \orcidlink{0009-0000-9042-949X} }$ and Mike Steel$^{b, \orcidlink{0000-0001-7015-4644}}$ \\
\small$^{a}$   Department of Mathematical Stochastics, University of Freiburg, Freiburg, Germany \\
        \small$^{b}$ Biomathematics Research Centre, University of Canterbury, Christchurch, New Zealand  \\
       \tt{carola.heinzel@stochastik.uni-freiburg.de, mike.steel@canterbury.ac.nz} \\
}

\begin{document}
\maketitle

\begin{abstract}

In conservation biology, the potential loss of biodiversity due to rapid extinction events in the near future is a topical issue. Biodiversity can be measured in various ways, including phylogenetic diversity (how much of the `tree of life' will survive), feature diversity (what proportion of traits will be retained) and, more simply, species richness (what proportion of species will survive). Earlier work derived analytical results to describe the expected relationship between these three measures on fixed phylogenetic trees and random (birth--death) trees. However, these approaches assumed that the extinctions of the species are (stochastically) independent events (the `field-of-bullets' model). In this paper, we investigate the relationship between the proportions of surviving feature diversity and surviving phylogenetic diversity, both on fixed and random (birth--death) trees. For random trees, we {formally establish a suggested}  inequality between these two proportions, and extend this result to models that allow correlation between extinction events. Specifically, we investigate the impact of `extinction cascades' where the extinction of any species $x$ can alter the extinction probabilities of other species according to how close they are to $x$ in an underlying phylogenetic tree. One consequence of our results for conservation biology is that the expected proportion of phylogenetic diversity lost in an extinction event is likely to underestimate the expected proportion of feature diversity lost, both in field-of-bullets models and in their extension to extinction cascades.

\end{abstract}

\section{Introduction}\label{sec:intro}

Conservation biology seeks to preserve biodiversity, but biodiversity can be measured in several ways. The simplest measure is \emph{species richness}, the number of species. \emph{Phylogenetic diversity} (PD) weights species by their evolutionary distinctiveness: the PD of a set of species is the total length of the branches of the phylogenetic tree that connect them to the root \citep{faith1992}. \emph{Feature diversity} (FD) counts the biological features, or traits, represented in the set of species. Features are a quantity of interest, since they underlie ecosystem function and evolutionary potential, but they are hard to observe. PD, by contrast, can be readily computed from a phylogeny that has branch lengths. Conservation practice therefore often uses PD as a proxy for FD, a step that has been called the ``phylogenetic gambit'' \carola{\citep{mazel2018}}: the bet that protecting evolutionary history protects features. Whether the bet pays off is {both} an empirical \carola{\citep{mazel2018,owen2019}} and a theoretical question \citep{wicke2021,overwater2023}.

A natural way to study the question theoretically is to model the generation of features along the tree and the loss of species at the present, and to compare the expected fraction of PD that survives an extinction event with the expected fraction of FD. On a fixed tree, and for species that go extinct independently of each other with the same probability (the \emph{field-of-bullets} model of \citealp{raup1993} and \citealp{nee1997}), both fractions are explicit \citep{faller2008,overwater2023}. On random trees generated by a birth--death process, \citet{mooers2012} and \citet{lambert2013} computed the expected retained fraction of PD, and \citet{overwater2023} computed the expected retained fraction of FD under a model of feature gain and loss, in which new features arise along lineages at a constant rate and each existing feature is lost at a constant rate. \carola{The exact formula and its graphs in the latter work suggested a clean inequality:} on birth--death trees, the retained fraction of FD is systematically smaller than that of PD, so that the loss of PD underestimates the loss of FD. The inequality was {suggested} but not proved. \citet{steel2025neutral} states it as an open problem.

All of this work is based on the strong assumption that species go extinct independently. However, extinction risk is phylogenetically clustered \citep{purvis2000}, and part of this clustering is mechanistic: close relatives share physiology, habitat and enemies, so that a threat which removes one species is likely to threaten its relatives. Disease ecology supports this mechanism: \citet{gilbert2007} found that the probability that a \carola{fungal} pathogen infects two plant species decreases continuously with their phylogenetic distance, and \citet{parker2015} showed that disease pressure on a species is best predicted by the abundance of \carola{all species in the community, weighted} by their phylogenetic distance to it.  Phylogenetic-distance-dependent mortality has also been documented in forest seedlings \citep{webb2006,liu2012}, and \citet{rezende2007} showed that phylogenetic signal in mutualistic networks causes simulated extinctions to trigger coextinction cascades of related species (see also \citealp{veron2018}, who found only a weak effect of phylogenetic signal on the expected loss of PD). In the theoretical literature, correlated extinction has so far been treated through \emph{phylogenetically patterned} extinction risks, where extinction risks are clustered in the phylogeny, but the fate of a species depends only on its own traits, abundance or threat status and not on the extinction of other species \citep{heard2000,purvis2000,parhar2011,maliet2018}. Models in which rates depend on the phylogenetic distance between species have been proposed for diversification rather than for extinction at the present \citep{qin2024}.

\carola{\citet{steel2025neutral} also asked how the losses of PD and FD compare when the extinction of one species can trigger the extinction of others.} In this paper we introduce an \emph{extinction cascade} model that abstracts the empirical findings into a single response function. Every extant species has an initial extinction rate. When a species $x$ dies, the rate of every other species $y$ is multiplied by $f(d(x,y))$, where $d(x,y)$ is the phylogenetic distance between $x$ and $y$. A \emph{catalyst} is a response function $f=f(d)$ that is non-increasing in $d$ and with $f(d)\ge1$. Thus the death of a species raises the risk of its relatives, the more so the closer they are. The field-of-bullets is the case $f\equiv1$. Theorem~\ref{thm:contagion} states that under every catalyst, on birth--death trees and for equal or i.i.d.\ initial rates, the retained fraction of feature diversity is at most the retained fraction of phylogenetic diversity, \carola{and it is strictly smaller whenever the extinction rate of a species stays finite when all other species have died.} The field-of-bullets form of {this inequality,  suggested by results in  \citet{overwater2023},} is the special case $f\equiv1$ {(Theorem~\ref{thm:contagion}(i))}. We also show that the gap between the two fractions increases with the rate at which features are lost (Proposition~\ref{prop:mono}), which was known only in a special case. The proof {of the stronger and more general Theorem~\ref{thm:contagion}(ii) is more complex and provided in the \supp.} 

Three further results put Theorem~\ref{thm:contagion} into perspective. First, the hypothesis on the initial rates cannot be dropped: if the rates depend on the tree in such a way that species in large clades (groups of many closely related species that share a recent common ancestor) are safe, feature diversity can be retained better than phylogenetic diversity, even without any catalysis (Section~\ref{sec:rates}). Second, species richness fits into the same framework as the diversity unit of age zero, which gives the ordering $\varphi^f_{SR}\le\varphi^f_{PD}$ under every catalyst $f$\carola{, strict under the same condition $\Pi_0<\infty$, and shows} that FD interpolates between species richness and PD as the feature loss rate varies \carola{(Section~\ref{sec:sr})}. Third, the inequality is a statement about random trees: on a fixed tree it can fail.

\carola{Section~\ref{sec:model} sets up the model and Section~\ref{sec:results} states the results in the order just described. Section~\ref{sec:proofs} contains the proofs that do not rely on Theorem~\ref{thm:contagion}(ii). That theorem, and the results on species richness that depend on it, are proved in the \supp.}

\section{Model and notation}\label{sec:model}

Throughout, time runs forward from the origin of a clade at time $0$ to the present at time $t_0$. We first describe the random tree, then the features evolving on it, then the two extinction models on its leaves, and finally the quantities we compare. \carola{The main notation is summarised in Table~\ref{tab:notation}.}

\subsection{The tree}\label{sec:tree}

The phylogeny is generated by a linear birth--death process with speciation rate $\lambda$ and extinction rate $\mu$, {with} $\lambda>\mu\ge0$, started from one lineage at time $0$ and conditioned on survival to time $t_0$. We write $T_{t_0}$ for the \emph{reconstructed} tree, that is, the tree spanned by the lineages with descendants at time $t_0$, and $L_{t_0}$ for its leaves, the extant species at time $t_0$. For $\mu=0$ this is the Yule tree. The reconstructed tree is ultrametric: every leaf is at distance $t_0$ from the root. For two leaves $x,y$ let $d(x,y)$ be the time distance between them {in $T_{t_0}$, which is } twice the height above the present of their most recent common ancestor.

We use the representation of $T_{t_0}$ as a \emph{coalescent point process} \citep{lambert2010,lambert2013b,lambert2013}: ordering the leaves from left to right as $1,\dots,n$, the heights $H_2,\dots,H_n$ of the most recent common ancestors of consecutive leaves are i.i.d.\ with
\begin{equation}\label{eq:W}
\pr(H\ge z)=\frac1{W(z)},\qquad W(z)=1+\frac{\lambda}{\lambda-\mu}\bigl(e^{(\lambda-\mu)z}-1\bigr),
\end{equation}
stopped at the first $H_i\ge t_0$, and with $d(x,y)=2\max(H_{x+1},\dots,H_y)$ for $x<y$. The proof of Theorem~\ref{thm:contagion}(ii) uses an extension of this representation without the stopping rule. It is defined in the \supp\ \carola{(Definition~\ref{S:def:mcpp}) and described in Section~\ref{sec:results1}.}

A \emph{clade} is the set of leaves descending from one lineage. A clade of \emph{age} $\tau$ is the clade of a lineage alive at time $t_0-\tau$ (i.e.\ at height $\tau$ above the present). The number of leaves of such a clade is the number $N^\mu_\tau$ of individuals at time $\tau$ in a birth--death process with rates $(\lambda,\mu)$ started from one individual, and the clade is \emph{alive} if $N^\mu_\tau\ge1$.

\subsection{Feature diversity and phylogenetic diversity}\label{sec:features}

Features evolve on the tree by the feature gain--loss process of \citet{overwater2023}: along every lineage, new features arise at rate $r$ and each existing feature is lost at rate $\nu$, independently of each other and of the tree. A feature is carried by a leaf if it arose on an ancestor of the leaf and was not lost on the path from its origin to the leaf.

For a set $S$ of leaves, the \emph{feature diversity} $\FD(S)$ is the number of features carried by at least one leaf of $S$, and the \emph{phylogenetic diversity} $\PD(S)$ is the total length of the branches connecting $S$ to the root:
\[
\FD(S)=\#\{\text{features carried by at least one leaf of }S\},\qquad
\PD(S)=\PD(S,T)=\sum_{e\in T(S)}\ell(e),
\]
where $T(S)$ is the subtree of $T$ connecting $S$ to the root and $\ell(e)$ is the length of the edge $e$. Phylogenetic diversity is the special case of feature diversity without loss: for $\nu=0$ the number of features carried by at least one leaf of $S$ is, conditional on the tree \carola{and if no features are present at the root}, Poisson with mean $r\cdot\PD(S)$ \citep{overwater2023}.

The lineages that carry a given feature form themselves a birth--death process with rates $(\lambda,\mu+\nu)$, since for the count of carriers the loss of the feature on a lineage is indistinguishable from the extinction of that lineage \citep{overwater2023}. This is the reason why FD and PD can be treated in one framework: a \emph{diversity unit} is either a feature (death rate $\theta=\mu+\nu$ for its carriers) or a point on a branch\carola{, which we call a \emph{branch point}} (death rate $\theta=\mu$ for its clade), and a unit born at time $t_0-\tau$ has \emph{age} $\tau$.

\subsection{Extinction at the present}\label{sec:ec}

A mass extinction removes some of the extant species. It takes place at the present, on the leaves of the tree $T_{t_0}$, and the tree itself is frozen while it happens: there is no further speciation, and the distances $d(x,y)$ between species do not change. Two time scales therefore have to be kept apart. The age $t_0$ of the tree measures evolutionary time from the origin of the clade to the present, and in our results it tends to infinity. In the field-of-bullets models the extinction event is instantaneous and is described by survival probabilities alone, so no further time variable is needed. An extinction cascade, in contrast, is a dynamic process on the leaves that starts at the present and runs for a duration $t\ge0$, measured on its own clock with $t=0$ at the present.
We write $S_t(T_{t_0})\subseteq L_{t_0}$ for the set of species that survive a cascade of duration $t$ on the tree $T_{t_0}$, and $S(T_{t_0})\subseteq L_{t_0}$ for the survivors under a field-of-bullets model.

\paragraph{Field-of-bullets models} In the \emph{(generalised) field-of-bullets model}, each species $x$ independently survives an extinction event at the present with probability $s_x = 1-\epsilon_x \in [0,1]$. The special case where $s_x$ is the same for all species $x$ is called the {\em simple field-of-bullets model}. These models date back to \citet{raup1993,nee1997} and \citet{faller2008}.

\begin{figure}[h]
\centering
\includegraphics[width=14cm]{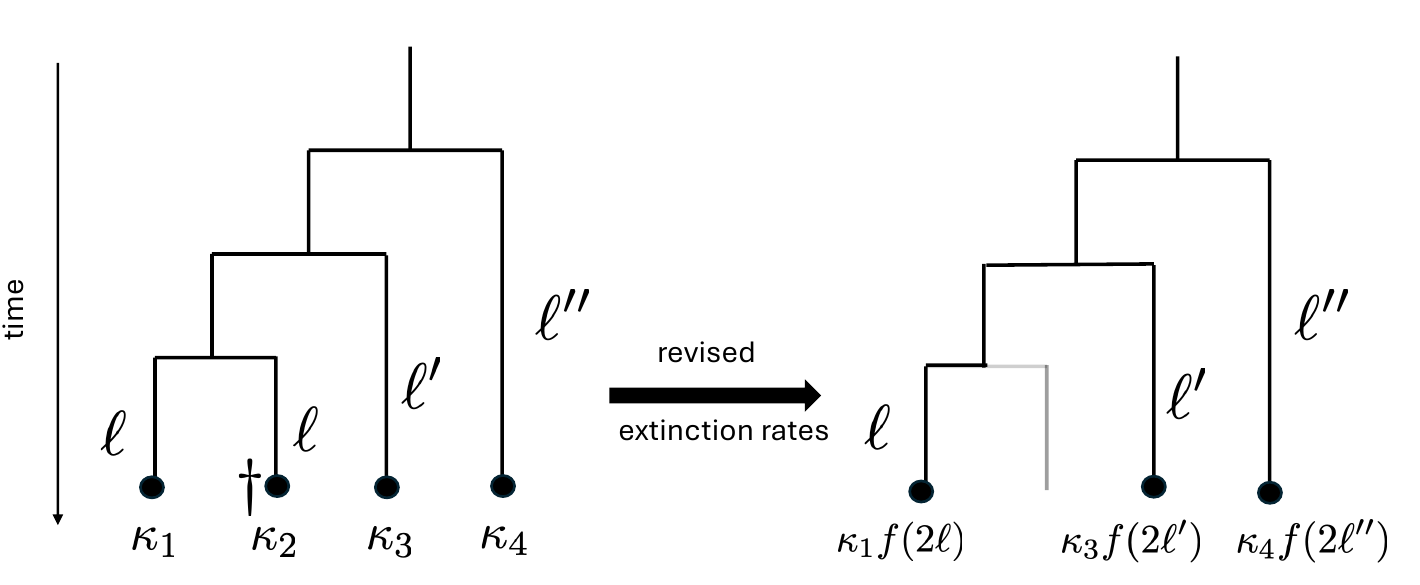}
\caption{The extinction of tip species 2 (indicated by $\dagger$) increases the extinction rate of the other tip species according to their distance in the tree from that species.}
\label{fig:model}
\end{figure}

\paragraph{Extinction cascades} We now describe an extension of the generalised field-of-bullets model whereby the extinction of a species $x$ may heighten or lessen the risk of extinction of other species, depending on their phylogenetic proximity to $x$. This model is visualised in Figure \ref{fig:model}. In this extended model, each extant species $x$ is assigned an initial extinction rate $\kappa_x>0$, and the first extinction event occurs independently across the species at the tips of the tree according to the first ring of an exponential clock with these rates. In practice, these rates could be assigned according to the International Union for the Conservation of Nature (IUCN) metrics, and its refinements \citep{gumbs2023}. Rather than treating the extinction events as statistically independent, we allow the extinction of each species $x$ to modify the extinction rates of the other species, according to their distance from $x$ in the phylogenetic tree. More precisely, let \carola{$f:[0,\infty)\to(0,\infty)$ be a measurable function}, which we refer to as the \emph{response}. When species $x'$ dies, the rates of all remaining species are updated as follows:
\begin{equation}\label{eq:update}
\kappa_y\;\mapsto\;\kappa_y\cdot f\bigl(d(y,x')\bigr),
\end{equation}
where $d(y,x')$ is the time distance in the tree, frozen at the present. The process is then continued with the updated rates. The survivors after exactly $k$ deaths are denoted $S^{(k)}$. A response with $f\ge1$ and non-increasing in $d$ is called a \emph{catalyst}: the death of a species raises the extinction risk of its relatives, the more so the closer they are. For example, closely related species are more likely to share features, and these may be deleterious under changes in climate or environmental degradation \carola{\citep[see also][]{steel2025neutral}}. 

We say that the initial rates are \emph{equal} if $\kappa_x\equiv\kappa$ {for all species $x$} and \emph{i.i.d.} if they are i.i.d.\ marks attached to the leaves independently of the tree.

The two models are linked. For $f\equiv1$ the rates never change, so each species $x$ dies independently at an exponential time with rate $\kappa_x$, and for every fixed $t$ the set $S_t(T_{t_0})$ has the law of the survivors of a generalised field-of-bullets with $s_x=e^{-\kappa_xt}$. Since the tree is frozen, $\PD(S_t(T_{t_0}))$ and $\FD(S_t(T_{t_0}))$ depend only on the set $S_t(T_{t_0})$, so it is immaterial whether the species disappear one after another or all at once. The diversity of the survivors is always measured in the tree $T_{t_0}$: we do not count branch length or features that would accumulate between times $t_0$ and $t_0+t$. This reflects a separation of time scales. The law of $S_t(T_{t_0})$ depends on $t$ and on the initial rates only through the products $\kappa_xt$, so the unit of the cascade clock is unrelated to that of evolutionary time, and the model describes extinctions that are fast compared with speciation and with the gain and loss of features.

\subsection{Retained fractions}\label{sec:quantities}

For the simple field-of-bullets model with survival probability $s$, \citet{lambert2013} and \citet{overwater2023} investigated (respectively) the following two limiting ratios:
\begin{equation}\label{eq:phi-fob}
\varphi_{PD}(s)=\lim_{t_0\to\infty}\frac{\E\bigl(\PD(S(T_{t_0}))\bigr)}{\E\bigl(\PD(L_{t_0})\bigr)},\qquad
\varphi_{FD}(s)=\lim_{t_0\to\infty}\frac{\E\bigl(\FD(S(T_{t_0}))\bigr)}{\E\bigl(\FD(L_{t_0})\bigr)}.
\end{equation}

The quantities in equation~\eqref{eq:phi-fob} are ratios of expectations. For the field-of-bullets they have a stronger meaning: conditional on the survival of the tree to time $t_0$, the ratio $\PD(S(T_{t_0}))/\PD(L_{t_0})$ of pruned to total phylogenetic diversity converges in probability to $\varphi_{PD}(s)$ as $t_0\to\infty$ \citep{lambert2013}, and the ratio $\FD(S(T_{t_0}))/\FD(L_{t_0})$ converges in probability to $\varphi_{FD}(s)$ \citep{overwater2023}. Thus $\varphi_{PD}(s)$ and $\varphi_{FD}(s)$ are not only the ratios of the expected values but the values around which the ratios themselves concentrate on a large tree. Whether the same holds for $\varphi^f_{PD}(t)$ and $\varphi^f_{FD}(t)$ under the cascade is not immediately clear: the proof of Theorem~\ref{thm:contagion}(ii) in the \supp\ represents both quantities as averages over the clades of a given age, and a concentration result would require a law of large numbers for sums over these clades, which are dependent through the cascade. We leave this question open.

Here, expectations are taken over the tree, the features and the extinction process. For the cascade with response $f$ we write $\varphi^f_{PD}(t)$ and $\varphi^f_{FD}(t)$ for the same quotients with $S(T_{t_0})$ replaced by $S_t(T_{t_0})$. For a fixed tree $T$ we write $\varphi_{PD}(T;s)$ and $\varphi_{FD}(T;s)$ for the quotients without the limit, with expectations over features and extinction only.

For $\theta\ge0$ we also use the one-parameter family {of functions $\varphi_\theta: [0,1] \rightarrow [0,1]$ defined by:}
\begin{equation}\label{eq:phitheta}
\varphi_\theta(s):=\lim_{t_0\to\infty}\frac{\int_0^{t_0}e^{-(\lambda-\mu)\tau}R^s_\tau(\lambda,\theta)\dd\tau}{\int_0^{t_0}e^{-(\lambda-\mu)\tau}R^1_\tau(\lambda,\theta)\dd\tau},
\end{equation}
where $R^s_\tau(\lambda,\theta)$ is the probability that at least one of the $N^\theta_\tau$ individuals of a birth--death process with rates $(\lambda,\theta)$ at time $\tau$ survives an independent sampling with probability $s$. The retained fractions of the field-of-bullets are members of this family:

\begin{lemma}[{\citealp[equations~(A.9)--(A.10)]{mooers2012}; \citealp[Thm.~4.2]{lambert2013}; \citealp[equation~(5.2)]{overwater2023}}]\label{lem:id}For all $\lambda>\mu\ge0$, $\nu\ge0$ and $s\in(0,1)$,
\[
\varphi_{PD}(s)=\varphi_\mu(s),\qquad \varphi_{FD}(s)=\varphi_{\mu+\nu}(s).
\]
\end{lemma}

The identity for PD follows from equations~(A.9)--(A.10) of \citet{mooers2012}. The identity for FD follows from equation~(5.2) of \citet{overwater2023} for $\nu>0$ and from their Section~4.3 for $\nu=0$. 

\subsection{Notation}
Table~\ref{tab:notation} summarises the main notation of this paper.
\begin{table}[h]
\centering\small
\begin{tabular}{p{4.8cm}p{10.8cm}}
\toprule
Symbol & Meaning \\
\midrule
$\lambda$, $\mu$ & speciation and extinction rate of the birth--death process, $\lambda>\mu\ge0$\\
$T_{t_0}$, $L_{t_0}$ & reconstructed tree and its extant species (leaves)\\
$d(x,y)$ & time distance between species $x,y$: twice the height of their common ancestor\\
$H$, $W$ & depth between consecutive leaves of the coalescent point process, $\pr(H\ge z)=1/W(z)$, equation~\eqref{eq:W}\\
clade of age $\tau$ & species descending from a lineage alive at height $\tau$ above the present\\
$T$, $X$, $S\subseteq X$ & a fixed tree, its leaf set, a subset of leaves \\
\midrule
$r$, $\nu$ & rate at which features arise, resp.\ are lost, along a lineage\\
$\PD(S)$, $\FD(S)$ & {sum of the edge lengths of} the subtree connecting $S$ to the root, resp.\ the number of features carried by some leaf of $S$\\
$\theta$ & death rate of a diversity unit: $\mu$ for branch points, $\mu+\nu$ for features\\
\midrule
$s$, $\epsilon=1-s$ & survival and extinction probability under the {simple} field-of-bullets\\
$\kappa_x$ & initial extinction rate of species $x$ in the cascade\\
{$f =f(d)$} & response of the cascade, equation~\eqref{eq:update}. A catalyst has $f\ge1$ non-increasing\\
$S(T_{t_0})$, $S_t(T_{t_0})$ & survivors on the tree $T_{t_0}$ under a field-of-bullets model, resp. after a cascade of duration $t$\\
\midrule
$\varphi^f_{PD}(t)$, $\varphi^f_{FD}(t)$, $\varphi^f_{SR}(t)$ & retained fractions of PD, FD and species richness under the cascade with response $f$ at time $t$: expected diversity of the survivors $S_t(T_{t_0})$ divided by expected diversity of all species, in the limit $t_0\to\infty$\\$\varphi_{PD}(T;s), \varphi_{FD}(T;s), \varphi^*_{PD}(T;s)$ & the same on a fixed tree $T$, $\varphi^*_{PD}$ with saturating edge lengths\\
$R^s_\tau(\lambda,\theta)$ & probability that a birth--death process with rates $(\lambda,\theta)$ has a sampled survivor at time $\tau$\\
\carola{$\Pi_0$} & \carola{the factor $\prod_{x\ne0}f(d(0,x))$ by which the extinction rate of the randomly chosen species $0$ of the limit tree is multiplied once all other species are extinct (Section~\ref{sec:results1})}\\
\carola{$\Psi^f_\mu(\tau)$, $\Psi^f_{\mu+\nu}(\tau)$} & probability that a branch point, resp.\ a feature that is carried by some species, of age $\tau$ survives a cascade of duration $t$ \carola{(Section~\ref{sec:sr})}\\
\bottomrule
\end{tabular}
\caption{The main notation.}
\label{tab:notation}
\end{table}

\pagebreak
\section{Main results}\label{sec:results}

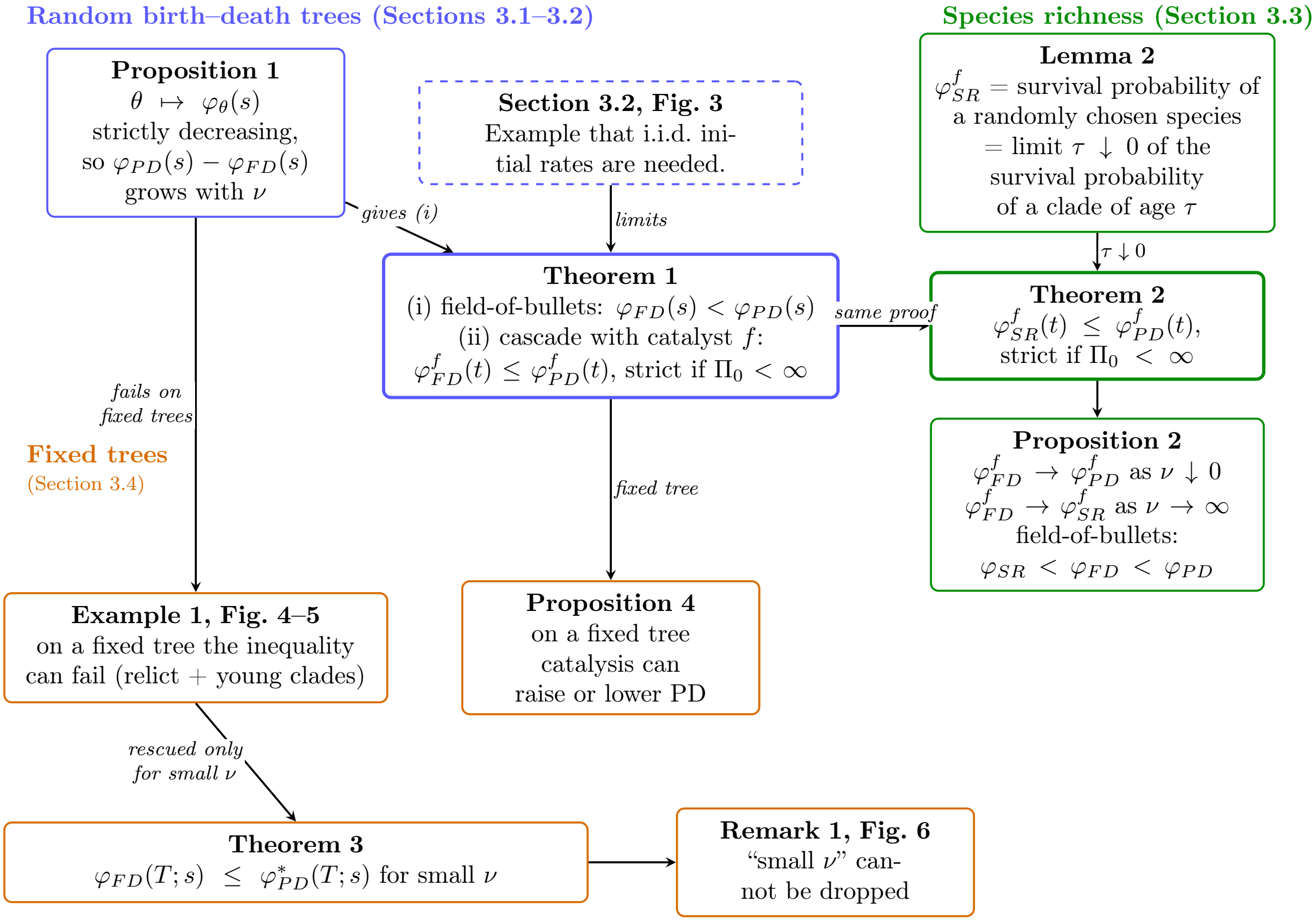
\begin{figure}[!h]
\centering
\resizebox{\textwidth}{!}{%
\begin{tikzpicture}[
  font=\small,
  box/.style={draw,rounded corners=3pt,thick,align=center,inner sep=5pt,fill=white},
  main/.style={box,line width=1.3pt},
  hyp/.style={box,dashed},
  arr/.style={->,>=stealth,thick},
  lab/.style={font=\scriptsize\itshape,fill=white,inner sep=1pt,align=center},
  ttl/.style={font=\bfseries\small,anchor=south west}
]

\node[box,draw=blue!65,text width=3.8cm] (P1) at (-5.2,2.7)
 {\textbf{Proposition~\ref{prop:mono}}\\
 $\theta\mapsto\varphi_\theta(s)$ strictly decreasing,\\
 so $\varphi_{PD}(s)-\varphi_{FD}(s)$ grows with $\nu$};

\node[hyp,draw=blue!65,text width=5.0cm] (H) at (0.6,2.7)
 {\textbf{Section~\ref{sec:rates}, Fig.~\ref{fig:counterexample}}\\
 Example that i.i.d.\ initial rates are needed.};

\node[main,draw=blue!65,text width=6.0cm] (T1) at (0.6,0)
 {\textbf{Theorem~\ref{thm:contagion}}\\
 (i) field-of-bullets: $\varphi_{FD}(s)<\varphi_{PD}(s)$\\
 (ii) cascade with catalyst $f$:
 $\varphi^f_{FD}(t)\le\varphi^f_{PD}(t)$, strict if $\Pi_0<\infty$};

\node[box,draw=green!55!black,text width=4.6cm] (L2) at (7.4,2.7)
 {\textbf{Lemma~\ref{lem:sr-rep}}\\
 $\varphi^f_{SR}$ = survival probability of\\
 a randomly chosen species = limit $\tau\downarrow0$ of the\\
 survival probability of a clade of age $\tau$};

\node[main,draw=green!55!black,text width=4.3cm] (T2) at (7.4,0)
 {\textbf{Theorem~\ref{thm:sr-pd}}\\
 $\varphi^f_{SR}(t)\le\varphi^f_{PD}(t)$, strict if $\Pi_0<\infty$};

\node[box,draw=green!55!black,text width=4.3cm] (P2) at (7.4,-2.5)
 {\textbf{Proposition~\ref{prop:fd-interp}}\\
 $\varphi^f_{FD}\to\varphi^f_{PD}$ as $\nu\downarrow0$\\
 $\varphi^f_{FD}\to\varphi^f_{SR}$ as $\nu\to\infty$\\
 field-of-bullets: $\varphi_{SR}<\varphi_{FD}<\varphi_{PD}$};

\node[box,draw=orange!85!black,text width=5.0cm] (EX) at (-5.2,-4.5)
 {\textbf{Example~\ref{ex:ultra}, Fig.~\ref{fig:fixedex}--\ref{fig:fixed}}\\
 on a fixed tree the inequality\\
 can fail (relict + young clades)};

\node[box,draw=orange!85!black,text width=7.8cm] (T3) at (-3.8,-7.5)
 {\textbf{Theorem~\ref{thm1}}\\
 $\varphi_{FD}(T;s)\le\varphi^*_{PD}(T;s)$ for small $\nu$};

\node[box,draw=orange!85!black,text width=3.8cm] (R) at (3.6,-7.5)
 {\textbf{Remark~\ref{rem:ce}, Fig.~\ref{fig:ce-tree}}\\
 ``small $\nu$'' cannot be dropped};

\node[box,draw=orange!85!black,text width=3.8cm] (L4) at (0.6,-4.5)
{\textbf{Proposition~\ref{lem:nosign-g}}\\
 on a fixed tree catalysis can\\
 raise or lower PD};

\draw[arr] (P1) -- node[lab,above]{gives (i)} (T1);
\draw[arr] (H) -- node[lab,right]{limits} (T1);
\draw[arr] (L2) -- node[lab,right]{$\tau\downarrow0$} (T2);
\draw[arr] (T1.east) -- node[lab,above]{same proof} (T2.west);
\draw[arr] (T2) -- (P2);
\draw[arr] (P1.south) -- node[lab,left]{fails on\\ fixed trees} (EX.north);
\draw[arr] (EX.south) -- node[lab,left]{rescued only\\ for small $\nu$} (T3.north);
\draw[arr] (T3.east) -- ++(0.8,0) -- (R.west);
\draw[arr] (T1.south) -- node[lab,right]{fixed tree} (L4.north);

\node[ttl,text=blue!65] at (-7.7,4.0)
 {Random birth--death trees (Sections~\ref{sec:results1}--\ref{sec:rates})};

\node[ttl,text=green!55!black] at (5.1,4.0)
 {Species richness (Section~\ref{sec:sr})};

\node[ttl,text=orange!85!black,align=left] at (-7.7,-2.5)
 {Fixed trees\\[-1pt]
 \normalfont\scriptsize (Section~\ref{sec:fixedtrees})};

\end{tikzpicture}}
\caption{Overview of the results of Section~\ref{sec:results}. Arrows point from a result to the results that depend on it or that delimit it. Section~\ref{sec:rates} and Section~\ref{sec:fixedtrees} show which of the hypotheses of Theorem~\ref{thm:contagion} are needed, and Section~\ref{sec:sr} extends the same approach to species richness.}
\label{fig:overview_all}
\end{figure}

\carola{Figure~\ref{fig:overview_all} summarises the results of this section and how they depend on each other.}

\subsection{PD retains more than FD}\label{sec:results1}

Theorem~\ref{thm:contagion} compares the retained fractions of feature diversity and phylogenetic diversity on birth--death trees. Theorem~\ref{thm:contagion}(i) concerns the field-of-bullets, where species survive independently with the same probability $s$. Here the retained fractions are the explicit functions $\varphi_{PD}(s)=\varphi_\mu(s)$ and $\varphi_{FD}(s)=\varphi_{\mu+\nu}(s)$ of Lemma~\ref{lem:id}. Theorem~\ref{thm:contagion}(ii) concerns the extinction cascade, where the death of a species raises the rates of its relatives according to a catalyst $f$. Here the retained fractions are no longer explicit. \carola{Both say the same thing for conservation planning: under the model described, the proportion of PD that is lost underestimates the proportion of FD that is lost.}

The proof of Theorem~\ref{thm:contagion}(ii), which extends Theorem \ref{thm:contagion}(i) to the cascade model, can be found in the \supp.

\carola{Theorem~\ref{thm:contagion}(ii) uses two notions that are constructed in the \supp\ (Definition~\ref{S:def:mcpp}). The \emph{limit tree} is the coalescent point process of Section~\ref{sec:tree} without the stopping rule and continued in both directions: its leaves are indexed by $\mathbb Z$, the heights $H_i$ between consecutive leaves are i.i.d.\ with the law in equation~\eqref{eq:W}, and $d(x,y)=2\max(H_{x+1},\dots,H_y)$ for $x<y$. It describes the surroundings of a species of $T_{t_0}$ in the limit $t_0\to\infty$. All leaves of the limit tree have the same law of their surroundings, and we call the leaf $0$ the \emph{randomly chosen species}. For a response $f\ge1$ we write}
\[
\carola{\Pi_0:=\prod_{x\ne0}f\bigl(d(0,x)\bigr)\in[1,\infty]}
\]
\carola{for the factor by which the extinction rate of the species $0$ is multiplied once all other species are extinct.}

\begin{theorem}[FD--PD inequality]\label{thm:contagion}
Let $\lambda>\mu\ge0$ and $\nu>0$.
\begin{itemize}
    \item[(i)] \emph{Field-of-bullets.} For every $s\in(0,1)$,
\[
\varphi_{FD}(s)<\varphi_{PD}(s).
\]
\item[(ii)] \emph{Extinction cascade.} Let $f:[0,\infty)\to[1,\infty)$ be non-increasing (a catalyst), let the initial rates be equal or i.i.d., \carola{and let $\Pi_0$ be as defined above.} Then for every $t>0$
\[
\varphi^f_{FD}(t)\;\le\;\varphi^f_{PD}(t),
\]
with strict inequality whenever \carola{$\Pi_0<\infty$ almost surely}. For $f(d)=1+ce^{-d/D}$ \carola{with $c,D>0$} this is the case if $D<2/(\lambda-\mu)$.
\end{itemize}
\end{theorem}

Theorem~\ref{thm:contagion}(i) is {the inequality suggested by the results of} \citet{overwater2023} \carola{and stated as an open problem by \citet{steel2025neutral}}. It is the case $f\equiv1$ of Theorem~\ref{thm:contagion}(ii), where $\Pi_0=1$, so that the strict inequality applies. We nevertheless give a separate, elementary proof of Theorem~\ref{thm:contagion}(i) in Section~\ref{sec:proofs}, because it yields more: a stronger statement on the dependence of the retained fractions on the loss rate of features, which had been proved only in the special case $\lambda=\mu+\nu$ (\citealp{overwater2}) \carola{and was suggested for general parameters by numerical evaluations (\citealp{overwater2}; \citealp{steel2025neutral})}.

\carola{Proposition~\ref{prop:mono} is this stronger statement. It compares the members of the family $\varphi_\theta$ of equation~\eqref{eq:phitheta} for different death rates $\theta$ of the diversity units. By Lemma~\ref{lem:id}, Theorem~\ref{thm:contagion}(i) is the comparison of $\theta=\mu+\nu$ with $\theta=\mu$.}

\begin{proposition}[Monotonicity in the death rate]\label{prop:mono}
For every $s\in(0,1)$ the map $\theta\mapsto\varphi_\theta(s)$ of equation~\eqref{eq:phitheta} is strictly decreasing on $[0,\infty)$. In particular the gap $\varphi_{PD}(s)-\varphi_{FD}(s)=\varphi_\mu(s)-\varphi_{\mu+\nu}(s)$ is strictly increasing in the feature loss rate $\nu$.
\end{proposition}

\begin{figure}[h]
\centering
\includegraphics[width=0.95\textwidth]{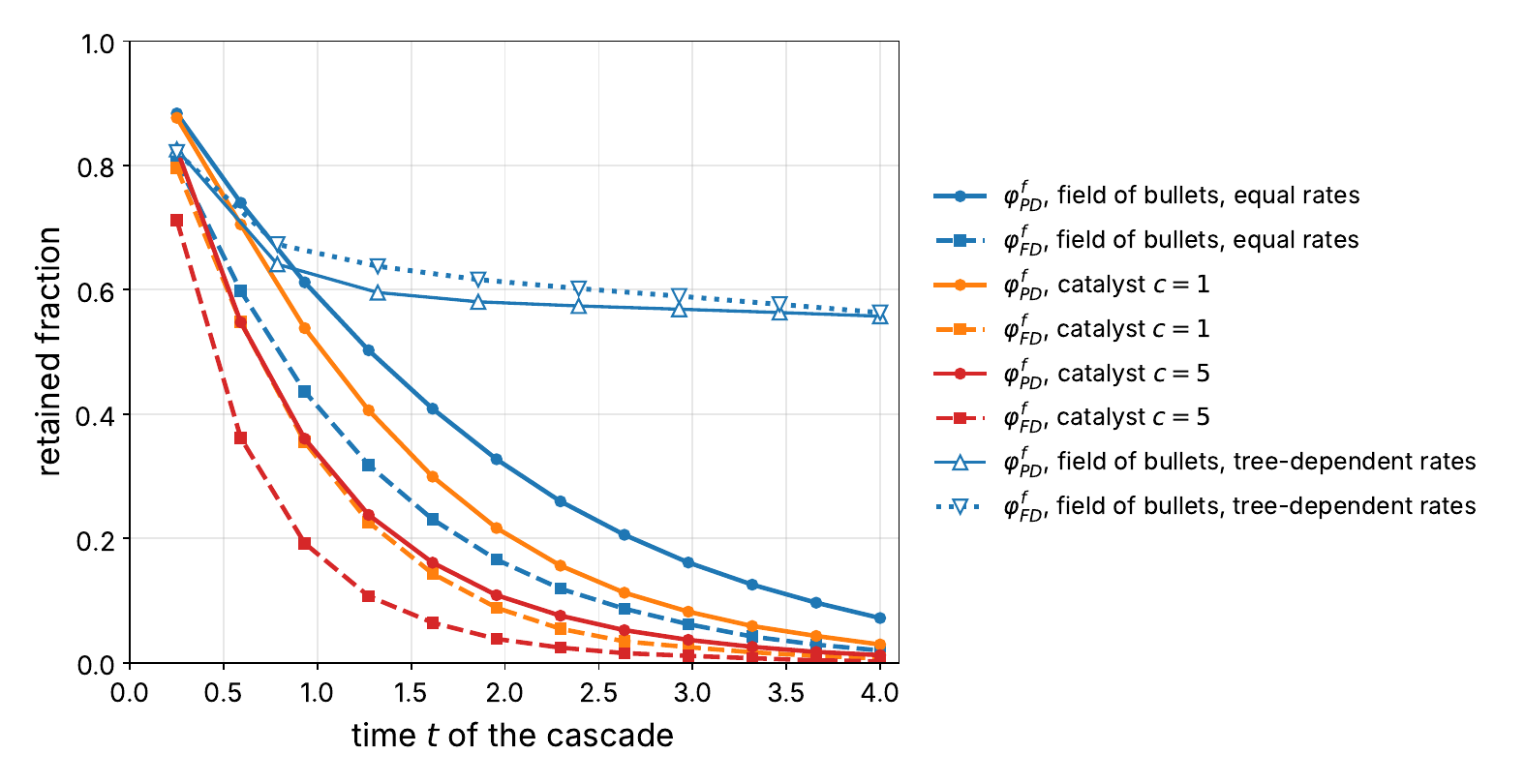}
\caption{Retained fractions $\varphi^f_{PD}(t)$ (solid lines) and $\varphi^f_{FD}(t)$ (dashed and dotted lines) under the extinction cascade on birth--death trees with $\lambda=1$, $\mu=0$, $\nu=3$. Filled blue markers: field-of-bullets with equal initial rates $\kappa=1$. Orange and red: catalysts $f(d)=1+c\,e^{-d/D}$ with $c=1$ and $c=5$, $D=0.5$. Open blue markers: field-of-bullets with tree-dependent rates, $\kappa_x=0.05$ if the clade of age $\tau_0=1$ containing $x$ has at least three leaves and $\kappa_x=3$ otherwise (Section~\ref{sec:rates}). Here $\varphi^f_{FD}>\varphi^f_{PD}$.}
\label{fig:phi-both}\label{fig:counterexample}
\end{figure}

Figure~\ref{fig:phi-both} illustrates Theorem~\ref{thm:contagion} for $f(d) := 1 + ce^{-d/D}$. A catalyst accelerates the loss of both measures: at $t=1.6$ the field-of-bullets retains about \carola{$40\%$} of PD and $23\%$ of FD, while for $c=5$ only about $16\%$ of PD and $7\%$ of FD remain. In every case FD loses a larger fraction than PD, as Theorem~\ref{thm:contagion} predicts: all catalysts shown have $D=0.5<2/(\lambda-\mu)$, so the inequality is strict.

\subsection{The role of the initial rates}\label{sec:rates}

Theorem~\ref{thm:contagion}(ii) assumes that the initial extinction rates are equal or i.i.d., independent of the tree. This is a necessary condition, for Theorem 1(i) to hold. The open markers in Figure~\ref{fig:counterexample} show a field-of-bullets, $f\equiv1$, in which the inequality fails because the rates depend on the tree: a species is nearly safe if the clade of age $\tau_0$ it belongs to has at least three species, and at high risk otherwise. Under such ``safety in numbers'', FD is retained \emph{better} than PD. \carola{The reason is a size bias: the carriers of a feature lie in a clade that tends to be larger than a randomly chosen clade of the same age, and if large clades are safe, this favours FD (\supp, Remark~\ref{S:rem:sizebias}).}

\subsection{Species richness}\label{sec:sr}

\carola{Species richness, the number of species, is the simplest measure of biodiversity. Its retained fraction is the proportion of species that survive an extinction event.} Throughout this section the tree is the random birth--death tree $T_{t_0}$ of Section~\ref{sec:tree}, the extinction model is the cascade with response $f$, and all retained fractions are understood in the limit $t_0\to\infty$, as in Section~\ref{sec:quantities}. \carola{Recall from Section~\ref{sec:results1} the limit tree and its randomly chosen species $0$. For $\tau>0$, a \emph{randomly chosen clade of age $\tau$} is the set of leaves of the limit tree between two consecutive heights $H_i\ge\tau$. We write $\Psi^f_\mu(\tau)$ for the probability that such a clade contains a survivor of a cascade of duration $t$, and $\Psi^f_{\mu+\nu}(\tau)$ for the probability that a feature that is present on the stem lineage of such a clade at height $\tau$ is carried by a survivor, given that it is carried by at least one leaf (\supp, Definition~\ref{S:pf:def-rho}). These are the survival probabilities of a branch point and of a feature of age $\tau$. A species is the diversity unit of age zero: the retained fraction of species richness is the limit of both probabilities as $\tau\downarrow0$ (Lemma~\ref{lem:sr-rep}). This yields the ordering $\varphi^f_{SR}\le\varphi^f_{PD}$ under every catalyst, strict if $\Pi_0<\infty$ almost surely (Theorem~\ref{thm:sr-pd}), and shows that feature diversity interpolates between species richness and PD as $\nu$ varies (Proposition~\ref{prop:fd-interp}). Except for Proposition~\ref{prop:fd-interp}\ref{interp-iii}, the proofs are in Appendix~\ref{S:sec:sr-supp}.}

\begin{definition}\label{def:sr}
For the extinction cascade with response $f$ on $T_{t_0}$ let
\[
\varphi^f_{SR}(t):=\lim_{t_0\to\infty}\frac{\E(|S_t(T_{t_0})|)}{\E(|L_{t_0}|)}
\]
be the retained fraction of species richness. Under the field-of-bullets with survival probability $s$ we write $\varphi_{SR}(s)$, as for PD and FD in equation~\eqref{eq:phi-fob}. Here $\varphi_{SR}(s)=s$, independently of the tree.
\end{definition}

\begin{lemma}[Species richness is the unit of age zero]\label{lem:sr-rep}
Let $f\ge1$ and let the initial rates be equal or i.i.d. Then the limit in Definition~\ref{def:sr} exists and equals the probability that \carola{the randomly chosen species $0$ of the limit tree survives a cascade of duration $t$}. Moreover
\[
\varphi^f_{SR}(t)=\lim_{\tau\downarrow0}\Psi^f_\mu(\tau)=\lim_{\tau\downarrow0}\Psi^f_{\mu+\nu}(\tau),
\]
and the second limit is uniform in $\nu$.
\end{lemma}

The proof (\supp, Lemma~\ref{S:lem:sr-rep-supp}) \carola{compares a randomly chosen clade of age $\tau$ with the randomly chosen species}: for small $\tau$ the clade consists of a single species with probability close to one, and its configuration then coincides with that of \carola{the randomly chosen species}.

\begin{theorem}[Species richness and phylogenetic diversity]\label{thm:sr-pd}
Let $f$ be a catalyst and let the initial rates be equal or i.i.d. Then for every $t>0$,
\[
\varphi^f_{SR}(t)\le\varphi^f_{PD}(t),
\]
with strict inequality whenever $\Pi_0<\infty$ almost surely, as in Theorem~\ref{thm:contagion}(ii).
\end{theorem}

The proof of Theorem~\ref{thm:sr-pd} (\supp, Theorem~\ref{S:thm:sr-pd-supp}) is short once the machinery of Theorem~\ref{thm:contagion} is available.

\begin{proposition}[Feature diversity interpolates]\label{prop:fd-interp}
Let $f\ge1$ and let the initial rates be equal or i.i.d.
\begin{enumerate}\renewcommand{\theenumi}{(\roman{enumi})}\renewcommand{\labelenumi}{\theenumi}
\item\label{interp-i} As $\nu\downarrow0$, $\varphi^f_{FD}(t)\to\varphi^f_{PD}(t)$.
\item\label{interp-ii} As $\nu\to\infty$, $\varphi^f_{FD}(t)\to\varphi^f_{SR}(t)$.
\item\label{interp-iii} Under the field-of-bullets, $f\equiv1$,
$\varphi_{SR}(s)<\varphi_{FD}(s)<\varphi_{PD}(s)$ for all $\nu>0$ and $s\in(0,1)$.
\end{enumerate}
\end{proposition}

Proposition~\ref{prop:fd-interp}\ref{interp-i} and \ref{interp-ii} are proved in the \supp\ (Proposition~\ref{S:prop:fd-interp-supp}), and Proposition~\ref{prop:fd-interp}\ref{interp-iii} is proved in Section~\ref{sec:proofs}. \carola{For the field-of-bullets, the bounds $\varphi_{PD}(s)\ge s$ and $\varphi_{FD}(s)\ge s$ and the limit $\varphi_{FD}(s)\to s$ as $\nu\to\infty$ were already noted by \citet{overwater2} and \citet{steel2025neutral}.} Thus the loss rate $\nu$ of features moves feature diversity between the two simpler measures: features that are never lost behave like branches of the tree, and features that are lost almost immediately after they arise are species specific. Whether $\varphi^f_{SR}\le\varphi^f_{FD}$ holds for every catalyst and every $\nu$, as it does for the field-of-bullets, we leave open. By Proposition~\ref{prop:fd-interp} it holds in both limits, and we have found no violation in simulations.

\subsection{Fixed trees}\label{sec:fixedtrees}

Theorem~\ref{thm:contagion} is an average over birth--death trees. This section shows what can and cannot be said for an individual tree: the inequality can fail (Section~\ref{sec:fixed}), but \carola{a version with saturating edge lengths} holds on every tree when features are lost rarely (Section~\ref{sec:small-nu}), and under a cascade the shape of the tree decides whether catalysis helps or harms PD (Section~\ref{sec:casc-fixed}).

\subsubsection{The inequality can fail}\label{sec:fixed}

For a fixed tree $T$ with leaf set $X$ and the field-of-bullets with survival probability $s$, \carola{the retained fractions $\varphi_{PD}(T;s)$ and $\varphi_{FD}(T;s)$ of Section~\ref{sec:quantities} are explicit. Writing $\ell(e)$ for the length of an edge $e$ and $n_e$ for the number of leaves below it, an edge is retained if at least one of these $n_e$ leaves survives, so that}
\begin{equation}\label{eq:fixed-pd}
\varphi_{PD}(T;s)=\frac{\sum_e\ell(e)\bigl(1-(1-s)^{n_e}\bigr)}{\sum_e\ell(e)},
\end{equation}
\carola{For feature diversity two quantities are needed. The first is $w(\ell)=(1-e^{-\nu\ell})/\nu$: the expected number of features that arise on an edge of length $\ell$ and are still present at its lower end is $r\,w(\ell)$. The second is the probability $g_s(v)$ that a feature present at a vertex $v$ is carried by at least one surviving leaf. It is computed from the leaves upwards by $g_s(v)=s$ if $v$ is a leaf and}
\[
\carola{g_s(v)=1-\prod_{c\text{ child of }v}\bigl(1-e^{-\nu\ell(c)}g_s(c)\bigr)}
\]
\carola{otherwise, where $\ell(c)$ is the length of the edge from $v$ to its child $c$ and $e^{-\nu\ell(c)}$ is the probability that the feature is not lost on this edge. For $s=1$, $g_1(v)$ is the probability that the feature is carried by at least one leaf. Then}
\begin{equation}\label{eq:fixed-fd}
\varphi_{FD}(T;s)=\frac{\sum_e w(\ell(e))\,g_s(v_e)}{\sum_e w(\ell(e))\,g_1(v_e)},
\end{equation}
where $v_e$ is the lower endpoint of $e$ \carola{(for two leaves this is the example in Section~3 of \citealp{overwater2023}, and the general case follows in the same way)}. The numerator of equation~\eqref{eq:fixed-fd} counts features born on $e$ that are carried by a surviving leaf, the denominator those carried by any leaf. Notice that the rate parameter $r$ cancels in the numerator and denominator of this fraction.

\begin{example}[An ultrametric counterexample]\label{ex:ultra}
Let $U_{L,h,\delta}$ be the ultrametric tree of height $L$ with six leaves (Figure~\ref{fig:fixedex}): a relict $x_6$ on a pendant edge \carola{(an edge that ends in a leaf)} of length $L$, and, joined to it at the root, a clade of height $h$ consisting of two young sub-clades of height $\delta$, one with three leaves and one with two. For $h=60$, $L=10^4$, $\delta=0.01$, $s=0.8$ and $\nu=0.1$, the exact formulas in equations~\eqref{eq:fixed-pd}--\eqref{eq:fixed-fd} give
\[
\varphi_{PD}(U_{L,h,\delta};s)=0.9000,\qquad\varphi_{FD}(U_{L,h,\delta};s)=0.9170,\qquad\varphi_{PD}-\varphi_{FD}=-0.017 .
\]
\carola{The reason is that half of the PD lies on the pendant edge of the relict, which survives only with probability $s$, whereas most features that reach a leaf arise in the last few multiples of $1/\nu$ before the present and are then shared by the two or three species of a young sub-clade, at least one of which survives with probability larger than $s$.}
\end{example}

\begin{figure}[h]
\centering
\begin{tikzpicture}[x=1cm,y=1cm,
  edge/.style={line width=1.2pt},
  brk/.style={line width=0.8pt},
  lab/.style={font=\small},
  guide/.style={densely dotted,black!40}]

\newcommand{\brk}[2]{%
  \fill[white] (#1-0.17,#2-0.12) rectangle (#1+0.17,#2+0.12);
  \draw[brk] (#1-0.17,#2-0.12) -- (#1+0.17,#2-0.02);
  \draw[brk] (#1-0.17,#2+0.02) -- (#1+0.17,#2+0.12);}

\draw[->,>=stealth,black!60] (-1.3,6.7) -- (-1.3,-0.5);
\foreach \y/\t in {
  5.9/0,
  3.2/{L-h},
  0.9/{L-\delta},
  0/L
}{
  \draw[black!60] (-1.38,\y) -- (-1.22,\y);
  \node[lab,anchor=east] at (-1.45,\y) {$\t$};
  \draw[guide] (-1.2,\y) -- (6.0,\y);
}
\node[font=\footnotesize,rotate=90,anchor=south] at (-2.35,2.05) {time};

\fill[white] (-1.47,4.45) rectangle (-1.13,4.7);
\draw[brk,black!60] (-1.47,4.45) -- (-1.13,4.57);
\draw[brk,black!60] (-1.47,4.6) -- (-1.13,4.72);

\draw[edge] (3.54,5.9) -- (3.54,6.5);
\draw[edge] (1.89,5.9) -- (5.2,5.9);

\draw[edge] (5.2,5.9) -- (5.2,0);
\brk{5.2}{4.6}

\draw[edge] (1.89,5.9) -- (1.89,3.2);
\brk{1.89}{4.6}
\draw[edge] (0.73,3.2) -- (3.05,3.2);
\draw[edge] (0.73,3.2) -- (0.73,0.9);
\draw[edge] (3.05,3.2) -- (3.05,0.9);

\draw[edge] (0.2,0.9) -- (1.25,0.9);
\draw[edge] (0.2,0.9) -- (0.2,0);
\draw[edge] (1.25,0.9) -- (1.25,0.45);
\draw[edge] (0.9,0.45) -- (1.6,0.45);
\draw[edge] (0.9,0.45) -- (0.9,0);
\draw[edge] (1.6,0.45) -- (1.6,0);

\draw[edge] (2.7,0.9) -- (3.4,0.9);
\draw[edge] (2.7,0.9) -- (2.7,0);
\draw[edge] (3.4,0.9) -- (3.4,0);

\foreach \x/\i in {0.2/1,0.9/2,1.6/3,2.7/4,3.4/5,5.2/6}{
  \fill (\x,0) circle (2pt);
  \node[lab,anchor=north] at (\x,-0.12) {$x_{\i}$};
}

\draw[black!60] (0.1,-0.75) -- (0.1,-0.85) -- (1.7,-0.85) -- (1.7,-0.75);
\node[font=\footnotesize,anchor=north,align=center] at (0.9,-0.85) {sub-clade\\ (3 leaves)};
\draw[black!60] (2.6,-0.75) -- (2.6,-0.85) -- (3.5,-0.85) -- (3.5,-0.75);
\node[font=\footnotesize,anchor=north,align=center] at (3.05,-0.85) {sub-clade\\ (2 leaves)};
\node[font=\footnotesize,anchor=north] at (5.2,-0.85) {relict};
\draw[black!60] (0.1,-1.95) -- (0.1,-2.05) -- (3.5,-2.05) -- (3.5,-1.95);
\node[font=\footnotesize,anchor=north] at (1.8,-2.05) {clade of height $h$};

\end{tikzpicture}
\caption{The ultrametric tree $U_{L,h,\delta}$ of Example~\ref{ex:ultra} (not to scale). Time runs from $0$ at the root to $L$ at the leaves. The relict $x_6$ is attached to the root by a pendant edge of length $L$. The clade of height $h$ splits at time $L-h$ into two young sub-clades, which arise at time $L-\delta$.}
\label{fig:fixedex}
\end{figure}
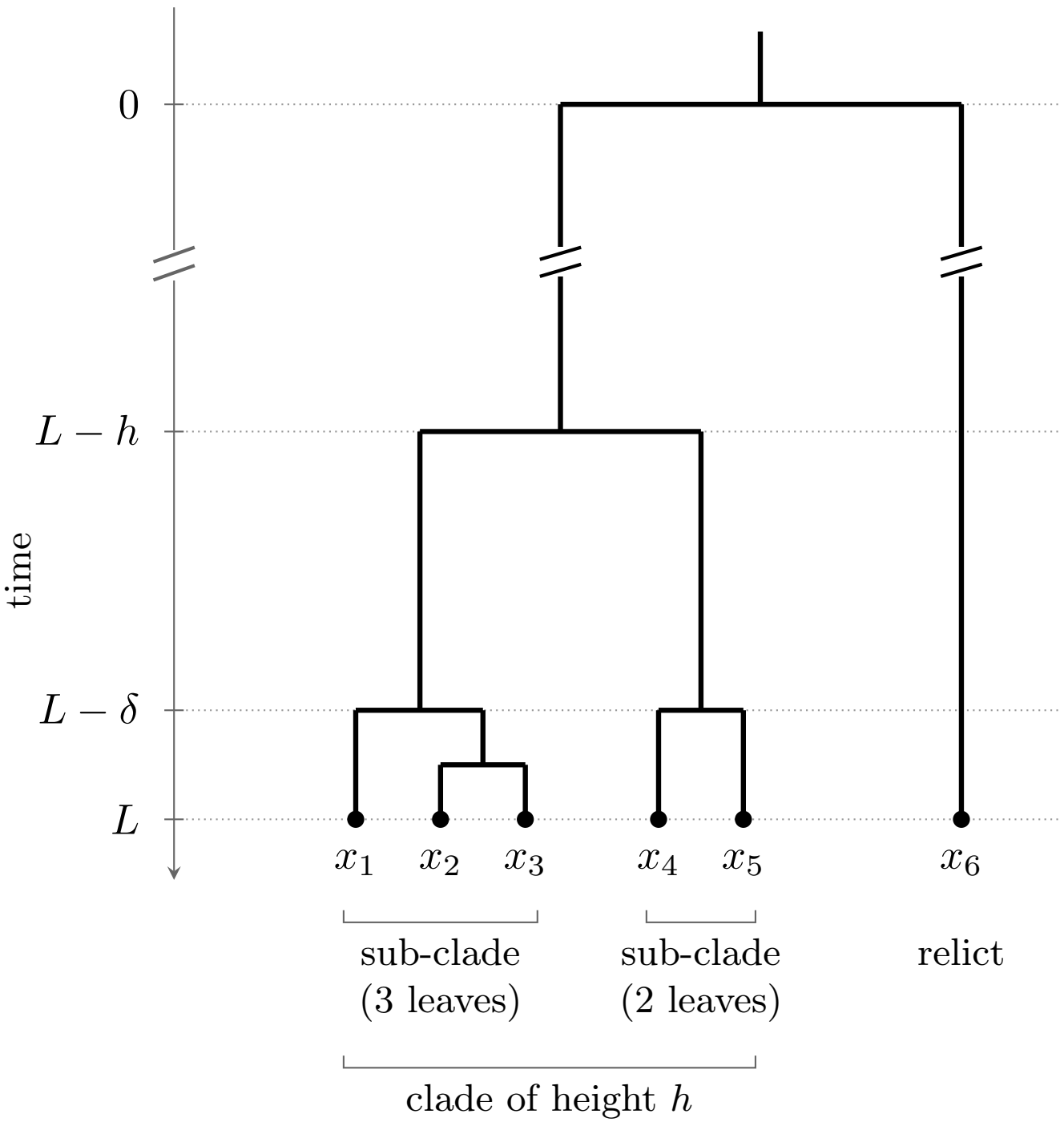
\begin{figure}
    \centering
    \includegraphics[width=0.9\linewidth]{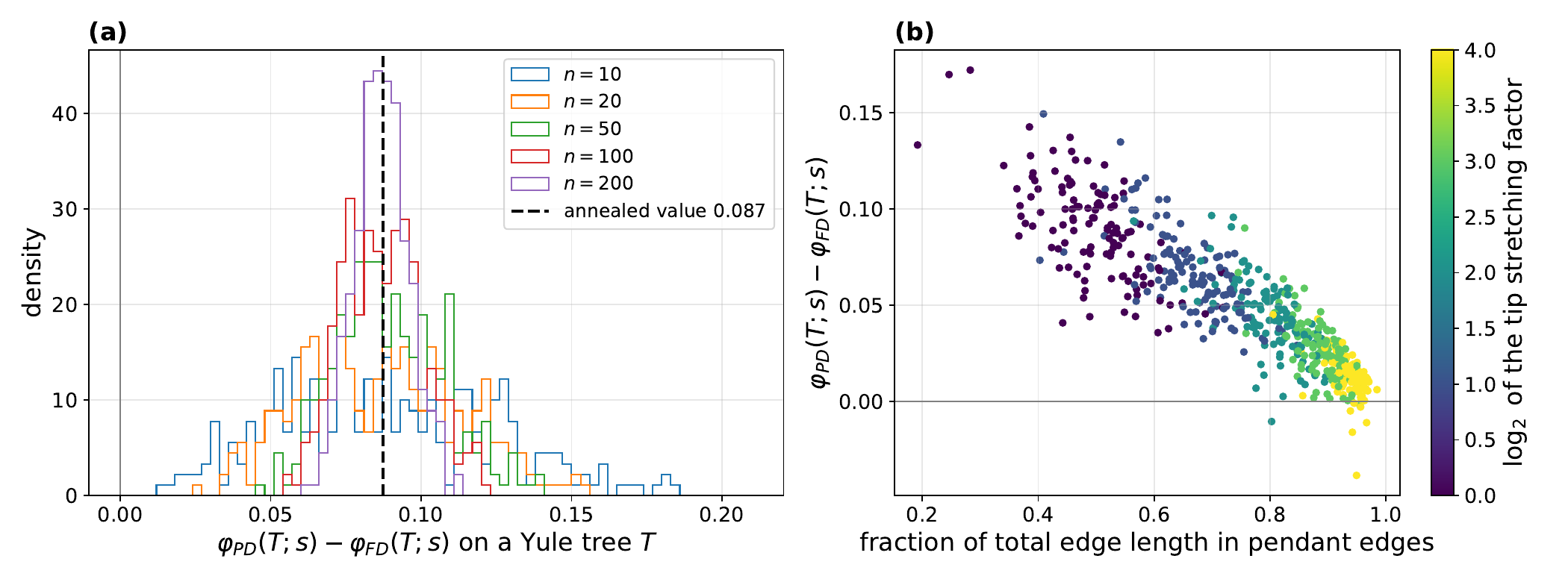}
\caption{The inequality from Theorem \ref{thm:contagion}(i) on individual trees, with $s=0.5$, $\nu/\lambda=1$. (a) Distribution of the gap $\varphi_{PD}(T;s)-\varphi_{FD}(T;s)$, computed exactly from equations~\eqref{eq:fixed-pd}--\eqref{eq:fixed-fd}, over $300$ Yule trees for each $n$. The dashed line is the value $\varphi_{PD}(s)-\varphi_{FD}(s)$ of Theorem~\ref{thm:contagion}(i). No tree has a negative gap. (b) The same gap on $600$ Yule trees with $8\le n<40$ leaves whose pendant edges were stretched by a factor $1$, $2$, $4$, $8$ or $16$ (colour), against the fraction of total edge length in pendant edges. The gap decreases with that fraction (correlation $-0.86$) and becomes negative only for the most tip-heavy trees, in line with Example~\ref{ex:ultra}.}    \label{fig:fixed}
\end{figure}
{Despite this negative result, for any tree $T$ and any branch lengths,  $\varphi_{FD}(T;s) \leq \varphi_{PD}(T';s)$, where $T'$ is the tree $T$ with the length of each edge chosen to be equal to the expected number of features that arise on that edge and which survive in at least one species at the present \citep[Proposition~5]{steel2025neutral}.} \carola{This holds for every $\nu\ge0$ if no features are present at the root, but the edge lengths of $T'$ are proportional to $w(\ell(e))\,g_1(v_e)$ in the notation of equation~\eqref{eq:fixed-fd}, so the length of an edge depends on the whole subtree below it, through the probability $g_1(v_e)$ that a feature at its lower end survives in some species. The next two subsections ask what remains true for edge lengths that depend on the edge alone, namely the saturating lengths $w(\ell(e))$, which account only for the loss of features along the edge itself. The comparison then holds when features are lost rarely (Theorem~\ref{thm1}), but not in general (Remark~\ref{rem:ce}).}

\subsubsection{Feature diversity and phylogenetic diversity with saturating edge lengths}\label{sec:effective}

Throughout this subsection and the next, $T$ is a fixed rooted tree, not necessarily binary or ultrametric, with leaf set $X$ and edge set $E_T$. \carola{Every vertex other than the leaves and the root has at least two children. The root may have a single child, in which case the edge below it is a stem edge.} Every edge $e$ has length $\ell(e)>0$, $n_e$ is the number of leaves below $e$, and $\nu>0$. A \emph{pendant} edge is an edge incident with a leaf, and $T$ is a \emph{star tree} if all its edges are pendant. For a subset $S\subseteq X$ let $T(S)$ be the subtree connecting $S$ to the root, as in Section~\ref{sec:features}, and $E_T(S)$ its set of edges.

Recall $w(\ell)=(1-e^{-\nu\ell})/\nu$ from Section~\ref{sec:fixed}: $r\cdot w(\ell(e))$ is the expected number of features born on $e$ that reach its lower end $v_e$, so that $w$ saturates at $1/\nu$ for long edges. \carola{These lengths, and the probabilities $\Phi_e(k)$ introduced below, are the ones used in the proof of Proposition~5 of \citet{steel2025neutral}.} We call
\[
\PD^*(S):=\sum_{e\in E_T(S)}w(\ell(e))
\]
the phylogenetic diversity of $S$ with \emph{saturating edge lengths}. As $\nu\to0$, {we have} $w(\ell)\to\ell$ and $\PD^*(S)\to\PD(S)$. For an edge $e$ and $k\ge0$ let $\Phi_e(k)$ be the probability that a feature present at $v_e$ is carried by exactly $k$ leaves of $T$. \carola{An edge $e$ is pendant if and only if $\Phi_e(1)=1$.} In terms of the functions $g_s$ of Section~\ref{sec:fixed}, $g_1(v_e)=1-\Phi_e(0)$ and $g_s(v_e)=1-\sum_{k\ge0}\Phi_e(k)(1-s)^k$, so equation~\eqref{eq:fixed-fd} can be written with $\Phi_e$. We do so below. All expectations are over the feature process only, and the rate $r$, which cancels in every ratio, is set to $r=1$.

\carola{Lemma~\ref{lem1} says that the expected feature diversity of a set of species is at most its phylogenetic diversity with saturating edge lengths, and Proposition~\ref{prop:addleaf} says that adding a species increases expected feature diversity by at least as large a factor as it increases $\PD^*$. In both statements equality holds only for star trees, where no feature is shared by two species.}
\begin{lemma}\label{lem1}
For every nonempty $S\subseteq X$, $\E(\FD(S))\le\PD^*(S)$, with equality if and only if $T(S)$ is a star tree.
\end{lemma}
\begin{proof}
A feature counted in $\FD(S)$ is born on some edge $e\in E_T(S)$, reaches $v_e$ and is then carried by at least one leaf of $S$. Writing $\Phi^{T(S)}_e$ for the probabilities $\Phi_e$ computed in the subtree $T(S)$,
\[
\E(\FD(S))=\sum_{e\in E_T(S)}w(\ell(e))\bigl(1-\Phi^{T(S)}_e(0)\bigr)\le\sum_{e\in E_T(S)}w(\ell(e))=\PD^*(S).
\]
Since $\ell(e)>0$ for all $e$, $\Phi^{T(S)}_e(0)>0$ if and only if $e$ is not pendant in $T(S)$, so the inequality is strict if and only if $T(S)$ is not a star tree.
\end{proof}

\begin{proposition}\label{prop:addleaf}
Let $S\subseteq X$ be nonempty and let $x\in X\setminus S$ be a leaf whose pendant edge $e_x$ is attached to a vertex of $T(S)$. Then
\[
\frac{\E(\FD(S\cup\{x\}))}{\E(\FD(S))}\ \ge\ \frac{\PD^*(S\cup\{x\})}{\PD^*(S)},
\]
with equality if and only if $T(S)$ is a star tree.
\end{proposition}
\begin{proof}
Let $w_x:=w(\ell(e_x))$. Since $e_x$ is attached to a vertex of $T(S)$, we have $E_T(S\cup\{x\})=E_T(S)\cup\{e_x\}$, hence $\PD^*(S\cup\{x\})=\PD^*(S)+w_x$. Moreover $\E(\FD(S\cup\{x\}))\ge\E(\FD(S))+w_x$: every feature counted in $\FD(S)$ is still counted in $\FD(S\cup\{x\})$, and every feature born on $e_x$ that reaches $x$ is carried by $x$ and by no leaf of $S$. The expected number of the latter is $w_x$. Hence
\[
\frac{\E(\FD(S\cup\{x\}))}{\E(\FD(S))}\ \ge\ 1+\frac{w_x}{\E(\FD(S))}\ \ge\ 1+\frac{w_x}{\PD^*(S)}=\frac{\PD^*(S\cup\{x\})}{\PD^*(S)},
\]
the second inequality by Lemma~\ref{lem1}, which also gives the strictness claim.
\end{proof}

In words: removing a species from $S$ loses at least as large a fraction of expected feature diversity as of $\PD^*$. This is a one-step, fixed-tree analogue of Theorem~\ref{thm:contagion}, with $\PD^*$ in place of $\PD$.

\subsubsection{The inequality \texorpdfstring{$\varphi_{FD}\le\varphi^*_{PD}$}{FD <= PD*} for small \texorpdfstring{$\nu$}{nu}}\label{sec:small-nu}

Let $\cS\subseteq X$ be the survivors of the simple field-of-bullets with survival probability $s=1-\epsilon$. Besides $\varphi_{FD}(T;s)=\E(\FD(\cS))/\E(\FD(X))$ from Section~\ref{sec:fixed} we consider the retained fraction of $\PD^*$,
\[
\varphi^*_{PD}(T;s):=\frac{\E(\PD^*(\cS))}{\PD^*(X)}=\frac{\sum_{e\in E_T}w(\ell(e))\bigl(1-\epsilon^{n_e}\bigr)}{\sum_{e\in E_T}w(\ell(e))},
\]
which is equation~\eqref{eq:fixed-pd} with $w(\ell(e))$ in place of $\ell(e)$. If $T$ is a star tree then $\varphi_{FD}(T;s)=\varphi^*_{PD}(T;s)=s$ for all $s\in[0,1]$.

\begin{theorem}\label{thm1}
For every rooted tree $T$ \carola{as in Section~\ref{sec:effective}} and every $s\in[0,1]$ there is $\nu_0=\nu_0(T,s)>0$ such that for all $0<\nu<\nu_0$,
\begin{equation}\label{eqx}
\varphi_{FD}(T;s)\le\varphi^*_{PD}(T;s).
\end{equation}
\end{theorem}

Theorem~\ref{thm1} compares feature diversity with phylogenetic diversity computed from the saturating lengths $w(\ell(e))$, not from the original lengths $\ell(e)$. As $\nu\to0$ the two coincide, but for fixed $\nu$ they differ, and Example~\ref{ex:ultra} shows that the comparison with the original lengths can fail on a fixed tree. The restriction to small $\nu$ cannot be removed either.

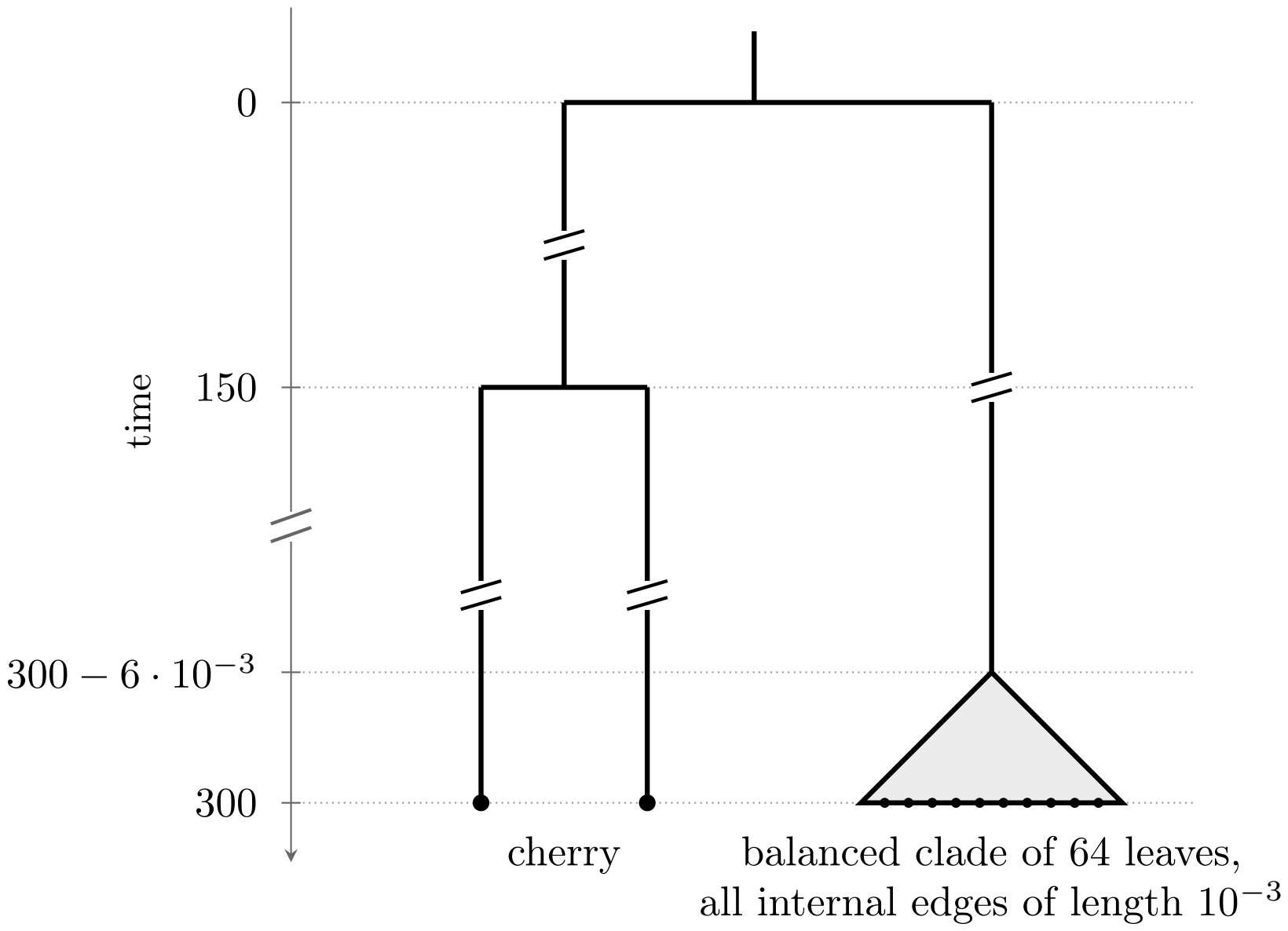
\begin{figure}[h]
\centering
\begin{tikzpicture}[x=1cm,y=1cm,
  edge/.style={line width=1.2pt},
  brk/.style={line width=0.8pt},
  lab/.style={font=\small},
  el/.style={font=\small,blue!60!black},
  guide/.style={densely dotted,black!40}]

\newcommand{\brk}[2]{%
  \fill[white] (#1-0.17,#2-0.12) rectangle (#1+0.17,#2+0.12);
  \draw[brk] (#1-0.17,#2-0.12) -- (#1+0.17,#2-0.02);
  \draw[brk] (#1-0.17,#2+0.02) -- (#1+0.17,#2+0.12);}

\draw[->,>=stealth,black!60] (-1.3,6.7) -- (-1.3,-0.5);

\foreach \y/\t in {
  5.9/0,
  3.5/150,
  1.1/{300-6\cdot10^{-3}},
  0/300
}{
  \draw[black!60] (-1.38,\y) -- (-1.22,\y);
  \node[lab,anchor=east] at (-1.45,\y) {$\t$};
  \draw[guide] (-1.2,\y) -- (6.3,\y);
}

\node[font=\footnotesize,rotate=90,anchor=south]
  at (-2.35,3.3) {time};

\fill[white] (-1.47,2.2) rectangle (-1.13,2.45);
\draw[brk,black!60] (-1.47,2.2) -- (-1.13,2.32);
\draw[brk,black!60] (-1.47,2.35) -- (-1.13,2.47);

\draw[edge] (2.6,5.9) -- (2.6,6.5);
\draw[edge] (1.0,5.9) -- (4.6,5.9);

\draw[edge] (1.0,5.9) -- (1.0,3.5);
\draw[edge] (0.3,3.5) -- (1.7,3.5);
\draw[edge] (0.3,3.5) -- (0.3,0);
\draw[edge] (1.7,3.5) -- (1.7,0);

\brk{1.0}{4.7}
\brk{0.3}{1.75}
\brk{1.7}{1.75}

\fill (0.3,0) circle (2pt);
\fill (1.7,0) circle (2pt);

\node[lab,anchor=north] at (1.0,-0.15) {cherry};

\draw[edge] (4.6,5.9) -- (4.6,1.1);
\brk{4.6}{3.5}

\draw[edge,fill=gray!15]
  (4.6,1.1) -- (3.5,0) -- (5.7,0) -- cycle;

\foreach \x in {3.7,3.9,4.1,4.3,4.5,4.7,4.9,5.1,5.3,5.5}{
  \fill (\x,0) circle (1.2pt);
}

\node[lab,anchor=north,align=center] at (4.6,-0.15)
  {balanced clade of $64$ leaves,\\
   all internal edges of length $10^{-3}$};

\end{tikzpicture}

\caption{The ultrametric tree of Remark~\ref{rem:ce} (not to scale). Time runs from $0$ at the root to $300$ at the leaves. Left: a cherry whose stem and pendant edges have length $150$. Right: a balanced clade of $64$ leaves with all internal edges of length $10^{-3}$, attached by a stem of length $300-6\cdot10^{-3}$. All leaves are at distance $300$ from the root. For $\nu=0.1$ and $s=0.03$, $\varphi^*_{PD}(T;s)=0.244<\varphi_{FD}(T;s)=0.305$.}
\label{fig:ce-tree}
\end{figure}

\begin{remark}\label{rem:ce}
Let $T$ be the ultrametric tree of height $300$ in Figure~\ref{fig:ce-tree}: a cherry \carola{(two leaves with a common parent)} whose stem and both pendant edges have length $150$, and a balanced clade of $64$ leaves whose internal edges have length $10^{-3}$, attached to the root by a stem of length $300-6\cdot10^{-3}$. For $\nu=0.1$ and $s=0.03$ the exact formulas give $\varphi^*_{PD}(T;s)=0.244<\varphi_{FD}(T;s)=0.305$, while $\varphi_{PD}(T;s)=0.367$. A feature born on the stem of the cherry has to persist for at least $150$ further time units to reach a leaf, which has probability at most $e^{-15}$, so such features are almost never counted in $\FD$. In $\PD^*$ the stem nevertheless carries the saturated weight $w(150)\approx1/\nu$, and it enters $\varphi^*_{PD}(T;s)$ with the low survival probability $1-\epsilon^2$ of a two-leaf clade. \carola{Such features lower} $\varphi^*_{PD}(T;s)$ but do not affect $\varphi_{FD}(T;s)$.
\end{remark}

\subsubsection{Cascades on a fixed tree: the effect of the catalyst}\label{sec:casc-fixed}
Theorem~\ref{thm:contagion}(ii) compares FD with PD under one and the same cascade. A different question is how the \carola{catalyst} changes the loss of PD\carola{, compared with the cascade with $f\equiv1$ and the same initial rates. For a fixed duration $t$ the latter is a generalised field-of-bullets (Section~\ref{sec:ec}). Below we stop both processes after the same number $k$ of extinctions instead, so the baseline is the sequential form of the generalised field-of-bullets, in which the next victim is always chosen among the remaining species with probability proportional to its initial rate.} On birth--death trees a catalyst accelerates the loss of PD (Figure~\ref{fig:phi-both}), but on a fixed tree the answer depends on the shape of the tree, and it does so in both directions. Proposition~\ref{lem:nosign-g} makes this explicit on the two rooted binary trees, each with four leaves, for the extinction of exactly $k=2$ species and a response that acts only between sister species. In the balanced tree $T_A$ the catalyst pushes the second extinction towards the sister of the first victim, so that both losses fall into one cherry and the surviving cherry retains little branch length. In the caterpillar tree $T_B$ the catalyst keeps the extinctions within the cherry and thereby protects the relict $x_4$, which carries the longest branch.

\begin{proposition}\label{lem:nosign-g}
Let every leaf $x_i$ carry its own initial extinction rate $\kappa_i>0$, let
\begin{align*}
    f(d) = \begin{cases}
        F, & d = 2\ell \text{ (the two leaves of a cherry)},\\
        1, & \text{otherwise},
    \end{cases}
\end{align*}
for $F > 1$, and let $k=2$. Write $\Delta:=\E(\PD(S^{(2)}))\big|_{f}-\E(\PD(S^{(2)}))\big|_{f\equiv1}$ for the difference in expected retained PD between the cascade and the \carola{cascade with $f \equiv 1$, both stopped after the second extinction}
\begin{enumerate}
\item[(a)] On the balanced tree $T_A=((x_1,x_2),(x_3,x_4))$ with pendant edges of length $\ell$ and internal edges of length $c>0$, $\Delta<0$.
\item[(b)] On the caterpillar tree $T_B=(((x_1,x_2),x_3),x_4)$ with pendant edges of length $\ell$ (cherry), $\ell+c$ ($x_3$), $\ell+c+b$ (the relict $x_4$) and internal edges $c$ and $b>0$, $\Delta>0$.
\end{enumerate}
The signs do not depend on the rates: catalysis lowers expected retained PD on $T_A$ and raises it on $T_B$ for every choice of species-specific risks.
\end{proposition}

The explicit expressions for $\Delta$ and the proof are given in Section~\ref{sec:proofs}. Whether a cascade helps or harms PD therefore depends on where the close relatives sit in the tree, which is why Theorem~\ref{thm:contagion}(ii) is a statement about the birth--death distribution and not about individual trees.

\section{Proofs}\label{sec:proofs}

{In this section we establish} Proposition~\ref{prop:mono}, Theorem~\ref{thm:contagion}(i), Proposition~\ref{prop:fd-interp}\ref{interp-iii}, Theorem~\ref{thm1} and Proposition~\ref{lem:nosign-g}. \carola{The proofs of the other, more technical results, including Theorem~\ref{thm:contagion}(ii), are provided in the \supp.}

\subsection{The survival probability $R^s_\tau$}

\citet{overwater2023} consider a linear birth--death process with birth rate $\lambda$ and death rate $\theta$ started from one individual, sample each individual present at time $\tau$ independently with probability $s$, and let $R^s_\tau(\lambda,\theta)$ be the probability that at least one sampled individual exists. They state
\begin{equation}\label{eq:51}
R^s_\tau(\lambda,\theta)=
\begin{cases}
\dfrac{s(\lambda-\theta)}{s\lambda+\bigl(\lambda(1-s)-\theta\bigr)e^{(\theta-\lambda)\tau}}, & \lambda\neq\theta,\\[3ex]
\dfrac{s}{1+\lambda s\tau}, & \lambda=\theta.
\end{cases}
\end{equation}
Throughout, $R^s_\tau$ abbreviates $R^s_\tau(\lambda,\theta)$ with $a=\theta/\lambda$ and $\alpha=\lambda(1-a)\tau=(\lambda-\theta)\tau$. Define, for $a\ne1$,
\begin{equation}\label{eq:qa}
\sigma_a(\tau):=\frac{1-a}{1-ae^{-\alpha}},\qquad
q_a(\tau):=\frac{e^{\alpha}-1}{e^{\alpha}-a},\qquad
\psi_s(q):=\frac{1}{1-q(1-s)},
\end{equation}
and for $a=1$: $\sigma_1(\tau):=1/(1+\lambda\tau)$, $q_1(\tau):=\lambda\tau/(1+\lambda\tau)$.

\begin{lemma}\label{lem:Rs}
For all $\tau>0$, $a\ge0$ and $s\in(0,1]$,
\begin{equation}\label{eq:Rs}
R^s_\tau=\sigma_a(\tau)\cdot s\,\psi_s\bigl(q_a(\tau)\bigr)=\sigma_a(\tau)\cdot\frac{s}{1-q_a(\tau)(1-s)} .
\end{equation}
In particular $R^1_\tau=\sigma_a(\tau)$.
\end{lemma}
\begin{proof}
Case $a\ne1$. Dividing numerator and denominator of equation~\eqref{eq:51} by $\lambda$ and multiplying both by $e^{\alpha}$ gives
\[
R^s_\tau=\frac{s(1-a)e^{\alpha}}{s(e^{\alpha}-1)+(1-a)} .
\]
Since $\sigma_a(\tau)=(1-a)e^{\alpha}/(e^{\alpha}-a)$ and $s(e^{\alpha}-1)+(1-a)=(e^{\alpha}-a)-(1-s)(e^{\alpha}-1)$, dividing numerator and denominator by $e^{\alpha}-a$ yields
\[
R^s_\tau=\sigma_a(\tau)\cdot\frac{s}{1-(1-s)\,\dfrac{e^{\alpha}-1}{e^{\alpha}-a}}=\sigma_a(\tau)\cdot\frac{s}{1-q_a(\tau)(1-s)} .
\]
Case $a=1$. From the second line of equation~\eqref{eq:51},
\[
R^s_\tau=\frac{s}{1+\lambda s\tau}
=\frac{1}{1+\lambda\tau}\cdot\frac{s}{1-\frac{\lambda\tau}{1+\lambda\tau}(1-s)}
=\sigma_1(\tau)\cdot\frac{s}{1-q_1(\tau)(1-s)} .
\]
Setting $s=1$ gives $\psi_1\equiv1$ and hence $R^1_\tau=\sigma_a(\tau)$.
\end{proof}
\subsection{The family $\varphi_\theta$ as an expectation}

Define
\begin{equation}\label{eq:psi}
\hat\pi_\theta(\dd\tau):=\frac{e^{-(\lambda-\mu)\tau}\sigma_a(\tau)\dd\tau}{\int_0^\infty e^{-(\lambda-\mu)\tau'}\sigma_a(\tau')\dd\tau'} .
\end{equation}
Then, starting from equation~\eqref{eq:phitheta} and writing $Z_\theta:=\int_0^\infty e^{-(\lambda-\mu)\tau'}\sigma_a(\tau')\dd\tau'$ for the normalising constant,
\begin{equation}\label{eq:erw}
\begin{aligned}
\varphi_\theta(s)
&=\lim_{t_0\to\infty}\frac{\int_0^{t_0}e^{-(\lambda-\mu)\tau}R^s_\tau\dd\tau}{\int_0^{t_0}e^{-(\lambda-\mu)\tau}R^1_\tau\dd\tau}\\
&=\frac{\int_0^\infty e^{-(\lambda-\mu)\tau}R^s_\tau\dd\tau}{\int_0^\infty e^{-(\lambda-\mu)\tau}R^1_\tau\dd\tau}
&&\text{both integrals converge, see below}\\
&=\frac{\int_0^\infty e^{-(\lambda-\mu)\tau}\,\sigma_a(\tau)\,\dfrac{s}{1-q_a(\tau)(1-s)}\dd\tau}{\int_0^\infty e^{-(\lambda-\mu)\tau}\,\sigma_a(\tau)\dd\tau}
&&\text{by equation~\eqref{eq:Rs}}\\
&=s\int_0^\infty\psi_s\bigl(q_a(\tau)\bigr)\,\frac{e^{-(\lambda-\mu)\tau}\sigma_a(\tau)}{Z_\theta}\dd\tau
&&\text{by equation~\eqref{eq:qa}}\\
&=s\int_0^\infty\psi_s\bigl(q_a(\tau)\bigr)\,\hat\pi_\theta(\dd\tau)
&&\text{by equation~\eqref{eq:psi}}\\
&=s\cdot\E_{\tau\sim\hat\pi_\theta}\!\Bigl(\psi_s\bigl(q_a(\tau)\bigr)\Bigr).
\end{aligned}
\end{equation}
The second equality uses that $\sigma_a$ is bounded (it converges to $1-a$ for $a<1$ and to $0$ for $a\ge1$) and $\lambda>\mu$, so both integrands are dominated by a multiple of $e^{-(\lambda-\mu)\tau}$ and the integrals over $[0,t_0]$ converge as $t_0\to\infty$ to the integrals over $[0,\infty)$. The probability measure $\hat\pi_\theta$ \carola{(the normalised version of the weight $\pi_\theta(\tau)=e^{-(\lambda-\mu)\tau}R^1_\tau(\lambda,\theta)$ used in the \supp)} is the age distribution of a diversity unit chosen uniformly among those alive at the present: $e^{-(\lambda-\mu)\tau}\sigma_a(\tau)$ is, up to a constant, the expected number of units of age $\tau$ whose carrier process is alive.

\subsection{Three monotonicity lemmas}

\carola{The proof of Proposition~\ref{prop:mono} uses three monotonicity properties of the quantities in equation~\eqref{eq:qa}, which have the following meaning for a birth--death process with rates $(\lambda,\theta)$ started from one individual, where $a=\theta/\lambda$: $\sigma_a(\tau)$ is the probability that the process is alive at time $\tau$, and, given that it is alive, the number of individuals at time $\tau$ is geometric, $\pr(N^\theta_\tau=k\mid N^\theta_\tau\ge1)=(1-q_a(\tau))\,q_a(\tau)^{k-1}$ for $k\ge1$ \citep{kendall1948}, so that a larger $q_a(\tau)$ means more carriers. Lemma~A says that an older diversity unit has more carriers, Lemma~B that at a given age a unit with a larger death rate has fewer carriers, and Lemma~C that units with a larger death rate are younger.}

\begin{lemA}
For fixed $a$, the function $\tau\mapsto q_a(\tau)$ is increasing.
\end{lemA}
\begin{proof}
Recall $\alpha = \lambda(1-a)\tau$. For $a\ne1$: $\frac{\dd q}{\dd \alpha}=\frac{e^{\alpha}(e^{\alpha}-a)-(e^{\alpha}-1)e^{\alpha}}{(e^{\alpha}-a)^2}=\frac{(1-a)e^{\alpha}}{(e^{\alpha}-a)^2}$, hence
$\frac{\dd q}{\dd\tau}=\frac{\dd q}{\dd \alpha}\,\lambda(1-a)=\frac{\lambda(1-a)^2e^{\alpha}}{(e^{\alpha}-a)^2}>0$. For $a=1$, $q_1$ is obviously increasing.
\end{proof}

\begin{lemB}
For fixed $\tau>0$, the function  $a\mapsto q_a(\tau)$ is strictly decreasing, and $q_a(\tau)\to0$ as $a\to\infty$.
\end{lemB}
\begin{proof}
$1-q=\frac{(e^{\alpha}-a)-(e^{\alpha}-1)}{e^{\alpha}-a}=\frac{1-a}{e^{\alpha}-a}$, so $q=1-1/m$ with $m_a(\tau):=\frac{e^{\alpha}-a}{1-a}$. With $b:=1-a$, $u:=\lambda\tau>0$, $\alpha=ub$, $a=1-b$:
\[
m=\frac{e^{ub}-1+b}{b}=1+\frac{e^{ub}-1}{b}=1+u\int_0^1e^{ubt}\dd t.
\]
For $t\in(0,1]$ the map $b\mapsto e^{ubt}$ is strictly increasing, so $m$ is strictly increasing in $b$, i.e.\ strictly decreasing in $a$. This holds for all $b\in\mathbb R$ and is continuous at $b=0$ ($m=1+u$). Since $m\ge1$, $1/m$ is strictly increasing and $q=1-1/m$ strictly decreasing in $a$. As $a\to\infty$, $b\to-\infty$ and $m\to1$, so $q_a(\tau)\to0$.
\end{proof}

\begin{lemC}
For $0\le\theta_1<\theta_2$ \carola{and $a_i=\theta_i/\lambda$, the ratio $\tau\mapsto \sigma_{a_2}(\tau)/\sigma_{a_1}(\tau)$ is strictly decreasing on $(0,\infty)$. Consequently,} $\hat\pi_{\theta_2}([c,\infty))\le\hat\pi_{\theta_1}([c,\infty))$ for all $c\ge0$.
\end{lemC}
\begin{proof}
Write $a_i=\theta_i/\lambda$ and let $f_i(\tau)=p_i\,e^{-(\lambda-\mu)\tau}\sigma_{a_i}(\tau)$ be the density of $\hat\pi_{\theta_i}$, where $p_i>0$ is the normalising constant.

\emph{Step 1: reduction to a likelihood ratio.} Set $L(\tau):=f_2(\tau)/f_1(\tau)=(p_2/p_1)\,\sigma_{a_2}(\tau)/\sigma_{a_1}(\tau)$. By \citet[Thm.~1.C.1 and Thm.~1.B.1]{shaked2007}, if $L$ is non-increasing on $[0,\infty)$, then $\hat\pi_{\theta_2}([c,\infty))\le\hat\pi_{\theta_1}([c,\infty))$ for every $c\ge0$.

\emph{Step 2: reduction to a derivative.} $L$ is non-increasing if and only if $\log L$ is non-increasing, and since $p_2/p_1$ is constant this holds if and only if
\[
\partial_\tau\log \sigma_{a_2}(\tau)\le\partial_\tau\log \sigma_{a_1}(\tau)\qquad\text{for all }\tau>0 .
\]
So it suffices to show that $a\mapsto\partial_\tau\log \sigma_a(\tau)$ is non-increasing on $[0,\infty)$ for every fixed $\tau>0$.

\emph{Step 3: computing the derivative.} Recall $\sigma_a(\tau)=(1-a)/(1-ae^{-\alpha})$ with $\alpha=\lambda(1-a)\tau$, hence $\partial_\tau e^{-\alpha}=-\lambda(1-a)e^{-\alpha}$. For $a<1$ numerator and denominator are positive. For $a>1$ we have $\alpha<0$, so $e^{-\alpha}>1$ and $ae^{-\alpha}>1$, and both numerator and denominator are negative. In either case $\sigma_a>0$ and $\log \sigma_a=\log|1-a|-\log|1-ae^{-\alpha}|$. Since $\partial_\tau\log|y(\tau)|=y'(\tau)/y(\tau)$ regardless of the sign of $y$,
\begin{align*}
\partial_\tau\log \sigma_a
&=-\frac{\partial_\tau(1-ae^{-\alpha})}{1-ae^{-\alpha}}
=-\frac{-a\cdot(-\lambda(1-a)e^{-\alpha})}{1-ae^{-\alpha}}\\
&=-\frac{\lambda a(1-a)e^{-\alpha}}{1-ae^{-\alpha}}
=-\frac{\lambda a(1-a)}{e^{\alpha}-a} .
\end{align*}
Using $m_a(\tau)=(e^{\alpha}-a)/(1-a)$ from the proof of Lemma~B this reads
\[
\partial_\tau\log \sigma_a(\tau)=-\lambda\,\frac{a}{m_a(\tau)} .
\]
For $a=1$ the same formula holds by continuity.

\emph{Step 4: monotonicity in $a$.} By Lemma~B, $m_a(\tau)\ge1>0$ and $a\mapsto m_a(\tau)$ is strictly decreasing, so $a\mapsto1/m_a(\tau)$ is strictly increasing and positive. For $0\le a_1<a_2$ therefore
\[
\frac{a_1}{m_{a_1}(\tau)}\le\frac{a_2}{m_{a_1}(\tau)}<\frac{a_2}{m_{a_2}(\tau)} ,
\]
where the first inequality uses $a_1\le a_2$ and $1/m_{a_1}>0$, and the second uses $1/m_{a_1}<1/m_{a_2}$ and $a_2>0$. Multiplying by $-\lambda<0$ reverses the inequalities and gives $\partial_\tau\log \sigma_{a_2}<\partial_\tau\log \sigma_{a_1}$ for every $\tau>0$. By Step~2 the likelihood ratio $L$ is strictly decreasing, \carola{which is the first claim,} and by Step~1 the stochastic order follows.
\end{proof}

\subsection{Proofs of Proposition~\ref{prop:mono}, Theorem~\ref{thm:contagion}(i) and Proposition~\ref{prop:fd-interp}\ref{interp-iii}}

\begin{proof}[Proof of Proposition~\ref{prop:mono}]
Fix $s\in(0,1)$ and $0\le\theta_1<\theta_2$, and write $a_i=\theta_i/\lambda$, so $0\le a_1<a_2$. By equation~\eqref{eq:erw}, $\varphi_{\theta_i}(s)=s\,\E_{\tau\sim\hat\pi_{\theta_i}}(\psi_s(q_{a_i}(\tau)))$, so it suffices to show
\[
\E_{\tau\sim\hat\pi_{\theta_2}}\!\Bigl(\psi_s\bigl(q_{a_2}(\tau)\bigr)\Bigr)
\;\overset{(1)}{<}\;
\E_{\tau\sim\hat\pi_{\theta_2}}\!\Bigl(\psi_s\bigl(q_{a_1}(\tau)\bigr)\Bigr)
\;\overset{(2)}{\le}\;
\E_{\tau\sim\hat\pi_{\theta_1}}\!\Bigl(\psi_s\bigl(q_{a_1}(\tau)\bigr)\Bigr).
\]

\emph{Step (1):} Fix $\tau>0$. By Lemma~B, $q_{a_2}(\tau)<q_{a_1}(\tau)$, and both values lie in $[0,1)$. Moreover, $q\mapsto \psi_s(q)$ is strictly increasing on $[0,1)$, hence
$\psi_s(q_{a_2}(\tau))<\psi_s(q_{a_1}(\tau))$ for all $\tau>0$. Since $\hat\pi_{\theta_2}$ has a positive density on $(0,\infty)$, the expectations are strictly ordered.

\emph{Step (2):} \carola{By \citet[equation~(1.A.7)]{shaked2007}, two probability measures $\hat\pi'$ and $\hat\pi$ on $[0,\infty)$ with $\hat\pi'([c,\infty))\le\hat\pi([c,\infty))$ for all $c\ge0$ satisfy $\E_{\tau\sim\hat\pi'}(g(\tau))\le\E_{\tau\sim\hat\pi}(g(\tau))$ for every bounded non-decreasing function $g$. We verify the hypotheses for $\hat\pi'=\hat\pi_{\theta_2}$, $\hat\pi=\hat\pi_{\theta_1}$ and $g=\psi_s\circ q_{a_1}$.}
\begin{itemize}
\item $\hat\pi_{\theta_2}([c, \infty))\leq \hat\pi_{\theta_1}([c, \infty))$: this is Lemma~C, applied to $\theta_1<\theta_2$.
\item $g$ is non-decreasing: $\tau\mapsto q_{a_1}(\tau)$ is increasing by Lemma~A, and $\psi_s$ is strictly increasing on $[0,1)$.
\item $g$ is bounded: $0<g(\tau)=\psi_s(q_{a_1}(\tau))\le\psi_s(1)=1/s$, since $q_{a_1}(\tau)\in[0,1)$ and $\psi_s$ is increasing.
\end{itemize}
\carola{Hence} $\E_{\tau\sim\hat\pi_{\theta_2}}(g(\tau))\le\E_{\tau\sim\hat\pi_{\theta_1}}(g(\tau))$, which is (2). Hence $\varphi_{\theta_2}(s)<\varphi_{\theta_1}(s)$, and with $\theta_1=\mu$, $\theta_2=\mu+\nu$ the gap $\varphi_\mu(s)-\varphi_{\mu+\nu}(s)$ is strictly increasing in $\nu$.
\end{proof}

\begin{proof}[Proof of Theorem~\ref{thm:contagion}(i)]
By Lemma~\ref{lem:id}, $\varphi_{FD}(s)=\varphi_{\mu+\nu}(s)$ and $\varphi_{PD}(s)=\varphi_\mu(s)$. Since $\nu>0$ we have $\mu<\mu+\nu$, and Proposition~\ref{prop:mono} with $\theta_1=\mu$, $\theta_2=\mu+\nu$ gives $\varphi_{FD}(s)=\varphi_{\mu+\nu}(s)<\varphi_\mu(s)=\varphi_{PD}(s)$.
\end{proof}

\begin{proof}[Proof of Proposition~\ref{prop:fd-interp}\ref{interp-iii}]
Under the field-of-bullets every species survives with probability $s$ independently of the tree, so $\varphi_{SR}(s)=s$. By Lemma~\ref{lem:id} and equation~\eqref{eq:erw}, $\varphi_\theta(s)=s\,\E_{\tau\sim\hat\pi_\theta}(\psi_s(q_a(\tau)))$ with $\psi_s(q)=1/(1-q(1-s))>1$ for $q\in(0,1)$. Since $q_a(\tau)>0$ for $\tau>0$, this gives $\varphi_\theta(s)>s$ for every $\theta\ge0$, in particular $\varphi_{FD}(s)=\varphi_{\mu+\nu}(s)>s=\varphi_{SR}(s)$. The inequality $\varphi_{FD}(s)<\varphi_{PD}(s)$ is Theorem~\ref{thm:contagion}(i).
\end{proof}

\subsection{Proof of Theorem~\ref{thm1}}
\begin{proof}[Proof of Theorem~\ref{thm1}]
Write $w_e:=w(\ell(e))$. A feature present at $v_e$ and carried by $k$ leaves is lost from $\cS$ with probability $\epsilon^k$, so
\[
\varphi^*_{PD}(T;s)=1-\frac{\sum_ew_e\,\epsilon^{n_e}}{\sum_ew_e},\qquad
\varphi_{FD}(T;s)=1-\frac{\sum_ew_e\sum_{k=1}^{n_e}\Phi_e(k)\,\epsilon^k}{\sum_ew_e\sum_{k=1}^{n_e}\Phi_e(k)} .
\]
Both sides of equation~\eqref{eqx} are equal for $s\in\{0,1\}$, so let $s\in(0,1)$. Multiplying out the positive denominators, equation~\eqref{eqx} is equivalent to
\begin{equation}\label{eq0}
\frac{\sum_ew_e\sum_{k=1}^{n_e}\Phi_e(k)\,\epsilon^k}{\sum_ew_e\,\epsilon^{n_e}}\ \ge\ \frac{\sum_ew_e\sum_{k=1}^{n_e}\Phi_e(k)}{\sum_ew_e} .
\end{equation}
For positive numbers $(a_e)_{e \in E_T}$ and $(b_e)_{e \in E_T}$ one has 
$$\min_{e\in E_T}\frac{a_e}{b_e}\ \le\ \frac{\sum_{e\in E_T}a_e}{\sum_{e\in E_T}b_e}\ \le\ \max_{e\in E_T}\frac{a_e}{b_e}$$ \citep[see][equation~(5.17)]{steelecauchy}. \carola{We apply the lower bound to the left-hand side of equation~\eqref{eq0}, with $a_e=w_e\sum_{k=1}^{n_e}\Phi_e(k)\,\epsilon^k$ and $b_e=w_e\,\epsilon^{n_e}$, and the upper bound to its right-hand side, with $a_e=w_e\sum_{k=1}^{n_e}\Phi_e(k)$ and $b_e=w_e$. With $\gamma_e:=\sum_{k=1}^{n_e}\Phi_e(k)\,\epsilon^{k-n_e}$ this gives}
\begin{align*}
\frac{\sum_ew_e\sum_{k=1}^{n_e}\Phi_e(k)\,\epsilon^k}{\sum_ew_e\,\epsilon^{n_e}}\ &\ge\ \min_e\frac{w_e\sum_{k=1}^{n_e}\Phi_e(k)\,\epsilon^k}{w_e\,\epsilon^{n_e}}=\min_e\gamma_e,\\
\frac{\sum_ew_e\sum_{k=1}^{n_e}\Phi_e(k)}{\sum_ew_e}\ &\le\ \max_e\frac{w_e\sum_{k=1}^{n_e}\Phi_e(k)}{w_e}=\max_e\sum_{k=1}^{n_e}\Phi_e(k)\ \le\ 1 ,
\end{align*}
\carola{the last step because $\sum_{k=0}^{n_e}\Phi_e(k)=1$.}
It therefore suffices to show that $\gamma_e\ge1$ for every edge $e$ when $\nu$ is small. For a pendant edge, $\Phi_e(1)=1$ and $\gamma_e=1$. For a non-pendant edge let $\mathcal L_e:=\sum_{e'\text{ below }e}\ell(e')$ be the total length of the subtree below $e$. The feature reaches all $n_e$ leaves if and only if it is lost nowhere in this subtree, and\carola{, because $v_e$ has at least two children,} it reaches no leaf only if it is lost on at least two different branches below $v_e$, so
\begin{equation}\label{eq3}
\Phi_e(n_e)=e^{-\nu\mathcal L_e},\qquad \Phi_e(0)=O(\nu^2)\quad(\nu\to0),\qquad
\sum_{k=1}^{n_e-1}\Phi_e(k)=1-e^{-\nu\mathcal L_e}-\Phi_e(0).
\end{equation}
Using $\epsilon^{k-n_e}\ge\epsilon^{-1}$ for $1\le k\le n_e-1$,
\[
\gamma_e\ \ge\ \epsilon^{-1}\sum_{k=1}^{n_e-1}\Phi_e(k)+e^{-\nu\mathcal L_e}
=1+\bigl(1-e^{-\nu\mathcal L_e}\bigr)\Bigl(\frac1\epsilon-1\Bigr)-\frac{\Phi_e(0)}{\epsilon}
=1+\nu\mathcal L_e\Bigl(\frac1\epsilon-1\Bigr)+O(\nu^2),
\]
which exceeds $1$ for all sufficiently small $\nu>0$, since $\mathcal L_e>0$ and $\epsilon<1$. The threshold $\nu_0$ depends on $T$ through the lengths $\mathcal L_e$ and on $s$ through $\epsilon$. \carola{The assumption that every vertex below the root has at least two children is needed for $\Phi_e(0)=O(\nu^2)$: below a vertex with a single child one loss suffices, and $\Phi_e(0)$ is of order $\nu$.}
\end{proof}

\subsection{Proof of Proposition~\ref{lem:nosign-g}}

Write $\kappa_{\mathrm{tot}}=\kappa_1+\kappa_2+\kappa_3+\kappa_4$. The explicit expressions are: in case (a), writing $s(i)$ for the sister of $x_i$ and $\rho_i$ for the sum of the rates of the other cherry,
\[
\Delta
=-\frac{c\,(F-1)}{\kappa_{\mathrm{tot}}}\sum_{i=1}^{4}\frac{\kappa_i\,\kappa_{s(i)}\,\rho_i}{\bigl(F\kappa_{s(i)}+\rho_i\bigr)\bigl(\kappa_{s(i)}+\rho_i\bigr)}\;<\;0 ,
\]
and in case (b), writing $\rho=\kappa_3+\kappa_4$,
\[
\Delta=\frac{b\,\kappa_4\,(F-1)\,\kappa_1\kappa_2}{\kappa_{\mathrm{tot}}}\Bigl[\frac{1}{(\kappa_2+\rho)(F\kappa_2+\rho)}+\frac{1}{(\kappa_1+\rho)(F\kappa_1+\rho)}\Bigr]\;>\;0 .
\]

\begin{proof}
Under both models the first extinction is $x_i$ with probability $\kappa_i/\kappa_{\mathrm{tot}}$. Only the second extinction depends on $f$.

(a) If $x_i$ dies first, its sister has rate $F\kappa_{s(i)}$ and the other cherry keeps total rate $\rho_i$. The second victim is the sister with probability $F\kappa_{s(i)}/(F\kappa_{s(i)}+\rho_i)$, leaving the other cherry with $\PD=2\ell+c$. Otherwise a cross pair (one species from each cherry) survives with $\PD=2\ell+2c$. Hence
\[
\E(\PD(S^{(2)}))\big|_f=2\ell+2c-c\sum_i\frac{\kappa_i}{\kappa_{\mathrm{tot}}}\cdot\frac{F\kappa_{s(i)}}{F\kappa_{s(i)}+\rho_i},
\]
and the \carola{baseline} value is the same expression with $F=1$. Subtracting and using $\frac{F\kappa}{F\kappa+\rho}-\frac{\kappa}{\kappa+\rho}=\frac{(F-1)\kappa\rho}{(F\kappa+\rho)(\kappa+\rho)}$ gives the formula. Every term is positive for $F>1$.

(b) The pairs have $\PD=2\ell+c+b$ for $\{x_1,x_2\}$, $2\ell+2c+b$ for $\{x_i,x_3\}$, and $2\ell+2c+2b$ for every pair containing $x_4$. If $x_3$ or $x_4$ dies first, no rate changes, so these cases contribute equally to both models. If $x_1$ dies first, the rates are $(F\kappa_2,\kappa_3,\kappa_4)$ and the only outcome with $\PD<2\ell+2c+2b$ is the death of $x_4$, with probability $\kappa_4/(F\kappa_2+\rho)$, which leaves $\{x_2,x_3\}$ and loses $b$. Hence the contribution of this case is $\frac{\kappa_1}{\kappa_{\mathrm{tot}}}\bigl(2\ell+2c+2b-\frac{b\,\kappa_4}{F\kappa_2+\rho}\bigr)$, and symmetrically for $x_2$ first. Subtracting the $F=1$ values,
\[
\Delta=\frac{b\,\kappa_4}{\kappa_{\mathrm{tot}}}\Bigl[\kappa_1\Bigl(\frac1{\kappa_2+\rho}-\frac1{F\kappa_2+\rho}\Bigr)+\kappa_2\Bigl(\frac1{\kappa_1+\rho}-\frac1{F\kappa_1+\rho}\Bigr)\Bigr],
\]
and $\frac1{\kappa+\rho}-\frac1{F\kappa+\rho}=\frac{(F-1)\kappa}{(\kappa+\rho)(F\kappa+\rho)}$ gives the formula, positive for $F>1$.
\end{proof}

\section{Discussion}\label{sec:discussion}

Under a catalytic extinction cascade on a birth--death tree, feature diversity is lost faster than phylogenetic diversity. The proof of Theorem~\ref{thm:contagion} identifies two reasons, which also explain the field-of-bullets case. First, features are younger than branch points, because their carriers are lost at the larger rate $\mu+\nu$, and young diversity units are easier to wipe out because they sit above fewer species. Second, at equal age a feature survives less well than a branch point, because its carriers form a subset of the clade below the branch point. Catalysis changes neither direction, since killing related species together harms a set of carriers at least as much as it harms the clade that contains them. In this sense the phylogenetic gambit is conservative: a plan that retains a given fraction of PD retains, in expectation, no more than that fraction of FD. For the parameters of Figure~\ref{fig:phi-both}, when the field-of-bullets has removed half of the species, about $70\%$ of PD but only \carola{$54\%$} of FD remain, and a moderate catalyst widens the gap.

Both hypotheses of Theorem~\ref{thm:contagion}(ii) are needed. On a fixed tree the inequality fails when a relict species on a long pendant edge sits next to compact young clades (Example~\ref{ex:ultra}). Such trees are rare under the birth--death model, and no simulated Yule tree violates the inequality (Figure~\ref{fig:fixed}). More important for applications is the second failure: if initial rates depend on the shape of the tree, so that species in large clades are safe, FD can be retained better than PD even without catalysis (Section~\ref{sec:rates}). \carola{IUCN} Red List categories are phylogenetically correlated, and if the correlation runs along clade size Theorem~\ref{thm:contagion}(ii) does not apply. The failure is not caused by phylogenetic correlation as such: the proof of Theorem~\ref{thm:contagion}(ii) tolerates the correlation that the cascade itself generates, and \carola{\citet{lambert2013} showed that, for the field-of-bullets on a birth--death tree, i.i.d.\ extinction probabilities are equivalent to a constant extinction probability equal to their mean.}

 Species richness is the diversity unit of age zero, and the monotonicity behind Theorem~\ref{thm:contagion}(ii) gives $\varphi_{SR}^f\le\varphi^f_{PD}$ under every catalyst, \carola{strict if $\Pi_0<\infty$ almost surely. This is} the cascade version of the observation of \citet{nee1997}. Feature diversity interpolates between the two: it behaves like PD when features are rarely lost and like species richness when they are lost quickly.

 We restricted Theorem~\ref{thm:contagion}(ii) to catalysts, {where} $f\ge1$ non-increasing. The proof uses $f\ge1$ through Lemma~\ref{S:pf:comparison} of the \supp, which says that additional {extinctions can never decrease the extinction rates of other species.} 
 One could also consider `inhibition' where $f\le1$. In other words, extinctions {\em lessen} the extinction rate of closely related species.  We do not know whether the inequality of Theorem~\ref{thm:contagion}(ii)  holds for inhibitions. Simulations with $f(d)=1+ce^{-d/D}$, $-1<c<0$, show no violation (we found $\varphi^f_{FD}\le\varphi^f_{PD}$ in every case tried), so we conjecture that it does. However, a proof would require a different \carola{argument, because Lemma~\ref{S:pf:sandwich} of the \supp\ compares} the clade of a feature with the same clade with some species removed, and removing species helps the remaining ones under catalysis but harms them under inhibition. Biologically, inhibition corresponds to competitive release and is {presumably rarer than catalysis, since close relatives are often allopatric and threatened species are weak competitors by virtue of having small population sizes (Arne Mooers, pers. comm.)}

 Our results suggest further lines of investigation. {Firstly, the inequality $\varphi_{SR}\le\varphi_{FD}$ holds for the field-of-bullets and in both limits $\nu\to0$ and $\nu\to\infty$ under every catalyst (Proposition~\ref{prop:fd-interp}). Establishing this for all positive values of $\nu$ seems a natural question.}
 
 {Also, the proof of Theorem~\ref{thm:contagion}(ii) uses the birth--death model \carola{in two places: through the coalescent point process, with i.i.d.\ node depths of tail $1/W$, and through the explicit survival probability $R^1_\tau$, which enters the comparison of the ages of features and of branch points (Lemma~C and Lemma~\ref{S:pf:weights} of the \supp). The coalescent point process representation also} covers birth--death processes with time-dependent rates and other models with i.i.d.\ depths \citep{lambert2013b}. Theorem~\ref{thm:contagion}(ii) should extend to such a model provided that the second ingredient remains true, that is, provided that the probability that a feature which arises at height $\tau$ on the reconstructed tree is carried by at least one extant species is non-increasing in $\tau$.}

 {Finally, the inequality between relative feature diversity and phylogenetic diversity may hold under conditions that exclude safety in numbers, for instance when the initial rate of a species is a non-increasing function of the size of its clade of a fixed age. Characterising such rate models would clarify which empirical risk assignments are compatible with using PD as a proxy for FD.}

\bigskip

\noindent
\textbf{Declaration of Conflicts of Interest} \\
The authors declare that there are no conflicts of interest.\\
\noindent
\textbf{Use of Artificial Intelligence} \\
\noindent
The authors used Claude to write parts of the Python code for the simulations, to write the code (TikZ and Python) that produces the figures from hand-drawn sketches by the authors, and to suggest and draft parts of the proofs. All statements and proofs were checked by the authors, who take full responsibility for the content. Claude was also used to improve the wording. \\
\noindent
\textbf{Data Availability} \\
\noindent
The code to reproduce the figures is available at \url{https://github.com/CarolaHeinzel/Phylogenies_Cascade}.\\
\noindent
\textbf{Funding} \\
\noindent
Carola Heinzel was funded by the Deutsche Forschungsgemeinschaft (DFG, German Research Foundation) -- Project-ID 499552394 -- SFB Small Data.
Mike Steel was funded by the NZ Marsden Fund (23-UOC-003)

\bibliographystyle{plainnat}
\bibliography{christchurch}

\appendix

\section{Setting and results of the Appendix}\label{S:sec:setting}

This appendix contains the proofs of the results of the main text on extinction cascades on birth--death trees. \carola{Section~\ref{S:sec:recall} fixes the conventions. The model is that of Section~\ref{sec:model} and is not repeated here.} Section~\ref{S:sec:overview} lists the results that are proved.

\subsection{The model}\label{S:sec:recall}

\carola{Recall the model and the notation of Section~\ref{sec:model}: the reconstructed birth--death tree $T_{t_0}$ with leaf set $L_{t_0}$, distances $d(x,y)$ and clades of age $\tau$ (Section~\ref{sec:tree}), the gain--loss process of features with gain rate $r$ and loss rate $\nu$, the measures $\FD$ and $\PD$, and the diversity units of age $\tau$ with death rate $\theta=\mu$ (points on branches) or $\theta=\mu+\nu$ (features) (Section~\ref{sec:features}), and the field-of-bullets and the extinction cascade with response $f$, update rule in equation~\eqref{eq:update}, equal or i.i.d.\ initial rates and survivors $S(T_{t_0})$, respectively $S_t(T_{t_0})$ (Section~\ref{sec:ec}). The heights $H_i$ of the most recent common ancestors of consecutive leaves in the coalescent point process are called \emph{depths}, and their law is given in equation~\eqref{eq:W}. For $\theta\ge0$, $N^\theta_\tau$ is the number of individuals at time $\tau$ in a birth--death process with birth rate $\lambda$ and death rate $\theta$ started from one individual, and $R^1_\tau(\lambda,\theta)=\pr(N^\theta_\tau\ge1)$ is its survival probability, given explicitly in equation~\eqref{S:pf:eq-R}.}

\paragraph{Retained fractions.} \carola{Recall from Section~\ref{sec:quantities} and Definition~\ref{def:sr} that} the retained fractions of phylogenetic diversity, feature diversity and species richness under the cascade with response $f$ are
\begin{equation}\label{S:eq:phi-s}
\varphi^f_{PD}(t)=\lim_{t_0\to\infty}\frac{\E\bigl(\PD(S_t(T_{t_0}))\bigr)}{\E\bigl(\PD(L_{t_0})\bigr)},
\varphi^f_{FD}(t)=\lim_{t_0\to\infty}\frac{\E\bigl(\FD(S_t(T_{t_0}))\bigr)}{\E\bigl(\FD(L_{t_0})\bigr)},
\varphi^f_{SR}(t)=\lim_{t_0\to\infty}\frac{\E\bigl(|S_t(T_{t_0})|\bigr)}{\E\bigl(|L_{t_0}|\bigr)},
\end{equation}
with expectations over the tree, the features, the initial rates and the cascade. That these limits exist is part of Lemmas~\ref{S:pf:repr} and~\ref{S:lem:sr-rep-supp}. For the field-of-bullets we write $\varphi_{PD}(s)$, $\varphi_{FD}(s)$ and $\varphi_{SR}(s)$ for the same quotients with $S(T_{t_0})$ in place of $S_t(T_{t_0})$.

\paragraph{Conventions.} Throughout, $\lambda>\mu\ge0$, $\nu>0$, $f\ge1$ and the initial rates are equal or i.i.d. The proofs work on a tree with infinitely many leaves, the bi-infinite coalescent point process of Definition~\ref{S:def:mcpp}. On this tree $S_t$, without argument, denotes the survivors of the cascade (Definition~\ref{S:pf:window}), whereas $S_t(T_{t_0})$ always refers to the cascade on the finite tree $T_{t_0}$. The factor $\Pi_0$ is introduced in equation~\eqref{S:eq:Pi0}, the randomly chosen species $0$ and \carola{the catalytic load} $K$ in Section~\ref{S:sec:typical}, and the probabilities $\Psi^f_\theta(\tau)$ that a diversity unit of age $\tau$ survives the cascade in Definition~\ref{S:pf:def-rho}. 

\subsection{Results}\label{S:sec:overview}

Section~\ref{S:sec:proofs-ineq} proves Theorem~\ref{thm:contagion}(ii): under every catalyst the retained fraction of feature diversity is at most that of phylogenetic diversity, with strict inequality if $\Pi_0$ is almost surely finite (Theorem~\ref{S:thm:contagion}). The proof writes both retained fractions as averages, over the age of a diversity unit, of the probability that a unit of that age survives the cascade (Lemma~\ref{S:pf:repr}), and compares the two averages by three monotonicity properties (Lemmas~\ref{S:pf:weights}--\ref{S:pf:age}) and a coupling of the clade of a feature with a randomly chosen clade (Lemmas~\ref{S:pf:sandwich} and~\ref{S:pf:pointwise}).

Section~\ref{S:sec:sr-supp} treats species richness. It shows that the retained fraction of species richness is the survival probability of a randomly chosen species and the limit of the survival probabilities of diversity units as their age tends to zero (Lemma~\ref{S:lem:sr-rep-supp}, which is Lemma~\ref{lem:sr-rep}), that it is at most the retained fraction of phylogenetic diversity (Theorem~\ref{S:thm:sr-pd-supp}, which is Theorem~\ref{thm:sr-pd}), and that feature diversity interpolates between species richness and phylogenetic diversity as the loss rate of features varies (Proposition~\ref{S:prop:fd-interp-supp}, which is Proposition~\ref{prop:fd-interp}(i),(ii)). Finally Lemma~\ref{S:lem:K} computes \carola{the catalytic load} $K$ \carola{and gives, for the exponential catalyst, a sufficient condition for $\Pi_0$ to be finite, which is the condition} for strict inequality in Theorems~\ref{thm:contagion}(ii) and~\ref{thm:sr-pd}. 

\section{Proofs of the FD--PD inequality}\label{S:sec:proofs-ineq}
 
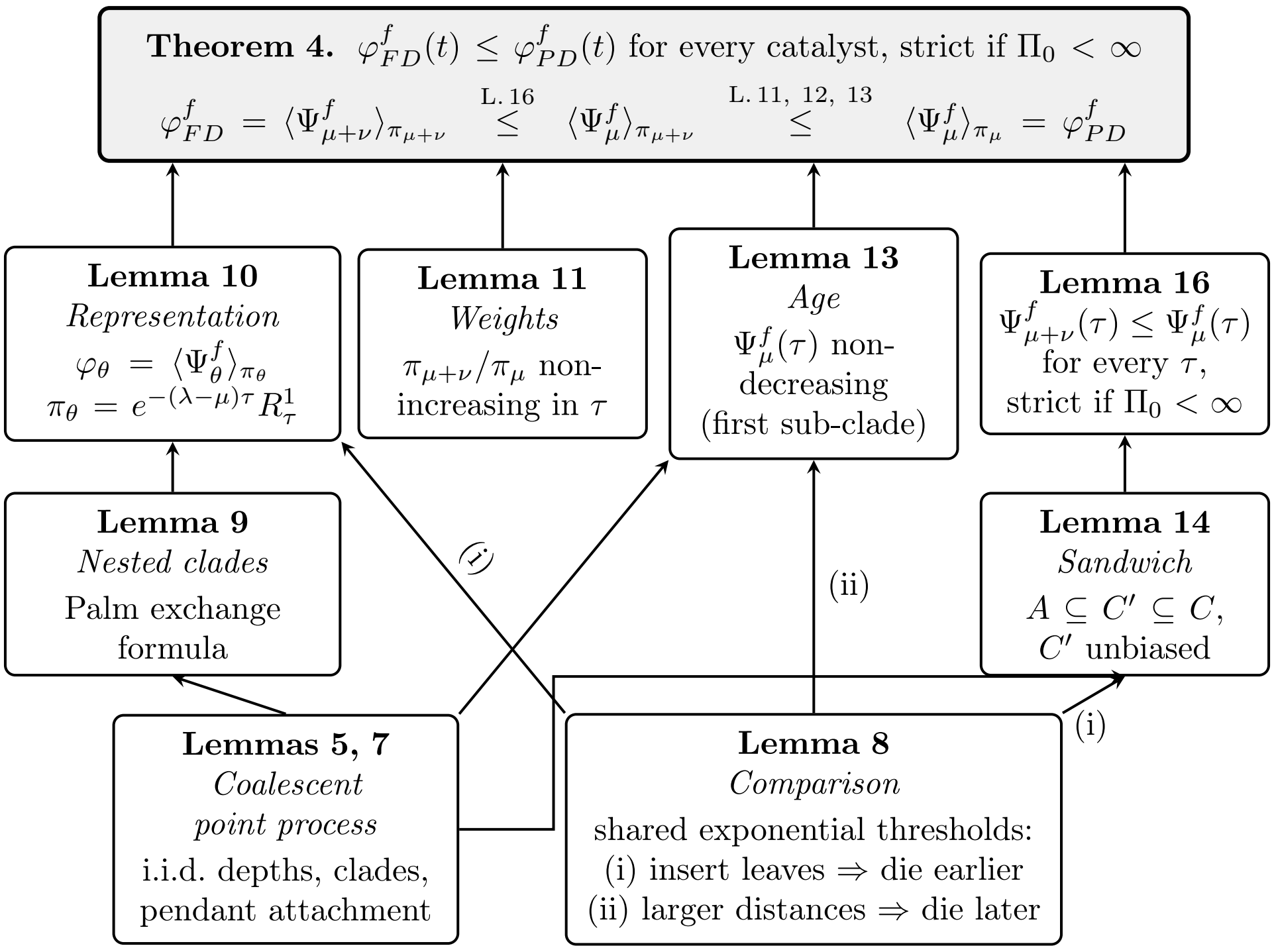
\begin{figure}[!tb]
\centering
\resizebox{0.8\textwidth}{!}{%
\begin{tikzpicture}[
  font=\small,
  box/.style={draw,rounded corners=3pt,thick,align=center,inner sep=5pt,fill=white,minimum height=1.05cm},
  thm/.style={box,fill=black!6,line width=1.2pt},
  tool/.style={box,fill=gray!8},
  key/.style={box,fill=green!8,draw=green!45!black,line width=1.1pt},
  arr/.style={->,>=stealth,thick},
  hypA/.style={text=red!70!black,font=\scriptsize\itshape},
  hypB/.style={text=blue!70!black,font=\scriptsize\itshape},
  ttl/.style={font=\bfseries,anchor=west}
]
\node[thm,text width=11.2cm] (T) at (6.2,9.05) {%
  \textbf{Theorem~\ref{S:thm:contagion}.}\ \ $\varphi^f_{FD}(t)\le\varphi^f_{PD}(t)$ for every catalyst, strict if $\Pi_0<\infty$\\[4pt]
  $\varphi^f_{FD}=\langle\Psi^f_{\mu+\nu}\rangle_{\pi_{\mu+\nu}}
   \;\overset{\text{L.\,\ref{S:pf:pointwise}}}{\le}\;\langle\Psi^f_{\mu}\rangle_{\pi_{\mu+\nu}}
   \;\overset{\text{L.\,\ref{S:pf:weights}, \ref{S:pf:meanvalue}, \ref{S:pf:age}}}{\le}\;\langle\Psi^f_{\mu}\rangle_{\pi_{\mu}}=\varphi^f_{PD}$};
\node[box,text width=3.2cm] (L1) at (1.2,6.3) {\textbf{Lemma~\ref{S:pf:repr}}\\ \textit{Representation}\\[2pt]
  $\varphi_\theta=\langle\Psi^f_\theta\rangle_{\pi_\theta}$\\[1pt] $\pi_\theta=e^{-(\lambda-\mu)\tau}R^1_\tau$};
\node[box,text width=2.7cm] (L3) at (4.7,6.3) {\textbf{Lemma~\ref{S:pf:weights}}\\ \textit{Weights}\\[2pt]
  $\pi_{\mu+\nu}/\pi_\mu$ non-\\increasing in $\tau$};
\node[box,text width=2.7cm] (L4) at (8.0,6.3) {\textbf{Lemma~\ref{S:pf:age}}\\ \textit{Age}\\[2pt]
  $\Psi^f_\mu(\tau)$ non-decreasing\\ (first sub-clade)};
\node[box,text width=2.7cm] (L5) at (11.3,6.3) {\textbf{Lemma~\ref{S:pf:pointwise}}\\ 
  $\Psi^f_{\mu+\nu}(\tau)\le\Psi^f_\mu(\tau)$\\ for every $\tau$, strict if $\Pi_0<\infty$};
\node[box,text width=3.2cm] (P) at (1.2,3.75) {\textbf{Lemma~\ref{S:pf:nested}}\\ \textit{Nested clades}\\[2pt] Palm exchange\\ formula};
\node[box,text width=2.7cm] (S) at (11.3,3.75) {\textbf{Lemma~\ref{S:pf:sandwich}}\\ \textit{Sandwich}\\[2pt] $A\subseteq C'\subseteq C$,\\ $C'$ unbiased};
\node[box,text width=3.3cm] (CPP) at (2.4,1.15) {\textbf{Lemmas~\ref{S:pf:cpp}, \ref{S:pf:cpp2}}\\ \textit{Coalescent point process}\\[2pt]
  i.i.d.\ depths, clades,\\ pendant attachment};
\node[box,text width=4.9cm] (L2) at (8.0,1.15) {\textbf{Lemma~\ref{S:pf:comparison}}\\ \textit{Comparison}\\[2pt]
  shared exponential thresholds:\\
  {(i) insert leaves $\Rightarrow$ die earlier}\\
  {(ii) larger distances $\Rightarrow$ die later}};
\draw[arr] (L1) -- (L1 |- T.south);
\draw[arr] (L3) -- (L3 |- T.south);
\draw[arr] (L4) -- (L4 |- T.south);
\draw[arr] (L5) -- (L5 |- T.south);
\draw[arr] (P) -- (L1);
\draw[arr] (S) -- (L5);
\draw[arr] (CPP.north) -- (P.south);
\draw[arr] (CPP.north east) -- (L4.south west);
\draw[arr] (CPP.east) -- ++(1.0,0) |- (S.south);
\draw[arr] (L2) -- node[right]{(ii)} (L4);
\draw[arr] (L2.north east) -- node[pos=0.45,below]{(i)} (S.south);
\draw[arr] (L2.north west) -- node[pos=0.5,above,sloped]{(i)} (L1.south east);
\end{tikzpicture}}
\caption{Overview of the proofs in Section~\ref{S:sec:proofs-ineq}.} 
\label{S:fig:pf-overview}
\end{figure}

In this section we prove Theorem~\ref{S:thm:contagion}. We write $\theta=\mu$ for the death rate attached to PD and $\theta'=\mu+\nu$ for the one attached to FD. The argument has four ingredients (Figure~\ref{S:fig:pf-overview}):
\begin{enumerate}\renewcommand{\theenumi}{(\roman{enumi})}\renewcommand{\labelenumi}{\theenumi}
\item both retained fractions are weighted averages, over the age $\tau$ of a diversity unit, of the probability $\Psi^f_\theta(\tau)$ that a living unit of age $\tau$ survives the cascade (Lemma~\ref{S:pf:repr}).
\item the weight belonging to FD puts relatively more mass on young units than the weight belonging to PD (Lemma~\ref{S:pf:weights}).
\item $\Psi^f_\mu(\tau)$ is non-decreasing in $\tau$ (Lemma~\ref{S:pf:age}).
\item $\Psi^f_{\mu+\nu}(\tau)\le\Psi^f_\mu(\tau)$ for every $\tau$, with strict inequality if $\Pi_0<\infty$ almost surely (Lemma~\ref{S:pf:pointwise}).
\end{enumerate}
 
For $\theta\ge0$ put
\begin{equation}\label{S:pf:eq-Wtheta}
W_\theta(z):=1+\lambda\int_0^ze^{(\lambda-\theta)u}\dd u=
\begin{cases}1+\frac{\lambda}{\lambda-\theta}\bigl(e^{(\lambda-\theta)z}-1\bigr),&\theta\ne\lambda,\\ 1+\lambda z,&\theta=\lambda,\end{cases}
\end{equation}
so that $W=W_\mu$ in equation~\eqref{eq:W}.

The retained fractions in equation~\eqref{S:eq:phi-s} are limits as the age $t_0$ of the tree tends to infinity. On the finite tree $T_{t_0}$ the clades of a given age $\tau$ are not all in the same situation. A clade next to the first or the last leaf has neighbours on one side only, a clade in the middle has many on both sides, and under a cascade the neighbours matter, because every extinction raises the rates of the remaining species. The probability that a clade of age $\tau$ survives therefore depends on its position in the tree and on $t_0$, and only its average over all positions is well defined. This makes it awkward to compare clades of different ages, or a clade with the carriers of a feature, because such comparisons require that the surroundings of the two objects have the same law.

For large $t_0$, however, almost all clades are far from both ends of the tree, and seen from such a clade the depths to its left and to its right are i.i.d.\ over a long stretch in both directions, which becomes arbitrarily long as $t_0$ grows. We therefore work on a tree that has no ends at all. It is constructed in Definition~\ref{S:def:mcpp} from the same i.i.d.\ depths as $T_{t_0}$, but without the stopping rule and continued in both directions.

The proofs work on one probability space that carries the tree, the initial rates and the randomness of the cascade. The following definition constructs it.

\begin{definition}[Marked coalescent point process with cascade]\label{S:def:mcpp}
Let $(H_i,\kappa_i,\xi_i)_{i\in\mathbb Z}$ be i.i.d.\ triples with independent
components: $H_i$ has the law in equation~\eqref{eq:W}, $\kappa_i>0$ is an initial extinction
rate (constant, $\kappa_i\equiv\kappa$, or i.i.d.\ with a law on $(0,\infty)$),
and $\xi_i\sim\mathrm{Exp}(1)$ is a threshold. We call $(\kappa_i,\xi_i)$ the \emph{marks} of the leaf $i$.
\begin{enumerate}\renewcommand{\theenumi}{(\roman{enumi})}\renewcommand{\labelenumi}{\theenumi}
\item\label{S:mcpp:tree} \emph{Tree.} For $x<y$ in $\mathbb Z$ put
\[
d(x,y):=2\max(H_{x+1},\dots,H_y),\qquad d(x,x):=0 .
\]
This is an ultrametric on $\mathbb Z$ and therefore defines a tree whose leaves are the integers, in which the leaves $x$ and $y$ merge at height $d(x,y)/2$. It is the construction of Section~\ref{sec:tree} without the stopping rule, and we call it the \emph{bi-infinite coalescent point process}. \carola{Recall that it is the limit tree of Section~\ref{sec:results1}.} Almost surely, for every level $z>0$ there are infinitely many depths $H_i\ge z$ in both directions, because $\pr(H\ge z)>0$.
\item\label{S:mcpp:clades} \emph{Clades.} Fix $\tau>0$. An \emph{exceedance} is an index $i$ with $H_i\ge\tau$, and the depth $H_i$ at an exceedance is called a \emph{wall}. A \emph{clade of age $\tau$} is a maximal set of consecutive leaves containing no exceedance, that is, the leaves between two consecutive walls (Figure~\ref{S:fig:cpp}). A randomly chosen clade of age $\tau$ is the clade that starts right after a given exceedance. This corresponds to choosing one of the lineages at height $\tau$ uniformly at random, so that every clade of age $\tau$ has the same weight, whatever its size. The \emph{root path} of a leaf of a clade $C$ of age $\tau$ is its ancestral path up to height $\tau$, where it meets the lineage of $C$. A \emph{run} is the sequence of all depths between two consecutive walls.
\item\label{S:mcpp:finite} \emph{Finite tree.} For $t_0>0$, the \emph{coalescent point process of age $t_0$} is a randomly chosen clade of age $t_0$, that is, \ref{S:mcpp:clades} with $\tau=t_0$. With its leaves numbered $1,\dots,n$ from left to right, the depths $H_2,\dots,H_n$ are smaller than $t_0$ and $n=\min\{i\ge2:H_i\ge t_0\}-1$, which is the stopping rule of Section~\ref{sec:tree}.
\item\label{S:mcpp:cascade} \emph{Cascade on a finite set of leaves.} Let $V$ be a finite set of leaves. For a leaf $y\in V$ and a set $E\subseteq V$ of leaves put
\[
\kappa_y(E):=\kappa_y\prod_{x\in E}f\bigl(d(x,y)\bigr),
\]
the rate of $y$ when exactly the leaves of $E$ are dead. The death times $\zeta_y$, $y\in V$, are defined recursively: with $E_u:=\{x\in V:\zeta_x\le u\}$ the set of leaves dead by time $u$,
\[
\Lambda_y(t):=\int_0^t\kappa_y(E_u)\dd u,\qquad \zeta_y:=\inf\{t\ge0:\Lambda_y(t)\ge\xi_y\}.
\]
The survivors at time $t$ are $S^V_t:=\{y\in V:\zeta_y>t\}$. 
\item\label{S:mcpp:features} \emph{Features.} As in Section~\ref{sec:features}, features arise along the edges of the tree at rate $r$, that is, at the points of a Poisson process with intensity $r$ per unit of edge length. Every feature has its own independent
Poisson process of loss points of rate $\nu$ along the edges below its point of origin, and a leaf carries the feature if no loss point lies on the path from this point to the leaf.
\end{enumerate}
Tree, distances and extinction are thus functions of the single i.i.d.\ sequence
$(H_i,\kappa_i,\xi_i)$.
\end{definition}

\subsection{The coalescent point process representation}

Lemma~\ref{S:pf:cpp} recalls why the i.i.d.\ depths of Definition~\ref{S:def:mcpp} describe the birth--death tree $T_{t_0}$ of Section~\ref{sec:tree}.

\begin{lemma}[Coalescent point process representation]\label{S:pf:cpp}
 The reconstructed tree $T_{t_0}$ has the law of the coalescent point process of age $t_0$ (Definition~\ref{S:def:mcpp}\ref{S:mcpp:finite}): depths i.i.d.\ with law in equation~\eqref{eq:W}, stopped at the first $H_i\ge t_0$.
\end{lemma}
\begin{proof}
    This is the coalescent point process representation of the birth--death tree conditioned on survival \citep{lambert2010,lambert2013b,lambert2013}. For constant rates the inverse tail $1/\pr(H\ge z)=W(z)$ is given in \citet[equations~(1) and~(9)]{lambert2013}. 
\end{proof}

\subsection{The tree seen from a clade, and the cascade on it}\label{S:pf:sec-tree}

Definition~\ref{S:def:mcpp}\ref{S:mcpp:cascade} describes the cascade through thresholds, whereas Section~\ref{sec:ec} describes it through exponential clocks whose rates are updated by the rule in equation~\eqref{eq:update} after every extinction. Lemma~\ref{S:pf:threshold} states that the two descriptions define the same process, so that everything proved for the threshold construction holds for the extinction cascade of Section~\ref{sec:ec}.

\begin{lemma}[The threshold construction is the cascade]\label{S:pf:threshold}
The death times in Definition~\ref{S:def:mcpp}\ref{S:mcpp:cascade} are well defined, and the process $(S^V_t)_{t\ge0}$ of survivors has the law of the extinction cascade defined in Section~\ref{sec:ec}, run on the leaves of $V$ with initial rates $(\kappa_y)_{y\in V}$ and response $f$.
\end{lemma}

\begin{proof}
\emph{Well-definedness.} Recall from Definition~\ref{S:def:mcpp}\ref{S:mcpp:cascade} that $\xi_y$ is the threshold of the leaf $y$, that $E_u=\{x\in V:\zeta_x\le u\}$ is the set of leaves that are dead by time $u$, and that $\kappa_y(E_u)$ is the rate of $y$ at time $u$. Before the first death all rates equal $\kappa_y(\emptyset)=\kappa_y$, so $\Lambda_y(t)=\kappa_yt$ on this interval, and the first death occurs at $t_1=\min_y\xi_y/\kappa_y$. The minimiser is a.s.\ unique because the $\xi_y$ have continuous laws. From $t_1$ on, $E_u$ is known up to the next death, so all rates and hence the next death time are determined. After at most $|V|$ steps all leaves are dead. Thus the recursion determines every death time $\zeta_y$.

\emph{Law.} Throughout this part the death times are those of the threshold construction of Definition~\ref{S:def:mcpp}\ref{S:mcpp:cascade}. We show that they evolve as in the extinction cascade of Section~\ref{sec:ec}: after every death the living species behave like independent exponential clocks with their current rates. Let $t_1<t_2<\dots$ be the death times $\zeta_y$, $y\in V$, of the threshold construction in increasing order, so that $t_j$ is the time of the $j$-th death. Fix one of these times $t_j$, or the starting time $0$, and let $y\notin E_{t_j}$.
\begin{enumerate}\renewcommand{\theenumi}{(\arabic{enumi})}\renewcommand{\labelenumi}{\theenumi}
\item The history up to time $t_j$ determines $a:=\Lambda_y(t_j)$, and the only information it contains about $\xi_y$ is that $y$ is still alive, that is, $\xi_y>a$. Which species died, and when, is determined by the thresholds $\xi_x$ of the dead species $x\in E_{t_j}$.
\item By the lack of memory of the exponential law, conditional on $\xi_y>a$ the amount of hazard that $y$ can still accumulate before it dies, $\xi_y-a$, is again $\mathrm{Exp}(1)$-distributed. Since the thresholds $\xi_{y'}$, $y'\in V$, are independent, these amounts $\xi_{y'}-\Lambda_{y'}(t_j)$ of the different living species $y'$ are independent of each other and of the history.
\item Until the next death the rate of $y$ is constant and equal to $c:=\kappa_y(E_{t_j})$, so $\Lambda_y(t_j+u)=a+cu$. Hence $y$ dies at time $t_j+u$ with $cu=\xi_y-a$, provided no other species dies before, and $u=(\xi_y-a)/c$ is exponential with rate $c$.
\end{enumerate}
Given the history up to $t_j$, the living species therefore carry independent exponential clocks with rates $\kappa_y(E_{t_j})$, the first clock that rings determines the next death, and at this death the rates are multiplied by $f$ of the distance to the victim, as in equation~\eqref{eq:update}. These are the dynamics of the extinction cascade of Section~\ref{sec:ec}, so the threshold construction and the extinction cascade have the same law.
\end{proof}
Lemma~\ref{S:pf:cpp2} describes the tree around a randomly chosen clade. Part (a) gives the law of the clade, of its two boundary depths and of the rest of the tree in four separate claims. Part (b) says that the leaves of a clade can be added one at a time from left to right, each new leaf bringing one new pendant edge. This is used in Lemma~\ref{S:pf:sandwich} to read a feature along the clade from left to right.

\begin{lemma}[Configuration of a randomly chosen clade]\label{S:pf:cpp2}
Let $C$ be a randomly chosen clade of age $\tau$. Number its leaves $1,\dots,|C|$ from left to right and the depths accordingly, so that $H_1$ is the depth to the left of leaf $1$ (the \emph{left boundary depth}), $H_2,\dots,H_{|C|}$ are the depths between the leaves of $C$ (the \emph{interior depths}) and $H_{|C|+1}$ is the depth to the right of the last leaf (the \emph{right boundary depth}).
\begin{enumerate}\renewcommand{\theenumi}{(\alph{enumi})}\renewcommand{\labelenumi}{\theenumi}
\item\label{S:pf:cpp-b} The clade and its surroundings have the following law.
\begin{enumerate}\renewcommand{\theenumii}{(a\arabic{enumii})}\renewcommand{\labelenumii}{\theenumii}\makeatletter\renewcommand{\p@enumii}{}\makeatother
\item\label{S:pf:cpp-a1} $\pr(|C|=k)=W(\tau)^{-1}\bigl(1-W(\tau)^{-1}\bigr)^{k-1}$ for $k\ge1$.
\item\label{S:pf:cpp-a2} Given $|C|=k$, the depths $H_2,\dots,H_k$ are i.i.d.\ with the law of $H$ given $H<\tau$.
\item\label{S:pf:cpp-a3} The depths $H_1$ and $H_{|C|+1}$ are i.i.d.\ with the law of $H$ given $H\ge\tau$, and they are independent of $|C|$ and of the interior depths.
\item\label{S:pf:cpp-a4} All depths to the left of $H_1$ and to the right of $H_{|C|+1}$ are i.i.d.\ with the law in equation~\eqref{eq:W}, and they are independent of $|C|$, of the interior depths and of the boundary depths.
\end{enumerate}
\item\label{S:pf:cpp-c} For $k\ge1$ the union $T_k$ of the root paths of the leaves $1,\dots,k$ is determined by $H_2,\dots,H_k$. Leaf $k+1$ is attached to $T_k$ by a pendant edge from height $0$ to height $H_{k+1}$, grafted onto the root path of leaf $k$. The set $T_k$ is unchanged.
\end{enumerate}
\end{lemma}
 
\begin{figure}[!tb]
\centering
\resizebox{\textwidth}{!}{%
\begin{tikzpicture}[x=1.05cm,y=1.15cm,
  edge/.style={line width=1.3pt,black},
  env/.style={line width=1.3pt,black!35},
  carrier/.style={circle,fill=orange,draw=black,inner sep=2.4pt},
  noncarrier/.style={circle,fill=white,draw=black,inner sep=2.4pt},
  envleaf/.style={circle,fill=black!35,inner sep=2pt},
  dot/.style={circle,fill=black,inner sep=1.3pt},
  lab/.style={font=\small},
  dl/.style={font=\scriptsize,anchor=south west,inner sep=1pt},
  lvl/.style={dashed,thick,black!55}]
\begin{scope}[on background layer]
 \draw[green!45!black,thick] (2.5,-1.32) rectangle (8.5,2.3);
\end{scope}
\draw[lvl] (-0.6,1.8) -- (13.6,1.8) node[right,font=\small]{$\tau$};
\draw[lvl] (-0.6,4.0) -- (13.6,4.0) node[right,font=\small]{$t_0$};
\draw[env] (0,0) -- (0,5.2);
\draw[edge] (1,0) -- (1,4.4) -- (0,4.4);
\draw[edge] (2,0) -- (2,0.8) -- (1,0.8);
\draw[edge] (3,0) -- (3,2.6) -- (1,2.6);
\draw[edge] (4,0) -- (4,0.9) -- (3,0.9);
\draw[edge] (5,0) -- (5,1.4) -- (3,1.4);
\draw[edge] (6,0) -- (6,0.5) -- (5,0.5);
\draw[edge] (7,0) -- (7,1.1) -- (5,1.1);
\draw[edge] (8,0) -- (8,0.4) -- (7,0.4);
\draw[edge] (9,0) -- (9,3.1) -- (1,3.1);
\draw[edge] (10,0) -- (10,0.7) -- (9,0.7);
\draw[edge] (11,0) -- (11,2.2) -- (9,2.2);
\draw[edge] (12,0) -- (12,1.0) -- (11,1.0);
\draw[env] (13,0) -- (13,4.6) -- (0,4.6);
\draw[line width=4.5pt,violet,opacity=0.35,line cap=round,line join=round] (3,0) -- (3,1.8);
\draw[line width=4.5pt,violet,opacity=0.35,line cap=round,line join=round] (4,0) -- (4,0.9) -- (3,0.9);
\node[font=\small,text=violet!80!black,anchor=east] at (2.97,0.45) {$T_2$};
\draw[line width=4.5pt,cyan,opacity=0.45,line cap=round] (5,0) -- (5,1.4) -- (3,1.4) -- (3,1.8);
\foreach \x/\h in {1/4.4,13/4.6}{\draw[line width=2.4pt,red!75!black] (\x,1.8)--(\x,\h);}
\foreach \x/\h in {3/2.6,9/3.1,11/2.2}{\draw[line width=2.4pt,magenta!75!black] (\x,1.8)--(\x,\h);}
\node[circle,fill=green!50!black,inner sep=2.3pt] at (1,1.8) {};
\node[circle,fill=green!50!black,inner sep=2.3pt] at (11,1.8) {};
\node[circle,draw=red!75!black,fill=white,line width=1pt,inner sep=2pt] at (9,1.8) {};
\node[font=\Large,inner sep=0pt] at (3,1.8) {$\bigstar$};
\node[font=\Large\bfseries,inner sep=0pt] at (3,1.15) {$\times$};
\node[font=\Large\bfseries,inner sep=0pt] at (6,0.25) {$\times$};
\node[dl] at (1,4.4) {$H_{1}$};   \node[dot] at (0,4.4) {};
\node[dl] at (2,0.8) {$H_{2}$};
\node[dl] at (3,2.6) {$H_{3}$};   \node[dot] at (1,2.6) {};
\node[dl] at (4,0.9) {$H_{4}$};
\node[dl] at (5,1.4) {$H_{5}$};
\node[dl] at (6,0.5) {$H_{6}$};
\node[dl] at (7,1.1) {$H_{7}$};
\node[dl] at (8,0.4) {$H_{8}$};
\node[dl] at (9,3.1) {$H_{9}$};   \node[dot] at (1,3.1) {};
\node[dl] at (10,0.7) {$H_{10}$};
\node[dl] at (11,2.2) {$H_{11}$}; \node[dot] at (9,2.2) {};
\node[dl] at (12,1.0) {$H_{12}$};
\node[dl] at (13,4.6) {$H_{13}$}; \node[dot] at (0,4.6) {};
\node[envleaf] at (0,0) {}; \node[envleaf] at (13,0) {};
\foreach \x in {1,2,9,10,11,12}{\node[circle,fill=black,inner sep=2pt] at (\x,0) {};}
\foreach \x in {3,4,6}{\node[noncarrier] at (\x,0) {};}
\foreach \x in {5,7,8}{\node[carrier] at (\x,0) {};}
\foreach \x in {0,...,13}{\node[lab,anchor=north] at (\x,-0.12) {$\x$};}
\foreach \x in {2,6,9,10}{\node[font=\small,anchor=north] at (\x,-0.48) {$\dagger$};}
\node[font=\small\bfseries,anchor=south east] at (4.93,0.07) {$x_*$};
\node[font=\scriptsize,anchor=south west] at (3.08,1.83) {feature born};
\node[font=\scriptsize,anchor=south] at (2.0,2.62) {$H_L=H_3\ge\tau$};
\node[font=\scriptsize,anchor=south] at (6.0,3.12) {$H_R=H_9\ge\tau$};
\node[font=\scriptsize,anchor=south] at (6.5,4.62) {$H_1,H_{13}\ge t_0$: boundaries of $\mathcal W(C)$};
\foreach \x/\k in {3/1,4/2,5/3,6/4,7/5,8/6}{\node[font=\scriptsize,text=green!40!black,anchor=north] at (\x,-0.92) {$\k$};}
\draw[thick] (2.6,-1.5) -- (2.6,-1.6) -- (4.4,-1.6) -- (4.4,-1.5); \node[lab,anchor=north] at (3.5,-1.6) {$L$};
\draw[thick] (4.6,-1.5) -- (4.6,-1.6) -- (8.4,-1.6) -- (8.4,-1.5); \node[lab,anchor=north] at (6.5,-1.6) {$C'$};
\draw[thick] (2.6,-2.2) -- (2.6,-2.3) -- (8.4,-2.3) -- (8.4,-2.2); \node[lab,anchor=north] at (5.5,-2.3) {$C=C_2$: randomly chosen clade of age $\tau$};
\draw[thick] (0.6,-2.2) -- (0.6,-2.3) -- (2.4,-2.3) -- (2.4,-2.2); \node[font=\scriptsize,anchor=north,align=center] at (1.5,-2.3) {$C_1=C^{(1)}$};
\draw[thick] (8.6,-2.2) -- (8.6,-2.3) -- (10.4,-2.3) -- (10.4,-2.2); \node[lab,anchor=north] at (9.5,-2.3) {$C_3$};
\draw[thick] (10.6,-2.2) -- (10.6,-2.3) -- (12.4,-2.3) -- (12.4,-2.2); \node[lab,anchor=north] at (11.5,-2.3) {$C_4$};
\draw[thick] (0.6,-3.1) -- (0.6,-3.2) -- (12.4,-3.2) -- (12.4,-3.1); \node[lab,anchor=north] at (6.5,-3.2) {$\mathcal W(C)$: the clade of age $t_0$ containing $C$, with $M=4$ clades of age $\tau$};
\node[font=\scriptsize,anchor=north,align=center] at (0,-2.3) {env.};
\node[font=\scriptsize,anchor=north,align=center] at (13,-2.3) {env.};
\draw[<->,>=stealth,thick] (4,-4.0) -- (7,-4.0);
\node[font=\small,anchor=north] at (5.5,-4.05) {$d(4,7)=2\max(H_5,H_6,H_7)=2H_5$};
\node[font=\small,anchor=north] at (12,-0.48) {$\kappa_{12},\xi_{12}$};
\end{tikzpicture}}
\caption{Notation used in Section~\ref{S:sec:proofs-ineq}, shown on a segment of the coalescent point process. \emph{Tree:} $H_i$ is the depth between the leaves $i-1$ and $i$, and $d(x,y)=2\max(H_{x+1},\dots,H_y)$. The depths that are at least $\tau$ are the walls (red if $\ge t_0$, magenta otherwise). \emph{Clades:} the clades of age $\tau$ are the blocks between consecutive walls. $C$ (framed, with its leaves numbered $1,\dots,6$ in green) is a randomly chosen clade of age $\tau$ with boundary depths $H_L$ and $H_R$, and $\mathcal W(C)$ is the clade of age $t_0$ containing it. It consists of $M=4$ clades $C_1,\dots,C_4$ of age $\tau$, and $C=C_2$. $C^{(1)}=C_1$ is the leftmost clade of age $\tau$ in $\mathcal W(C)$. \emph{Feature:} a feature present on the lineage of $C$ at height $\tau$ (star) is lost at the points marked $\times$. Its carriers $A$ are the filled leaves, $x_*$ is the leftmost carrier, $C'$ consists of $x_*$ and the leaves of $C$ to its right, and $L=C\setminus C'$. The root path of $x_*$ is highlighted in blue and $T_2$ in violet. \emph{Cascade:} every leaf $x$ has an initial rate $\kappa_x$ and a threshold $\xi_x$ (shown for $x=12$), and the leaves marked $\dagger$ are dead by time $t$. On the dashed line at height $\tau$, a filled dot or the star marks a clade with a survivor and an open dot a clade without.}
\label{S:fig:pf-tree}\label{S:fig:cpp}
\end{figure}
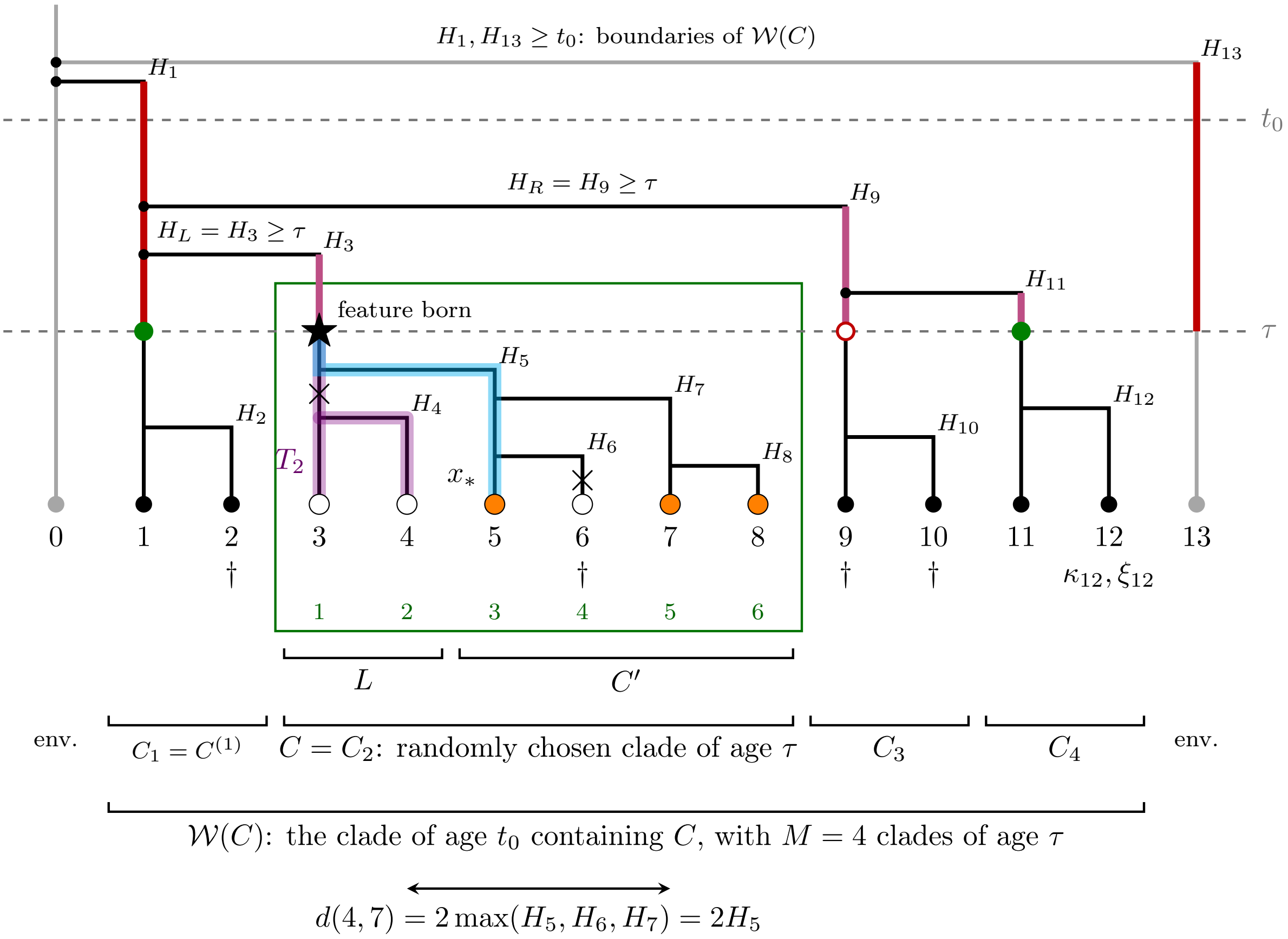

\begin{proof}
\ref{S:pf:cpp-b} By Definition~\ref{S:def:mcpp}\ref{S:mcpp:clades} the clade $C$ starts right after an exceedance, so $H_1\ge\tau$, and it ends at the next exceedance. Hence, for $k\ge1$,
\begin{equation}\label{S:pf:eq-size}
\{|C|=k\}=\{H_2<\tau,\dots,H_k<\tau,\ H_{k+1}\ge\tau\}.
\end{equation}
Recall that the depths are i.i.d.\ with $\pr(H\ge\tau)=1/W(\tau)$.

\noindent\ref{S:pf:cpp-a1}: the event in equation~\eqref{S:pf:eq-size} concerns the $k$ independent depths $H_2,\dots,H_{k+1}$, so its probability is $\pr(H<\tau)^{k-1}\,\pr(H\ge\tau)=\bigl(1-W(\tau)^{-1}\bigr)^{k-1}W(\tau)^{-1}$. \\
\ref{S:pf:cpp-a2}: the event in equation~\eqref{S:pf:eq-size} restricts each of the independent depths $H_2,\dots,H_k$ separately to $[0,\tau)$. Conditional on it they are therefore still independent, each with the law of $H$ given $H<\tau$. \\
\ref{S:pf:cpp-a3}: the event in equation~\eqref{S:pf:eq-size} restricts $H_{k+1}$ to $[\tau,\infty)$, and $H_1$ is restricted to $[\tau,\infty)$ by the definition of a randomly chosen clade. These restrictions concern two depths that do not occur in \ref{S:pf:cpp-a2}, so conditional on $|C|=k$ the depths $H_1$ and $H_{k+1}$ are independent of each other and of $H_2,\dots,H_k$, each with the law of $H$ given $H\ge\tau$. This law does not depend on $k$, so they are independent of $|C|$ as well. \\
\ref{S:pf:cpp-a4}: the remaining depths occur in none of these events, so they keep the law in equation~\eqref{eq:W} and are independent of everything else.

\noindent Claims \ref{S:pf:cpp-a1} and \ref{S:pf:cpp-a2} are the description of a coalescent point process with stem age $\tau$ in \citet[Sect.~2]{lambert2013}.

\ref{S:pf:cpp-c} This is clear by Definition~\ref{S:def:mcpp}\ref{S:mcpp:tree}. In Figure~\ref{S:fig:cpp} the union $T_2$ of the root paths of the leaves $1$ and $2$ of $C$ is highlighted in violet, and leaf $3$ of $C$ is attached to it by its pendant edge of height $H_5$.
\end{proof}

Cascades on different sets of leaves, or with different distances, are compared by running them with the same thresholds. Lemma~\ref{S:pf:comparison} is the place where the assumption $f\ge1$ enters: adding species, or moving species closer together, can only speed up the extinction of the others.

\begin{lemma}[Comparison]\label{S:pf:comparison}
Let $f\ge1$. Consider two finite sets of leaves $V\subseteq V'$ with ultrametric distances $d$ on $V$ and $d'$ on $V'$ such that $d'(x,y)\le d(x,y)$ for $x,y\in V$, and with initial rates that agree on $V$. There is a coupling of the cascades on $V$ and $V'$ under which every $x\in V$ dies on $V'$ no later than on $V$. In particular:
\begin{enumerate}\renewcommand{\theenumi}{(\roman{enumi})}\renewcommand{\labelenumi}{\theenumi}
\item inserting leaves, with the distances between the existing leaves unchanged, can only make the existing leaves die earlier.
\item if $f$ is moreover non-increasing, enlarging distances can only make leaves die later.
\end{enumerate}
\end{lemma}
 
\begin{proof}
Run the cascades on $V$ and on $V'$ by Definition~\ref{S:def:mcpp}\ref{S:mcpp:cascade}
with the same thresholds $\xi_x$ and initial rates $\kappa_x$, and let $E_u$,
$E'_u$ be the corresponding sets of dead leaves at time $u$.

We show $E_u\subseteq E'_u$ for all $u$ by induction over the successive death times $t_1<t_2<\cdots$ on $V$. Before $t_1$ the inclusion is trivial. Assume it holds on $[0,t_j)$ and let $x$ die on $V$ at $t_j$. For $u<t_j$,
\[
\kappa_x\!\!\prod_{x''\in E'_u}\!\!f(d'(x,x''))\;\ge\;\kappa_x\!\!\prod_{x''\in E_u}\!\!f(d'(x,x''))\;\ge\;\kappa_x\!\!\prod_{x''\in E_u}\!\!f(d(x,x'')).
\]
The first inequality holds because $E_u\subseteq E'_u$ and the additional factors are at least $1$. The second holds because $d'\le d$ on $V$ and $f$ is non-increasing. In case (i) the distances agree, the second step is an equality and the monotonicity of $f$ is not needed. Integrating over time, $\Lambda'_x(t_j)\ge\Lambda_x(t_j)=\xi_x$ (by Definition~\ref{S:def:mcpp}\ref{S:mcpp:cascade}, $x$ dies on $V$ at the time $t_j$ at which its cumulative hazard $\Lambda_x$ reaches its threshold $\xi_x$), so $x$ is dead on $V'$ by time $t_j$. Between $t_j$ and $t_{j+1}$ the set $E_u$ is constant and $E'_u$ can only grow, which completes the induction. Simultaneous deaths have probability zero.
\end{proof}
 
The bi-infinite tree has infinitely many leaves, so the cascade cannot be run on it directly: among infinitely many species there is no first extinction, and the recursion of Definition~\ref{S:def:mcpp}\ref{S:mcpp:cascade} cannot start. We therefore define the survivors on the bi-infinite tree through the cascades on growing finite sets of leaves.

\begin{definition}[Cascade on the bi-infinite tree]\label{S:pf:window}
Consider the bi-infinite tree of Definition~\ref{S:def:mcpp}\ref{S:mcpp:tree}, whose leaves are the integers and in which $d(x,y)$ is the distance between the leaves $x$ and $y$. Fix a reference leaf, and for $M\ge0$ let $V_M\subset\mathbb Z$ be the set of leaves whose index differs from it by at most $M$. Let $S^{V_M}_t$ be the set of survivors at time $t$ of the cascade of Definition~\ref{S:def:mcpp}\ref{S:mcpp:cascade} run on $V_M$, with the distances $d(x,y)$ between the leaves $x,y\in V_M$ and with the initial rates $\kappa_x$ and thresholds $\xi_x$ of the leaves $x\in V_M$. The set of survivors at time $t$ of the cascade on the bi-infinite tree is
\[
S_t:=\bigl\{x\in\mathbb Z:\ x\in S^{V_M}_t\text{ for every }M\text{ with }x\in V_M\bigr\}.
\]
\end{definition}

Two properties of this definition are used below. First, all windows use the same initial rates and thresholds, so by Lemma~\ref{S:pf:comparison}(i) a leaf of $V_M$ dies on $V_{M+1}$ no later than on $V_M$. Hence the indicator $\mathbf 1\{x\in S^{V_M}_t\}$ is non-increasing in $M$ as soon as $x\in V_M$, and a leaf survives on the bi-infinite tree if and only if it survives on all sufficiently large windows. Second, the windows $V_M$ may be replaced by any increasing sequence $(U_k)_{k\ge1}$ of finite sets of leaves with $\bigcup_kU_k=\mathbb Z$: a leaf $x$ belongs to $S_t$ if and only if $x\in S^{U_k}_t$ for every $k$ with $x\in U_k$, because every $U_k$ is contained in some $V_M$ and every $V_M$ in some $U_k$. In particular $S_t$ does not depend on the reference leaf.
 
\begin{remark}[Existence, and couplings on finite windows]\label{S:pf:rem-windows}
The bi-infinite tree exists by construction: the i.i.d.\ sequence $(H_i,\kappa_i,\xi_i)_{i\in\mathbb Z}$ exists as a product measure, and $d$ is an ultrametric on $\mathbb Z$ (Definition~\ref{S:def:mcpp}\ref{S:mcpp:tree}). The couplings in Lemmas~\ref{S:pf:age} and~\ref{S:pf:pointwise} relate configurations by insertion of leaves or by enlarging distances. We carry them out on corresponding finite windows, where Lemma~\ref{S:pf:comparison} applies, and then let the windows increase. Inequalities between probabilities of events $\{B\cap S_t=\emptyset\}$ for finite sets $B$ of leaves pass to the limit by continuity of probability along the monotone sequence of Definition~\ref{S:pf:window}. No integrability condition on $f$ is needed for this.
\end{remark}

The retained fractions are ratios of expectations of sums over all clades of age $\tau$ in $T_{t_0}$. Lemma~\ref{S:pf:nested} converts such a ratio into an expectation for one randomly chosen clade of age $\tau$ together with the clade of age $t_0$ around it. It is the step that replaces an average over the tree by a statement about a randomly chosen clade.

\begin{lemma}[Nested clades]\label{S:pf:nested}
Let $0\leq\tau\le t_0$, let $\mathcal W$ be a randomly chosen clade of age $t_0$, and let $C_1,\dots,C_M$ be the clades of age $\tau$ it contains. For every measurable $g\ge0$ of a clade of age $\tau$ together with the clade of age $t_0$ containing it,
\[
\frac{\E\bigl(\sum_{i=1}^Mg(C_i,\mathcal W)\bigr)}{\E(M)}=\E\bigl(g(C,\mathcal W(C))\bigr),
\]
where on the right $C$ is a randomly chosen clade of age $\tau$ and $\mathcal W(C)$ is the clade of age $t_0$ containing it. 
\end{lemma}
 
\begin{proof}
Recall that $\mathcal W$ is a randomly chosen clade of age $t_0$, that is, a block of leaves between two consecutive depths $\ge t_0$, and that $\mathcal W(C)$ is the clade of age $t_0$ that contains a given clade $C$ of age $\tau$. On the left-hand side of the claim one starts from the window and looks at each of its clades. On the right-hand side one starts from a clade and looks at the window around it. Figure~\ref{S:fig:cpp} shows one window, and both readings are illustrated on it below.

A clade of age $\tau$ is the set of all leaves between two consecutive walls. Reading the i.i.d.\ depths in one direction, they split into i.i.d.\ blocks, each consisting of a run followed by a wall. Within a block the run and the wall are independent, the run is the interior of a randomly chosen clade of age $\tau$ (Lemma~\ref{S:pf:cpp2}\ref{S:pf:cpp-b}), and the wall has the law of $H$ given $H\ge\tau$. In particular each wall is $\ge t_0$ with probability
\[
q:=\pr(H\ge t_0\mid H\ge\tau)=W(\tau)/W(t_0),
\]
independently of all runs and of all other walls. The window $\mathcal W$ starts right after a wall $\ge t_0$ and ends at the next such wall, so $M$ is the index of the first wall to the right that is $\ge t_0$. Hence $\pr(M=m)=q(1-q)^{m-1}$ for $m\ge1$ and $\E(M)=1/q$. In Figure~\ref{S:fig:cpp} the walls $H_1$ and $H_{13}$ are $\ge t_0$ and the walls $H_3,H_9,H_{11}$ between them are $<t_0$, so the window between $H_1$ and $H_{13}$ contains $M=4$ clades of age $\tau$, denoted $C_1,\dots,C_4$ there.

For $l,l'\ge0$ let $\mathcal W_{l,l'}$ denote a window with one marked clade and a prescribed number of clades on either side of it: it consists of a marked randomly chosen
clade $C$ of age $\tau$, of $l$ i.i.d.\ randomly chosen clades to its left and $l'$ to its
right, separated by i.i.d.\ walls with the law of $H$ given $\tau\le H<t_0$ and
bounded by two walls with the law of $H$ given $H\ge t_0$, all independent.
Finally let $L$ and $L'$ be the numbers of clades of age $\tau$ in $\mathcal W(C)$ to
the left and to the right of $C$, and let $l$ and $l'$ denote their values. Then
\begin{align}
\frac{\E\bigl(\sum_{i=1}^{M}g(C_i,\mathcal W)\bigr)}{\E(M)}
&=\frac{1}{\E(M)}\sum_{m\ge1}\pr(M=m)\sum_{i=1}^{m}\E\bigl(g(C_i,\mathcal W)\bigm|M=m\bigr)\notag\\
&\overset{(2)}{=}\frac{1}{\E(M)}\sum_{m\ge1}\pr(M=m)\sum_{i=1}^{m}\E\bigl(g(C,\mathcal W_{i-1,\,m-i})\bigr)\notag\\
&=\sum_{m\ge1}\sum_{i=1}^{m}q^{2}(1-q)^{m-1}\,\E\bigl(g(C,\mathcal W_{i-1,\,m-i})\bigr)\notag\\
&=\sum_{l\ge0}\sum_{l'\ge0}\bigl[q(1-q)^{l}\bigr]\bigl[q(1-q)^{l'}\bigr]\,\E\bigl(g(C,\mathcal W_{l,l'})\bigr)\notag\\
&\overset{(5)}{=}\sum_{l\ge0}\sum_{l'\ge0}\pr(L=l,\,L'=l')\,\E\bigl(g(C,\mathcal W(C))\bigm|L=l,\,L'=l'\bigr)\notag\\
&=\E\bigl(g(C,\mathcal W(C))\bigr).\notag
\end{align}
The first and the last equality decompose according to the value of $M$, resp.\ of $(L,L')$. The third uses $\pr(M=m)/\E(M)=q^2(1-q)^{m-1}$, and the fourth substitutes $l=i-1$, $l'=m-i$. The remaining two are justified as follows.

\noindent (2): the event $\{M=m\}$ says that the first $m-1$ walls to the right are $<t_0$ and the $m$-th wall is $\ge t_0$. It involves the walls only. Conditional on it, the $m$ runs are therefore still i.i.d.\ interiors of randomly chosen clades of age $\tau$, the $m-1$ separating walls are i.i.d.\ with the law of $H$ given $\tau\le H<t_0$, the two bounding walls have the law of $H$ given $H\ge t_0$, and all of these are independent. Seen from its $i$-th clade, this window has $i-1$ clades to the left and $m-i$ to the right, which is the definition of $\mathcal W_{i-1,\,m-i}$ with marked clade $C_i$. In Figure~\ref{S:fig:cpp}, $m=4$ and the marked clade is $C=C_2$, so $i=2$: there is $i-1=1$ clade to its left and there are $m-i=2$ clades to its right, and the window is $\mathcal W_{1,2}$. \\
(5): now start from a randomly chosen clade $C$ of the bi-infinite tree and read the walls to its left, beginning with the left boundary of $C$. Each wall is $\ge t_0$ with probability $q$, independently, so the number $L$ of walls $<t_0$ before the first wall $\ge t_0$ satisfies $\pr(L=l)=q(1-q)^l$ for $l\ge0$. The same holds for $L'$ to the right, independently of $L$. As in (2), conditional on $L=l$ and $L'=l'$ the window $\mathcal W(C)$ has the law of $\mathcal W_{l,l'}$. In Figure~\ref{S:fig:cpp}, reading to the left from $C$, the wall $H_3$ is $<t_0$ and the next wall $H_1$ is $\ge t_0$, so $L=1$. Reading to the right, the walls $H_9$ and $H_{11}$ are $<t_0$ and $H_{13}$ is $\ge t_0$, so $L'=2$. Thus $\mathcal W(C)$ is the same window $\mathcal W_{1,2}$ as in (2), this time found by starting from $C$ instead of from the left boundary of the window.
\end{proof}

\subsection{Representation of the retained fractions}\label{S:pf:sec-repr}
 
From  \citep[equation~(2)]{nee1994}, which goes back to \citet[equations~(10b) and~(12)]{kendall1948}, and equation~\eqref{S:pf:eq-Wtheta}, it holds
\begin{equation}\label{S:pf:eq-R}
R^1_\tau(\lambda,\theta)=\frac{\lambda-\theta}{\lambda-\theta e^{-(\lambda-\theta)\tau}}=\frac{e^{(\lambda-\theta)\tau}}{W_\theta(\tau)},
\end{equation}
valid for all $\theta\ge0$ (for $\theta=\lambda$ by continuity).
 
The next definition \carola{introduces the two quantities} in terms of which both retained fractions are expressed: the probability $\Psi^f_\theta(\tau)$ \carola{of Section~\ref{sec:sr}} that a diversity unit of age $\tau$ (a branch point for $\theta=\mu$, a feature for $\theta=\mu+\nu$) survives the cascade, and the weight $\pi_\theta(\tau)$, which is proportional to the expected number of living units of age $\tau$.

\begin{definition}[Survival probabilities and age weights]\label{S:pf:def-rho}
In the bi-infinite tree with the cascade of Definition~\ref{S:pf:window}, let $C$ be a randomly chosen clade of age $\tau$, and let $A\subseteq C$ be the carriers of a feature present on the lineage of $C$ at height $\tau$ and lost along the edges below according to an independent Poisson process of rate $\nu$. Set
\[
\Psi^f_\mu(\tau):=\pr\bigl(C\cap S_t\neq\emptyset\bigr),\qquad
\Psi^f_{\mu+\nu}(\tau):=\pr\bigl(A\cap S_t\neq\emptyset\ \big|\ A\neq\emptyset\bigr),
\]
and, for $\theta\ge0$ and integrable $g$,
\[
\pi_\theta(\tau):=e^{-(\lambda-\mu)\tau}R^1_\tau(\lambda,\theta),\qquad
\langle g\rangle_{\pi_\theta}:=\frac{\int_0^\infty \pi_\theta(\tau)g(\tau)\dd\tau}{\int_0^\infty \pi_\theta(\tau)\dd\tau}.
\]
\end{definition}
 
Lemma~\ref{S:pf:repr} is the starting point of the proof of Theorem~\ref{S:thm:contagion}. It writes each retained fraction as the average of the survival probability over the age of a living diversity unit. For $f\equiv1$ it reduces to Lemma~\ref{lem:id}.

\begin{lemma}[Representation]\label{S:pf:repr}
Let $f\ge1$ and let the initial rates be equal or i.i.d.
\begin{enumerate}\renewcommand{\theenumi}{(\alph{enumi})}\renewcommand{\labelenumi}{\theenumi}
\item\label{S:pf:repr-a} The limit that defines $\varphi^f_{PD}(t)$ in equation~\eqref{S:eq:phi-s} exists, and $\varphi^f_{PD}(t)=\langle\Psi^f_\mu\rangle_{\pi_\mu}$.
\item\label{S:pf:repr-b} The limit that defines $\varphi^f_{FD}(t)$ in equation~\eqref{S:eq:phi-s} exists, and $\varphi^f_{FD}(t)=\langle\Psi^f_{\mu+\nu}\rangle_{\pi_{\mu+\nu}}$.
\end{enumerate}
\end{lemma}
 
\begin{proof}
\ref{S:pf:repr-a} For
$S\subseteq L_{t_0}$ and $\tau\in(0,t_0]$ let $N_\tau(S)$ be the number of branches of
$T_{t_0}$ at height $\tau$ that have a descendant in $S$. Let $p_{t_0}$ be the survival probability of the
birth--death process to time $t_0$, and for a window $\mathcal W$ let
$S^{\mathcal W}_t$ be the survivors of the cascade run on $\mathcal W$ alone, so that $S_t(T_{t_0})$ has the law of $S^{\mathcal W}_t$ for a randomly chosen clade $\mathcal W$ of age $t_0$ (Lemma~\ref{S:pf:cpp}). Set
$\Psi^{(t_0)}_\mu(\tau):=\E(N_\tau(S_t(T_{t_0})))/\E(N_\tau(L_{t_0}))$. Then
\begin{align}
\frac{\E(\PD(S_t(T_{t_0})))}{\E(\PD(L_{t_0}))}
&\overset{(1)}{=}\frac{\E\bigl(\int_0^{t_0}N_\tau(S_t(T_{t_0}))\dd\tau\bigr)}{\E\bigl(\int_0^{t_0}N_\tau(L_{t_0})\dd\tau\bigr)}
\overset{(2)}{=}\frac{\int_0^{t_0}\E(N_\tau(S_t(T_{t_0})))\dd\tau}{\int_0^{t_0}\E(N_\tau(L_{t_0}))\dd\tau}
\overset{(3)}{=}\frac{\int_0^{t_0}\E(N_\tau(L_{t_0}))\,\Psi^{(t_0)}_\mu(\tau)\dd\tau}{\int_0^{t_0}\E(N_\tau(L_{t_0}))\dd\tau}\notag\\
&\overset{(4)}{=}\frac{\int_0^{t_0}\frac{e^{(\lambda-\mu)t_0}}{p_{t_0}}\pi_\mu(\tau)\,\Psi^{(t_0)}_\mu(\tau)\dd\tau}{\int_0^{t_0}\frac{e^{(\lambda-\mu)t_0}}{p_{t_0}}\pi_\mu(\tau)\dd\tau}
\overset{(5)}{=}\frac{\int_0^{t_0}\pi_\mu(\tau)\,\Psi^{(t_0)}_\mu(\tau)\dd\tau}{\int_0^{t_0}\pi_\mu(\tau)\dd\tau},\label{S:pf:eq-chain-finite}
\end{align}
where
\begin{equation}\label{S:pf:eq-chain-psi}
\Psi^{(t_0)}_\mu(\tau)
\overset{(6)}{=}\frac{\E\bigl(\sum_{i=1}^{M}\mathbf 1\{C_i\cap S^{\mathcal W}_t\ne\emptyset\}\bigr)}{\E(M)}
\overset{(7)}{=}\pr\bigl(C\cap S^{\mathcal W(C)}_t\ne\emptyset\bigr)
\ \overset{(8)}{\underset{t_0\uparrow\infty}{\searrow}}\ \pr\bigl(C\cap S_t\ne\emptyset\bigr)=\Psi^f_\mu(\tau),
\end{equation}
and finally
\begin{equation}\label{S:pf:eq-chain-limit}
\frac{\int_0^{t_0}\pi_\mu\,\Psi^{(t_0)}_\mu\dd\tau}{\int_0^{t_0}\pi_\mu\dd\tau}
\ \overset{(9)}{\underset{t_0\uparrow\infty}{\longrightarrow}}\
\frac{\int_0^{\infty}\pi_\mu\,\Psi^f_\mu\dd\tau}{\int_0^{\infty}\pi_\mu\dd\tau}=\langle\Psi^f_\mu\rangle_{\pi_\mu}.
\end{equation}
\noindent  {The justification of these equalities is as follows:}

\noindent (1): the length of the subtree connecting $S$ to the root is
$\PD(S)=\int_0^{t_0}N_\tau(S)\dd\tau$, because the slab of heights
$[\tau,\tau+\dd\tau]$ contributes $N_\tau(S)\dd\tau$ to it. \\
\carola{(2), (3) and (5): Tonelli's theorem, the definition of $\Psi^{(t_0)}_\mu(\tau)$, which is identified as a probability in (6) and (7), and the cancellation of the factor $e^{(\lambda-\mu)t_0}/p_{t_0}$, which does not depend on $\tau$.} \\
(4): By \citet[equation~(2)]{harvey1994}, the average number of lineages present at time $t$ that have at least one descendant at a later time $T$, in a birth--death process that has not gone extinct at time $T$, is
\[
\hat N(t,T)=\frac{e^{(\lambda-\mu)t}}{P(T)}\,P(T-t),\qquad P(s)=\frac{\lambda-\mu}{\lambda-\mu e^{-(\lambda-\mu)s}},
\]
where $P(s)$ is the probability that a birth--death process has not gone extinct at time $s$ after its origin \citep[equation~(1)]{harvey1994}. In our notation $T=t_0$, $t=t_0-\tau$, $P(T-t)=R^1_\tau(\lambda,\mu)$ by equation~\eqref{S:pf:eq-R}, $P(T)=R^1_{t_0}(\lambda,\mu)=p_{t_0}$ and $\hat N(t,T)=\E(N_\tau(L_{t_0}))$, so that
\[
\E(N_\tau(L_{t_0}))=\frac{e^{(\lambda-\mu)(t_0-\tau)}}{p_{t_0}}\,R^1_\tau(\lambda,\mu)=\frac{e^{(\lambda-\mu)t_0}}{p_{t_0}}\,\pi_\mu(\tau).
\]
(6): by
Lemma~\ref{S:pf:cpp}, $T_{t_0}$ has the law of a randomly chosen clade $\mathcal W$
of age $t_0$, whose clades of age $\tau$ are the branches at height $\tau$ (marked on the dashed line in Figure~\ref{S:fig:cpp}). Hence
$N_\tau(L_{t_0})=M$ and $N_\tau(S_t(T_{t_0}))=\sum_{i=1}^{M}\mathbf 1\{C_i\cap S^{\mathcal W}_t\ne\emptyset\}$,
the cascade running on $\mathcal W$.\\
(7): Apply Lemma~\ref{S:pf:nested} with
$g(C_i,\mathcal W)=\pr(C_i\cap S^{\mathcal W}_t\ne\emptyset\mid C_i,\mathcal W)$. \\
(8): for a fixed realisation of the
bi-infinite tree, $\mathcal W(C)$ is bounded by the nearest depths $\ge t_0$ on
either side of $C$ (the depths $H_1$ and $H_{13}$ in Figure~\ref{S:fig:cpp}), so it is non-decreasing in $t_0$, and it exhausts $\mathbb Z$ because every depth $H_i$ is finite. By
Lemma~\ref{S:pf:comparison}(i) the indicator $\mathbf 1\{C\cap S^{\mathcal W(C)}_t\ne\emptyset\}$
is non-increasing in $t_0$, and by Definition~\ref{S:pf:window} its limit is
$\mathbf 1\{C\cap S_t\ne\emptyset\}$. Continuity of probability from above gives the
monotone convergence of the probabilities. \\
(9): the numerator of
equation~\eqref{S:pf:eq-chain-finite} equals
$\int_0^\infty\pi_\mu(\tau)\Psi^{(t_0)}_\mu(\tau)\mathbf 1\{\tau\le t_0\}\dd\tau$,
whose integrand converges pointwise by (8) and is bounded by $\pi_\mu$, which is
integrable because $R^1_\tau\le1$ and $\lambda>\mu$. Dominated convergence gives the
numerator, and monotone convergence the denominator, which is positive.

\ref{S:pf:repr-b} The chain is the same as in \ref{S:pf:repr-a}, with $\mu+\nu$ in place of $\mu$ in $\Psi^{(t_0)}$, $\Psi^f$ and $\pi$, and with the following changes.

\noindent (1) and (2): by the Poisson construction of the features, $\E(\FD(S))=\int_0^{t_0}n_\tau(S)\dd\tau$, where $n_\tau(S)\dd\tau$ is the expected number of features that are born in the slab of heights $[\tau,\tau+\dd\tau]$ and carried by some leaf of $S$. In the rest of the chain $n_\tau(\cdot)$ takes the place of $\E(N_\tau(\cdot))$. \\
(4): \carola{Here we count the lineages of the full birth--death process and not only those of the reconstructed tree. A feature that arises on a lineage without descendants at time $t_0$ is carried by no leaf, so for $\FD$ it makes no difference whether features are placed on all lineages (Section~\ref{sec:features}) or only on the edges of the reconstructed tree (Definition~\ref{S:def:mcpp}\ref{S:mcpp:features}).} Features arise at rate $r$ on each of the \carola{on average} $e^{(\lambda-\mu)(t_0-\tau)}$ lineages at height $\tau$ \carola{of the unconditioned process}, and a feature born at height $\tau$ is carried by some leaf with probability $R^1_\tau(\lambda,\mu+\nu)$, because its carriers form a birth--death process with rates $(\lambda,\mu+\nu)$. \carola{A feature that is carried by a leaf implies that the tree survives to time $t_0$, so conditioning on survival divides this expectation by $p_{t_0}$.} Hence the expected number of features born in the slab of heights $[\tau,\tau+\dd\tau]$ and carried by some leaf is
\[
\frac{r\,e^{(\lambda-\mu)t_0}}{p_{t_0}}\;\pi_{\mu+\nu}(\tau)\dd\tau,\qquad
\pi_{\mu+\nu}(\tau)=e^{-(\lambda-\mu)\tau}R^1_\tau(\lambda,\mu+\nu)=\frac{e^{-\nu\tau}}{W_{\mu+\nu}(\tau)} .
\]
Thus the weight $\pi_\mu$ is replaced by $r\,\pi_{\mu+\nu}$, and $r$ cancels in (5). \carola{For the unconditioned process this count is given in \citet[Lemma~4.2.3 and Appendix~A]{overwater2}.} \\
(6) and (7): with $A_i$ the carriers of a feature born on the
lineage of $C_i$ at height $\tau$, Lemma~\ref{S:pf:nested} is applied to the numerator
with $g=\pr(A_i\ne\emptyset,\ A_i\cap S^{\mathcal W}_t\ne\emptyset\mid\cdot)$ and to
the denominator with $g=\pr(A_i\ne\emptyset\mid\cdot)$, and the quotient of the two
right-hand sides is $\Psi^{(t_0)}_{\mu+\nu}(\tau)=\pr(A\cap S^{\mathcal W(C)}_t\ne\emptyset\mid A\ne\emptyset)$. \\
(8) and (9): unchanged, since $\{A\ne\emptyset\}$ does not depend on
$t_0$ and $0\le\Psi^{(t_0)}_{\mu+\nu}\le1$.
\end{proof} 
 
\subsection{Three monotonicity properties}\label{S:pf:sec-mono}
 
Lemma~\ref{S:pf:repr} reduces Theorem~\ref{S:thm:contagion} to a comparison of two averages. Three monotonicity properties are needed for it: features are younger than branch points (Lemma~\ref{S:pf:weights}), an average of a non-decreasing function is smaller under the younger age distribution (Lemma~\ref{S:pf:meanvalue}), and older clades survive better (Lemma~\ref{S:pf:age}). Lemma~\ref{S:pf:weights} says that, among living units, the proportion of features relative to branch points decreases with age.

\begin{lemma}[Weights]\label{S:pf:weights}
For $0\le\theta<\theta'$ the ratio $\tau\mapsto \pi_{\theta'}(\tau)/\pi_\theta(\tau)=R^1_\tau(\lambda,\theta')/R^1_\tau(\lambda,\theta)$ is non-increasing on $(0,\infty)$.
\end{lemma}
 
\begin{proof}
\carola{In the notation of the main text, $R^1_\tau(\lambda,\theta)=\sigma_a(\tau)$ with $a=\theta/\lambda$ (Lemma~\ref{lem:Rs}), and by Lemma~C of the main text the ratio $\tau\mapsto\sigma_{a'}(\tau)/\sigma_a(\tau)$ is strictly decreasing for $0\le a<a'$.}
\end{proof}
 
Lemma~\ref{S:pf:meanvalue} is the standard consequence for averages: a non-decreasing function has a smaller mean under the distribution that puts more mass on small ages.

\begin{lemma}[Mean values]\label{S:pf:meanvalue}
If $g: (0, \infty) \to [0,1]$ is non-decreasing and $\pi_{\theta'}/\pi_\theta$ is non-increasing, then $\langle g\rangle_{\pi_{\theta'}}\le\langle g\rangle_{\pi_\theta}$.
\end{lemma}
 
\begin{proof}
\carola{The normalised weights $\pi_\theta/\int_0^\infty\pi_\theta\dd\tau$ and $\pi_{\theta'}/\int_0^\infty\pi_{\theta'}\dd\tau$ are probability densities (the integrals are finite because $R^1_\tau\le1$ and $\lambda>\mu$), and by assumption their ratio is monotone, so the second is smaller than the first in the likelihood ratio order. As in Step~1 of the proof of Lemma~C and Step~(2) of the proof of Proposition~\ref{prop:mono} of the main text, this implies the usual stochastic order \citep[Thm.~1.C.1 together with Thm.~1.B.1]{shaked2007} and hence $\langle g\rangle_{\pi_{\theta'}}\le\langle g\rangle_{\pi_\theta}$ for the bounded non-decreasing function $g$ \citep[equation~(1.A.7)]{shaked2007}.}
\end{proof}
 
Lemma~\ref{S:pf:age} is the only place where the monotonicity of $f$ is used. An older clade contains a younger one, and this younger clade is in addition further away from its left neighbours than a randomly chosen clade of its age, which protects it under a catalyst.

\begin{lemma}[Age]\label{S:pf:age}
If $f$ is a catalyst, then $\tau\mapsto\Psi^f_\mu(\tau)$ is non-decreasing.
\end{lemma}
 
\begin{proof}
For a configuration $\mathcal K$ (the tree together with the marks of all leaves) write $S_t(\mathcal K)$
for the survivors of the cascade run on $\mathcal K$. Let $\tau<\tau'$, let
$C_{\tau'}$ be a randomly chosen clade of age $\tau'$ and $C^{(1)}\subseteq C_{\tau'}$ its
leftmost clade of age $\tau$. Let $C$ be a randomly chosen clade of age $\tau$ with
configuration $\mathcal K$ and left boundary depth $H_L$, and let $\mathcal K^\uparrow$
be the same configuration with $H_L$ replaced by a depth $H'_L\ge H_L$ that has
the law of $H$ given $H\ge\tau'$. Then
\[
\Psi^f_\mu(\tau')
=\pr\bigl(C_{\tau'}\cap S_t\neq\emptyset\bigr)
\overset{(1)}{\ge}\pr\bigl(C^{(1)}\cap S_t\neq\emptyset\bigr)
\overset{(2)}{=}\pr\bigl(C\cap S_t(\mathcal K^\uparrow)\neq\emptyset\bigr)
\overset{(3)}{\ge}\pr\bigl(C\cap S_t(\mathcal K)\neq\emptyset\bigr)
=\Psi^f_\mu(\tau).
\]
\begin{enumerate}\renewcommand{\theenumi}{(\arabic{enumi})}\renewcommand{\labelenumi}{\theenumi}
\item $C^{(1)}\subseteq C_{\tau'}$ in the same tree with the same cascade, so if
a leaf of $C^{(1)}$ survives, a leaf of $C_{\tau'}$ survives. In Figure~\ref{S:fig:cpp}, read with $\tau'=t_0$, the clade $C_{\tau'}$ consists of the leaves $1$--$12$ and $C^{(1)}=\{1,2\}$. Its left boundary depth is $H_1\ge\tau'$, whereas the randomly chosen clade $C$ of age $\tau$ has the left boundary depth $H_3$, which is only $\ge\tau$.
\item Scanning to the right from the first leaf of $C_{\tau'}$, the depths are
i.i.d.\ with law in equation~\eqref{eq:W}, and $C^{(1)}$ ends at the first depth $\ge\tau$.
Hence $C^{(1)}$, its interior depths, its right boundary depth and everything to
its right have the same law as for a randomly chosen clade of age $\tau$. Its left
boundary depth is the left boundary depth of $C_{\tau'}$, which has the law of
$H$ given $H\ge\tau'$, preceded by i.i.d.\ depths. This is the law of
$(C,\mathcal K^\uparrow)$. The coupling $H'_L\ge H_L$ exists by \citet[Thm.~1.A.1]{shaked2007}, which states that two random variables $X$ and $Y$ with $\pr(X>z)\le\pr(Y>z)$ for all $z$ can be realised on a common probability space such that $X\le Y$ almost surely. This condition holds for $H$ given $H\ge\tau$ and $H$ given $H\ge\tau'$: for $z\ge\tau'$,
$\pr(H\ge z\mid H\ge\tau)=W(\tau)/W(z)\le W(\tau')/W(z)=\pr(H\ge z\mid H\ge\tau')$,
and for $\tau\le z<\tau'$ the right-hand side is $1$.
\item $\mathcal K^\uparrow$ and $\mathcal K$ have the same leaves. Replacing $H_L$
by $H'_L\ge H_L$ enlarges every distance across the left boundary of $C$ and
leaves all other distances unchanged. By Lemma~\ref{S:pf:comparison}(ii), applied
on finite windows (Remark~\ref{S:pf:rem-windows}), no leaf dies earlier in
$\mathcal K^\uparrow$ than in $\mathcal K$, so
$S_t(\mathcal K)\subseteq S_t(\mathcal K^\uparrow)$.\qedhere
\end{enumerate}
\end{proof}
 
\subsection{The sandwich and the pointwise inequality}\label{S:pf:sec-sandwich}

The remaining ingredient compares a feature and a branch point of the same age $\tau$. The carriers $A$ of the feature form a subset of the clade $C$, so the feature is lost whenever the clade is. The difficulty is that conditioning on $A\ne\emptyset$ changes the law of $C$, because a clade that carries a feature tends to be larger than \carola{a randomly chosen} one. Lemma~\ref{S:pf:sandwich} removes this bias by passing to the sub-clade $C'$ that starts at the leftmost carrier.

Fix $\tau>0$ and consider the setting of Definition~\ref{S:pf:def-rho}. Write $\mathcal K$ for the whole configuration (the tree together with the marks of all leaves). On $\{A\ne\emptyset\}$ let $x_*$ be the leftmost carrier, let $C'\subseteq C$ consist of $x_*$ and the leaves of $C$ to its right, let $L:=C\setminus C'$, and let $\mathcal K'$ be obtained from $\mathcal K$ by deleting the leaves of $L$, the distances between the remaining leaves being unchanged.
 
\begin{lemma}[Sandwich]\label{S:pf:sandwich}
Write $S_t(\mathcal K)$ for the survivors of the cascade run on a configuration
$\mathcal K$. Then
\[
\pr\bigl(C'\cap S_t(\mathcal K')=\emptyset\bigm|A\ne\emptyset\bigr)
=\pr\bigl(C\cap S_t(\mathcal K)=\emptyset\bigr)=1-\Psi^f_\mu(\tau).
\]
In words: given that the feature is carried by some leaf, the clade $C'$ with its surroundings $\mathcal K'$ dies out with the same probability as a randomly chosen clade of age $\tau$.
\end{lemma}

\begin{remark}[Idea of the proof of Lemma~\ref{S:pf:sandwich}]\label{S:pf:rem-intuition}
\carola{Lemma~\ref{S:pf:sandwich} is a renewal property of the same kind as in \citet[Prop.~3.1]{lambert2009} and \citet[Thm.~3.1]{champagnat2012}, where the individuals that carry no additional mutation again form a coalescent point process. Here a mutation is the loss of the feature.} Toss a coin repeatedly and condition on the event that at least one head appears. The conditioning biases the tosses up to the first head, but the tosses after the first head are i.i.d.\ with their original law and independent of what came before \citep[Ch.~XIII]{feller1968}. In Lemma~\ref{S:pf:sandwich} the tosses are the leaves of $C$ read from left to right, a head is a carrier, $x_*$ is the first head, $L$ is the discarded prefix and $C'$ is what remains. \carola{We give a direct proof because two points need care. First, whether leaf $k$ is a carrier depends on the loss points on its whole root path, which it shares with the leaves to its left, so the index $N$ of the first carrier is not a geometric waiting time. The event $\{N=k\}$ still depends only on the pieces $1,\dots,k$, and this is all the proof needs. Second, the initial rates $\kappa_i$ and the thresholds $\xi_i$, which drive the cascade, do not enter the definition of $x_*$ and are therefore not biased by the conditioning.}
\end{remark}

\begin{proof}[Proof of Lemma~\ref{S:pf:sandwich}]
We first introduce some notation.

\emph{Pieces:} Number the leaves of $C$ as $1,2,\dots$ from left to right, so that $H_1\ge\tau$ is the left boundary depth of $C$. By Lemma~\ref{S:pf:cpp2}\ref{S:pf:cpp-c}, the edges below the lineage of $C$ at height $\tau$ are the root path of leaf $1$ together with the pendant edges of the leaves $2,3,\dots$, and these pieces are disjoint. In Figure~\ref{S:fig:cpp}, with the leaves of $C$ numbered $1,\dots,6$ in green, the root path of leaf $1$ carries one loss point and so does the pendant edge of leaf $4$. We group the randomness as follows:
\begin{itemize}
\item $Z_0$: the loss points on the root path of leaf $1$.
\item $Y_i:=(H_i,\ \text{loss points on the pendant edge of leaf }i)$ for $i\ge2$.
\item $M_i:=(\kappa_i,\xi_i)$, the marks of leaf $i$, for $i\ge1$.
\item $\mathcal E$: the left environment, that is, all depths and marks to the left of leaf $1$.
\end{itemize}
By Definition~\ref{S:def:mcpp} and the independence of Poisson processes on disjoint sets, $Z_0$, $(Y_i)_{i\ge2}$, $(M_i)_{i\ge1}$, $H_1$ and $\mathcal E$ are independent, the $Y_i$ are i.i.d.\ and the $M_i$ are i.i.d. A configuration is a function of a left environment, a boundary depth, a sequence of depths and a sequence of marks, and we write
\[
\mathcal K=\Gamma\bigl(\mathcal E,\,H_1,\,(H_{1+n})_{n\ge1},\,(M_n)_{n\ge1}\bigr).
\]
For a configuration $\Gamma(e,h,(h_n)_{n\ge1},(m_n)_{n\ge1})$ let $\Phi$ be the indicator that all leaves of its first clade are dead at time $t$, where the first clade is the run of leaves from the first leaf to the right of the boundary depth $h$ up to the first $n$ with $h_n\ge\tau$. Thus $\mathbf 1\{C\cap S_t(\mathcal K)=\emptyset\}=\Phi(\mathcal K)$.

\emph{Leftmost carrier:} Let $N:=\min\{i\ge1:\text{leaf }i\text{ is a carrier}\}$, with $N=\infty$ if $A=\emptyset$, so that $x_*=N$ and $\{A\ne\emptyset\}=\{N<\infty\}$. In Figure~\ref{S:fig:cpp}, $N=3$, the leaves $1$ and $2$ of $C$ form $L$, and after they are deleted the depth in front of $x_*$ is the boundary depth $H_L$. Leaf $i$ is a carrier if and only if $H_2,\dots,H_i<\tau$ and no loss point lies on its root path, which consists of the pendant edge of leaf $i$ and a part of the root paths of the leaves $1,\dots,i-1$. Hence
\begin{equation}\label{S:pf:eq-Nk}
\{N=k\}\in\sigma(Z_0,Y_2,\dots,Y_k)\qquad\text{for every }k\ge1 .
\end{equation}
On $\{N=k\}$, deleting the leaves $1,\dots,k-1$ of $L$ removes the depths $H_2,\dots,H_k$. The depth between $x_*=k$ and the leaf to the left of $C$ becomes $\max(H_1,\dots,H_k)=H_1$, because $H_1\ge\tau>H_2,\dots,H_k$, and all other distances are unchanged. Therefore, on $\{N=k\}$,
\begin{equation}\label{S:pf:eq-Kprime}
\mathcal K'=\mathcal K'_k:=\Gamma\bigl(\mathcal E,\,H_1,\,(H_{k+n})_{n\ge1},\,(M_{k-1+n})_{n\ge1}\bigr),
\qquad \mathbf 1\{C'\cap S_t(\mathcal K')=\emptyset\}=\Phi(\mathcal K'_k),
\end{equation}
since $C'$ is the first clade of $\mathcal K'_k$.

\emph{Calculation:}
\begin{align}
\pr\bigl(C'\cap S_t(\mathcal K')=\emptyset\bigm|A\ne\emptyset\bigr)
&\overset{(1)}{=}\sum_{k\ge1}\pr(N=k\mid N<\infty)\;\pr\bigl(C'\cap S_t(\mathcal K')=\emptyset\bigm|N=k\bigr)\notag\\
&\overset{(2)}{=}\sum_{k\ge1}\pr(N=k\mid N<\infty)\;\E\bigl(\Phi(\mathcal K'_k)\bigm|N=k\bigr)\notag\\
&\overset{(3)}{=}\sum_{k\ge1}\pr(N=k\mid N<\infty)\;\E\bigl(\Phi(\mathcal K'_k)\bigr)\notag\\
&\overset{(4)}{=}\sum_{k\ge1}\pr(N=k\mid N<\infty)\;\E\bigl(\Phi(\mathcal K)\bigr)\notag\\
&\overset{(5)}{=}\pr\bigl(C\cap S_t(\mathcal K)=\emptyset\bigr)=1-\Psi^f_\mu(\tau).\notag
\end{align}

\noindent \carola{Steps (1), (2) and (5) are the decomposition according to the value of $N$, equation~\eqref{S:pf:eq-Kprime}, and the definition of $\Phi$. The two remaining steps are justified as follows:}

\noindent (3): $\mathcal K'_k$ is a function of $\mathcal E$, $H_1$, $(Y_{k+n})_{n\ge1}$ and $(M_i)_{i\ge k}$, which are independent of $(Z_0,Y_2,\dots,Y_k)$ and hence, by equation~\eqref{S:pf:eq-Nk}, of the event $\{N=k\}$. \\
(4): the sequences $(H_{k+n})_{n\ge1}$ and $(M_{k-1+n})_{n\ge1}$ are i.i.d.\ with the same laws as $(H_{1+n})_{n\ge1}$ and $(M_n)_{n\ge1}$, and in both cases they are independent of each other and of $(\mathcal E,H_1)$. Hence $\mathcal K'_k$ and $\mathcal K$ have the same law.
\end{proof} 
\carola{For the field-of-bullets, $f\equiv1$, Lemma~\ref{S:pf:sandwich} already gives the comparison of a feature with a branch point of the same age (Lemma~\ref{S:pf:pointwise}): $A\subseteq C'$, and given $A\ne\emptyset$ the size $|C'|$ has the law of $|C|$, hence $\E\bigl((1-s)^{|A|}\mid A\ne\emptyset\bigr)\ge\E\bigl((1-s)^{|C|}\bigr)$.}

\begin{remark}[Size bias under tree-dependent rates]\label{S:rem:sizebias}
\carola{We make the size bias mentioned in Section~\ref{sec:rates} explicit in the extreme case of the example given there.} Let $C$ be a randomly chosen clade of age $\tau_0$ and $q=1/W(\tau_0)$, so that $\pr(|C|=k)=q(1-q)^{k-1}$ (Lemma~\ref{S:pf:cpp2}\ref{S:pf:cpp-a1}), and suppose that all species of $C$ survive if $|C|\ge3$ and none otherwise. A branch point of age $\tau_0$ then survives with probability $\pr(|C|\ge3)=(1-q)^2$. For a feature of age $\tau_0$ with carriers $A$, every leaf of $C$ is a carrier with probability $e^{-\nu\tau_0}$, and two leaves whose most recent common ancestor has height $h>0$ are both carriers with probability $e^{-\nu(\tau_0+h)}$. Hence $e^{\nu\tau_0}\,\pr(A\ne\emptyset\mid C)\le|C|$, and the left-hand side converges to $|C|$ as $\nu\to\infty$. Since $\E(|C|)=1/q<\infty$, dominated convergence gives
\begin{align*}
\pr\bigl(|C|\ge3\bigm|A\ne\emptyset\bigr)&=\frac{\E\bigl(\mathbf 1\{|C|\ge3\}\,\pr(A\ne\emptyset\mid C)\bigr)}{\pr(A\ne\emptyset)}\\
&\xrightarrow[\nu\to\infty]{}\ \frac{\E\bigl(|C|\,\mathbf 1\{|C|\ge3\}\bigr)}{\E(|C|)}=1-q^2-2q^2(1-q)=(1-q)^2(1+2q).
\end{align*}
The limit is the probability that a size-biased clade has at least three leaves.
\end{remark}

The strict inequality in Lemma~\ref{S:pf:pointwise}, and with it the strict inequalities in Theorems~\ref{S:thm:contagion} and~\ref{S:thm:sr-pd-supp}, require that a species survives a cascade of duration $t$ with positive probability. \carola{For a fixed leaf $0$ of the bi-infinite tree this is expressed through the quantity (recall Section~\ref{sec:results1})}
\begin{equation}\label{S:eq:Pi0}
\Pi_0:=\prod_{x\ne0}f\bigl(d(0,x)\bigr)\in[1,\infty],
\end{equation}
the factor by which the rate of this leaf is multiplied once every other species is dead. By the stationarity of the i.i.d.\ sequence $(H_i,\kappa_i,\xi_i)_{i\in\mathbb Z}$ its law does not depend on the choice of the leaf.

The strictness arguments below all rest on the same observation: a species with a low threshold dies whatever the other species do, and a species with a high threshold survives whatever the other species do.

\begin{lemma}[One species dies, another survives]\label{S:pf:dies-survives}
Assume $\Pi_0<\infty$ almost surely. Let $\mathcal F$ be the $\sigma$-field generated by the tree, the loss points of the features and the initial rates, and let $x\ne y$ be two leaves that may be random but are determined by $\mathcal F$. Then, almost surely,
\[
\pr\bigl(x\notin S_t,\ y\in S_t\bigm|\mathcal F\bigr)\ \ge\ \bigl(1-e^{-\kappa_xt}\bigr)\,e^{-\kappa_yt\,\Pi_y}\ >\ 0 ,
\qquad\text{where }\Pi_y:=\prod_{z\ne y}f\bigl(d(y,z)\bigr).
\]
\end{lemma}

\begin{proof}
Let $Q_1:=\{\xi_x\le\kappa_xt\}$ and $Q_2:=\{\xi_y>\kappa_yt\,\Pi_y\}$. Then
\begin{align}
\pr\bigl(x\notin S_t,\ y\in S_t\bigm|\mathcal F\bigr)
&\overset{(1)}{\ge}\pr\bigl(Q_1\cap Q_2\bigm|\mathcal F\bigr)\notag\\
&\overset{(2)}{=}\pr\bigl(Q_1\bigm|\mathcal F\bigr)\,\pr\bigl(Q_2\bigm|\mathcal F\bigr)\notag\\
&\overset{(3)}{=}\bigl(1-e^{-\kappa_xt}\bigr)\,e^{-\kappa_yt\,\Pi_y}\notag\\
&\overset{(4)}{>}0 .\notag
\end{align}
\noindent The justification of these steps is as follows:

\noindent (1): $Q_1\cap Q_2\subseteq\{x\notin S_t,\ y\in S_t\}$. Indeed, since $f\ge1$, the rate of $x$ is at least $\kappa_x$ on every window, so on $Q_1$ its cumulative hazard reaches the threshold $\xi_x$ by time $t$ on every window, and $x\notin S_t$. The rate of $y$ is at most $\kappa_y\Pi_y$ on every window, so on $Q_2$ its cumulative hazard stays below $\xi_y$ up to time $t$ on every window, and $y\in S_t$ by Definition~\ref{S:pf:window}. \\
(2): the thresholds $(\xi_i)_{i\in\mathbb Z}$ are independent of each other and of $\mathcal F$, and $x\ne y$ are determined by $\mathcal F$. Given $\mathcal F$, the events $Q_1$ and $Q_2$ therefore concern two different thresholds and fixed levels, so they are conditionally independent. \\
(3): the thresholds are $\mathrm{Exp}(1)$-distributed and independent of $\mathcal F$, and the levels $\kappa_xt$ and $\kappa_yt\,\Pi_y$ are determined by $\mathcal F$. \\
(4): $\kappa_x>0$ and $t>0$, and $\Pi_y<\infty$ almost surely. For the latter, every $\Pi_z:=\prod_{w\ne z}f(d(z,w))$ has the law of $\Pi_0$, because the sequence $(H_i,\kappa_i,\xi_i)_{i\in\mathbb Z}$ is i.i.d., so $\pr(\Pi_z=\infty)=0$ for every leaf $z$. \carola{As there are countably many leaves, almost surely $\Pi_z<\infty$ for all $z\in\mathbb Z$ simultaneously,} and this covers the random leaf $y$.
\end{proof}

The pointwise inequality now follows from Lemma~\ref{S:pf:sandwich} and Lemma~\ref{S:pf:comparison}: at every age $\tau$ a feature survives the cascade with smaller probability than a branch point.

\begin{lemma}[Pointwise inequality]\label{S:pf:pointwise}
Let $f\ge1$ and let the initial rates be equal or i.i.d. Then $\Psi^f_{\mu+\nu}(\tau)\le\Psi^f_\mu(\tau)$ for every $\tau>0$. If moreover $\Pi_0<\infty$ almost surely, the inequality is strict for every $\tau>0$.
\end{lemma}
 
\begin{proof}
Use the notation of Lemma~\ref{S:pf:sandwich} and write $S_t(\mathcal K)$,
$S_t(\mathcal K')$ for the survivors of the cascade run on $\mathcal K$,
resp.\ $\mathcal K'$, with the same thresholds and initial rates on the common
leaves. Then
\[
\pr\bigl(A\cap S_t(\mathcal K)=\emptyset\bigm| A\ne\emptyset\bigr)
\overset{(1)}{\ge}\pr\bigl(C'\cap S_t(\mathcal K)=\emptyset\bigm| A\ne\emptyset\bigr)
\overset{(2)}{\ge}\pr\bigl(C'\cap S_t(\mathcal K')=\emptyset\bigm| A\ne\emptyset\bigr)
\overset{(3)}{=}\pr\bigl(C\cap S_t=\emptyset\bigr).
\]
\begin{enumerate}\renewcommand{\theenumi}{(\arabic{enumi})}\renewcommand{\labelenumi}{\theenumi}
\item $A\subseteq C'$: if all leaves of
$C'$ are dead, so are all carriers. In Figure~\ref{S:fig:cpp}, $A=\{5,7,8\}\subseteq C'=\{5,\dots,8\}$.
\item $\mathcal K$ arises from $\mathcal K'$ by inserting the leaves of $L$ (the leaves $3$ and $4$ in Figure~\ref{S:fig:cpp}), with
all other distances, rates and thresholds unchanged, by the definition of $\mathcal K'$. By Lemma~\ref{S:pf:comparison}(i),
applied on finite windows (Remark~\ref{S:pf:rem-windows}), no leaf of $\mathcal K'$
dies later in $\mathcal K$ than in $\mathcal K'$, so
$C'\cap S_t(\mathcal K)\subseteq C'\cap S_t(\mathcal K')$.
\item This is Lemma~\ref{S:pf:sandwich}.
\end{enumerate}
Taking complements,
$\Psi^f_{\mu+\nu}(\tau)=1-\pr(A\cap S_t=\emptyset\mid A\ne\emptyset)\le
1-\pr(C\cap S_t=\emptyset)=\Psi^f_\mu(\tau)$.

\emph{Strictness.} We prove that (1) is strict if $\Pi_0<\infty$ almost surely. Let
\[
B:=\{A\cap S_t(\mathcal K)=\emptyset\}\setminus\{C'\cap S_t(\mathcal K)=\emptyset\}
\]
be the event that all carriers are dead at time $t$ but some leaf of $C'$ is alive. Let $y$ be the leaf of $C$ immediately to the right of $x_*$, when it exists, and let
\[
B_0:=\{|C|\ge2\}\cap\{A=\{x_*\}\}\cap\{y\in C'\}
\]
be the event that $x_*$ is the only carrier and has a right neighbour in $C$. Let $\mathcal F$ be the $\sigma$-field of Lemma~\ref{S:pf:dies-survives}. Then
\begin{align}
&\pr\bigl(A\cap S_t(\mathcal K)=\emptyset\bigm|A\ne\emptyset\bigr)-\pr\bigl(C'\cap S_t(\mathcal K)=\emptyset\bigm|A\ne\emptyset\bigr)\notag\\
&\qquad\overset{(a)}{=}\pr(B\mid A\ne\emptyset)=\frac{\pr(B,\ A\ne\emptyset)}{\pr(A\ne\emptyset)}=\frac{\pr(B)}{\pr(A\ne\emptyset)}\notag\\
&\qquad\overset{(b)}{\ge}\frac{\pr\bigl(B_0\cap\{x_*\notin S_t(\mathcal K)\}\cap\{y\in S_t(\mathcal K)\}\bigr)}{\pr(A\ne\emptyset)}\notag\\
&\qquad\overset{(c)}{=}\frac{\E\bigl(\mathbf 1_{B_0}\,\pr(x_*\notin S_t(\mathcal K),\ y\in S_t(\mathcal K)\mid\mathcal F)\bigr)}{\pr(A\ne\emptyset)}\notag\\
&\qquad\overset{(d)}{\ge}\frac{\E\bigl(\mathbf 1_{B_0}\,(1-e^{-\kappa_{x_*}t})\,e^{-\kappa_yt\,\Pi_y}\bigr)}{\pr(A\ne\emptyset)}\notag\\
&\qquad\overset{(e)}{>}0 .\notag
\end{align}

\noindent {The justification of these equalities and inequalities is as follows:}

\noindent (a): $A\subseteq C'$, so $\{C'\cap S_t(\mathcal K)=\emptyset\}\subseteq\{A\cap S_t(\mathcal K)=\emptyset\}$\carola{, and the difference of the probabilities of two nested events is the probability of their set difference}. Moreover $B\subseteq\{A\ne\emptyset\}$, because $C'$ is defined on $\{A\ne\emptyset\}$ only. \\
(b): on $B_0$ the only carrier is $x_*$ and $y$ is a leaf of $C'$. If in addition $x_*$ is dead and $y$ is alive at time $t$, then $A\cap S_t(\mathcal K)=\emptyset$ and $C'\cap S_t(\mathcal K)\ne\emptyset$, which is $B$. \\
\carola{(c) and (d): $B_0$ depends on the tree and the loss points only, so $B_0\in\mathcal F$, and on $B_0$ the leaves $x_*$ and $y$ are distinct and determined by $\mathcal F$, so that Lemma~\ref{S:pf:dies-survives} applies with $x=x_*$.} \\
(e): the integrand is strictly positive on $B_0$ by Lemma~\ref{S:pf:dies-survives}, and $\pr(B_0)>0$: $|C|\ge2$ has positive probability by Lemma~\ref{S:pf:cpp2}\ref{S:pf:cpp-b}, and given the tree, with positive probability the feature has no loss point on the root path of leaf $1$ and at least one loss point on the pendant edge of every other leaf of $C$, in which case $A=\{1\}$, $x_*=1$ and $y=2$.

Hence (1) is strict, and so is the conclusion $\Psi^f_{\mu+\nu}(\tau)<\Psi^f_\mu(\tau)$.
\end{proof} 

\subsection{Proof of Theorem~\ref{S:thm:contagion}}\label{S:pf:sec-thm}

We can now combine the four ingredients listed at the beginning of Section~\ref{S:sec:proofs-ineq}.

\begin{theorem}[FD--PD inequality under catalysis, Theorem~\ref{thm:contagion}(ii) of the main text]\label{S:thm:contagion}
Let $\lambda>\mu\ge0$ and $\nu>0$, let $f:[0,\infty)\to[1,\infty)$ be non-increasing and let the initial rates be equal or i.i.d. Then for every $t>0$,
\[
\varphi^f_{FD}(t)\;\le\;\varphi^f_{PD}(t),
\]
with strict inequality if $\Pi_0<\infty$ almost surely, where $\Pi_0$ is defined in equation~\eqref{S:eq:Pi0}.
\end{theorem}

\begin{proof}[Proof of Theorem~\ref{S:thm:contagion}]
By Lemma~\ref{S:pf:repr}, $\varphi^f_{FD}(t)=\langle\Psi^f_{\mu+\nu}\rangle_{\pi_{\mu+\nu}}$ and $\varphi^f_{PD}(t)=\langle\Psi^f_\mu\rangle_{\pi_\mu}$. Lemma~\ref{S:pf:pointwise} gives $\Psi^f_{\mu+\nu}\le\Psi^f_\mu$ pointwise, so $\langle\Psi^f_{\mu+\nu}\rangle_{\pi_{\mu+\nu}}\le\langle\Psi^f_\mu\rangle_{\pi_{\mu+\nu}}$. Lemma~\ref{S:pf:age} shows that $\Psi^f_\mu$ is non-decreasing and Lemma~\ref{S:pf:weights} that $\pi_{\mu+\nu}/\pi_\mu$ is non-increasing, so Lemma~\ref{S:pf:meanvalue} gives $\langle\Psi^f_\mu\rangle_{\pi_{\mu+\nu}}\le\langle\Psi^f_\mu\rangle_{\pi_\mu}$. Hence
\[
\varphi^f_{FD}(t)=\langle\Psi^f_{\mu+\nu}\rangle_{\pi_{\mu+\nu}}\le\langle\Psi^f_\mu\rangle_{\pi_{\mu+\nu}}\le\langle\Psi^f_\mu\rangle_{\pi_\mu}=\varphi^f_{PD}(t).
\]
If $\Pi_0<\infty$ a.s., Lemma~\ref{S:pf:pointwise} gives $\Psi^f_{\mu+\nu}(\tau)<\Psi^f_\mu(\tau)$ for every $\tau>0$, and since $\pi_{\mu+\nu}$ is a positive density on $(0,\infty)$, the first inequality in the chain is strict.
\end{proof}

\section{Species richness}\label{S:sec:sr-supp}

In this section we prove the results on species richness: the retained fraction of species richness is the survival probability of a randomly chosen species, it is the value at age zero of the survival probabilities $\Psi^f_\theta$, it is bounded by the retained fraction of PD, and feature diversity interpolates between species richness and PD as the loss rate $\nu$ varies. The last subsection computes \carola{the catalytic load} $K$ and gives a sufficient condition for $\Pi_0$ to be finite. Throughout, $f\ge1$ and the initial rates are equal or i.i.d., as in Theorem~\ref{S:thm:contagion}. The cascade on the bi-infinite tree is the one of Definition~\ref{S:pf:window}, and for a configuration $\mathcal K$ we write $S_t(\mathcal K)$ for its survivors, so that $S_t=S_t(\mathcal K)$ for the configuration of Definition~\ref{S:def:mcpp}.

The retained fraction $\varphi^f_{SR}(t)$ of species richness is defined in equation~\eqref{S:eq:phi-s} (Definition~\ref{def:sr}), and the cascade runs on $T_{t_0}$ with expectations over the tree, the marks and the cascade.

\subsection{The randomly chosen species}\label{S:sec:typical}

\carola{Recall from Section~\ref{sec:results1} that} the leaf $0$ of the bi-infinite coalescent point process is called the \emph{randomly chosen species}. By the stationarity of the i.i.d.\ sequence $(H_i,\kappa_i,\xi_i)_{i\in\mathbb Z}$ every leaf has the same law of its configuration, so nothing depends on the choice of the index $0$. Two quantities describe the tree around the randomly chosen species. The first is the factor $\Pi_0$ introduced in equation~\eqref{S:eq:Pi0}. The second is \carola{its \emph{catalytic load}}
\begin{equation}\label{S:eq:K}
K:=\E\Bigl(\sum_{x\ne0}\bigl(f(d(0,x))-1\bigr)\Bigr)\in[0,\infty] ,
\end{equation}
\carola{the expected sum of the relative increases of its extinction rate that are caused by the deaths of all other species.} The following is the analogue of Lemma~\ref{S:pf:nested} with leaves in place of clades of age $\tau$. It says that the average over the species of the tree $T_{t_0}$ equals the expectation for the randomly chosen species.

\begin{lemma}[Randomly chosen species]\label{S:lem:typical-leaf}
Let $t_0>0$, let $\mathcal W$ be a randomly chosen clade of age $t_0$ with leaves $x_1,\dots,x_{|\mathcal W|}$, and let $\mathcal W(0)$ be the clade of age $t_0$ containing the randomly chosen species $0$. For every measurable $g\ge0$ of a leaf together with its configuration,
\[
\frac{\E\bigl(\sum_{i=1}^{|\mathcal W|}g(x_i,\mathcal W)\bigr)}{\E(|\mathcal W|)}=\E\bigl(g(0,\mathcal W(0))\bigr).
\]
\end{lemma}

\begin{proof}
This is Lemma~\ref{S:pf:nested} with $\tau=0$, where every leaf is a clade of its own.
\end{proof}

\subsection{Species richness as the unit of age zero}

Lemma~\ref{S:lem:sr-rep-supp} identifies the retained fraction of species richness with the survival probability of the randomly chosen species, and shows that it is the common limit of the survival probabilities of branch points and of features as their age tends to zero. This is the precise sense in which a species is the diversity unit of age zero.

\begin{lemma}[Species richness is the unit of age zero, Lemma~\ref{lem:sr-rep} of the main text]\label{S:lem:sr-rep-supp}
The limit that defines $\varphi^f_{SR}(t)$ in equation~\eqref{S:eq:phi-s} exists and equals the probability that the randomly chosen species $0$ survives the cascade on the bi-infinite tree,
\[
\varphi^f_{SR}(t)=\pr\bigl(0\in S_t\bigr).
\]
Moreover
\[
\lim_{\tau\downarrow0}\Psi^f_\mu(\tau)=\lim_{\tau\downarrow0}\Psi^f_{\mu+\nu}(\tau)=\varphi^f_{SR}(t),
\]
and more precisely there is a function $\rho(\tau)\to0$ as $\tau\downarrow0$, not depending on $\nu$, such that
\begin{equation}\label{S:eq:sr-unif}
\bigl|\Psi^f_{\mu+\nu}(\tau)-\varphi^f_{SR}(t)\bigr|\le\rho(\tau)\qquad\text{for all }\nu>0\text{ and }\tau>0 .
\end{equation}
\end{lemma}

\begin{proof}

\emph{Part 1: existence and identification of the limit.} Let $\mathcal W$ be a randomly chosen clade of age $t_0$ with leaves $x_1,\dots,x_{|\mathcal W|}$, and let $S^{\mathcal W}_t$ be the survivors of the cascade run on $\mathcal W$ alone. Then
\begin{equation}\label{S:eq:sr-chain1}
\frac{\E(|S_t(T_{t_0})|)}{\E(|L_{t_0}|)}
\overset{(1)}{=}\frac{\E\bigl(\sum_{i=1}^{|\mathcal W|}\mathbf 1\{x_i\in S^{\mathcal W}_t\}\bigr)}{\E(|\mathcal W|)}
\overset{(2)}{=}\pr\bigl(0\in S^{\mathcal W(0)}_t\bigr)
\ \overset{(3)}{\underset{t_0\uparrow\infty}{\searrow}}\ \pr\bigl(0\in S_t\bigr).
\end{equation}
\noindent \carola{Step (1) holds because $T_{t_0}$ has the law of $\mathcal W$ (Lemma~\ref{S:pf:cpp}), step (2) is Lemma~\ref{S:lem:typical-leaf} with $g(x,\mathcal W)=\pr(x\in S^{\mathcal W}_t\mid\mathcal W)$, and step (3) is proved like step (8) in the proof of Lemma~\ref{S:pf:repr}, with the leaf $0$ in place of the clade $C$.} Thus the limit that defines $\varphi^f_{SR}(t)$ exists and equals $\pr(0\in S_t)$.

\emph{Part 2: a coupling, and the limit of $\Psi^f_\mu$.} To compare a randomly chosen clade of age $\tau$ with a randomly chosen species, we construct both on the same probability space, in such a way that they coincide with probability close to one when $\tau$ is small. Let $(H_i,\kappa_i,\xi_i)_{i\in\mathbb Z}$ be the i.i.d.\ sequence of Definition~\ref{S:def:mcpp}, and let $\hat H_0$ be an independent random variable with the law of $H$ given $H\ge\tau$. Put $H'_0:=H_0$ on $\{H_0\ge\tau\}$ and $H'_0:=\hat H_0$ on $\{H_0<\tau\}$. Then $H'_0$ has the law of $H$ given $H\ge\tau$ and is independent of $(H_i)_{i\ne0}$ and of all marks. Let $\mathcal K$ be the configuration with depths $(H_i)_{i\in\mathbb Z}$ and $\mathcal K^\tau$ the configuration with depths $(\dots,H_{-1},H'_0,H_1,H_2,\dots)$, with the same marks. In $\mathcal K^\tau$ the run of leaves starting at $0$ and ending before the first index $i\ge1$ with $H_i\ge\tau$ is a randomly chosen clade $C$ of age $\tau$ with its configuration (Definition~\ref{S:def:mcpp}\ref{S:mcpp:clades}), and the feature of Definition~\ref{S:pf:def-rho} is born on the lineage of $C$ at height $\tau$. Let
\[
G:=\{H_0\ge\tau\}\cap\{H_1\ge\tau\}
\]
be the event that the clade consists of the leaf $0$ alone and that the two configurations agree. More precisely, on $G$ we have $H'_0=H_0$, so $\mathcal K^\tau=\mathcal K$ and $S_t(\mathcal K^\tau)=S_t$, and $C=\{0\}$ because the clade ends at $H_1\ge\tau$. Since $H_0$ and $H_1$ have the law in equation~\eqref{eq:W},
\begin{equation}\label{S:eq:sr-Gc}
\pr(G^c)\le\pr(H_0<\tau)+\pr(H_1<\tau)=2\bigl(1-1/W(\tau)\bigr)\xrightarrow[\tau\downarrow0]{}0 .
\end{equation}
With this coupling,
\begin{align}
\bigl|\Psi^f_\mu(\tau)-\pr(0\in S_t)\bigr|
&=\bigl|\pr\bigl(C\cap S_t(\mathcal K^\tau)\ne\emptyset\bigr)-\pr(0\in S_t)\bigr|\notag\\
&=\bigl|\pr\bigl(C\cap S_t(\mathcal K^\tau)\ne\emptyset,\ G^c\bigr)-\pr\bigl(0\in S_t,\ G^c\bigr)\bigr|\notag\\
&\le\pr(G^c)\ \longrightarrow\ 0\qquad(\tau\downarrow0),\notag
\end{align}
\carola{because on $G$ the events $\{C\cap S_t(\mathcal K^\tau)\ne\emptyset\}$ and $\{0\in S_t\}$ coincide, so that their parts inside $G$ cancel, and by equation~\eqref{S:eq:sr-Gc}.}

\emph{Part 3: the limit of $\Psi^f_{\mu+\nu}$, uniformly in $\nu$.} With the coupling and the event $G$ of Part 2, write
\begin{align*}
a&:=\pr\bigl(0\in S_t,\ G\bigr), & r_1&:=e^{\nu\tau}\,\pr\bigl(A\cap S_t(\mathcal K^\tau)\ne\emptyset,\ G^c\bigr),\\
b&:=\pr(G), & r_2&:=e^{\nu\tau}\,\pr\bigl(A\ne\emptyset,\ G^c\bigr),
\end{align*}
and $\eta(\tau):=\E\bigl(|C|\,\mathbf 1_{G^c}\bigr)$. Then
\begin{align}
\Psi^f_{\mu+\nu}(\tau)
&\overset{(1)}{=}\frac{\pr\bigl(A\cap S_t(\mathcal K^\tau)\ne\emptyset\bigr)}{\pr(A\ne\emptyset)}\notag\\
&\overset{(2)}{=}\frac{\pr\bigl(A\cap S_t(\mathcal K^\tau)\ne\emptyset,\ G\bigr)+\pr\bigl(A\cap S_t(\mathcal K^\tau)\ne\emptyset,\ G^c\bigr)}{\pr(A\ne\emptyset,\ G)+\pr(A\ne\emptyset,\ G^c)}\notag\\
&\overset{(3)}{=}\frac{e^{-\nu\tau}a+e^{-\nu\tau}r_1}{e^{-\nu\tau}b+e^{-\nu\tau}r_2}
=\frac{a+r_1}{b+r_2},\label{S:eq:sr-chain3}
\end{align}
and, for $\tau$ so small that $b\ge\tfrac12$,
\begin{align}
\bigl|\Psi^f_{\mu+\nu}(\tau)-\pr(0\in S_t)\bigr|
&\overset{(4)}{\le}\Bigl|\frac{a+r_1}{b+r_2}-\frac ab\Bigr|+\Bigl|\frac ab-\pr(0\in S_t)\Bigr|\notag\\
&\overset{(5)}{\le}\frac{r_1+r_2}{b}+\frac{\pr(G^c)}{b}\notag\\
&\overset{(6)}{\le}4\,\eta(\tau)+2\,\pr(G^c)=:\rho(\tau)\notag\\
&\overset{(7)}{\longrightarrow}0\qquad(\tau\downarrow0).\notag
\end{align}
\noindent The justification of these steps is as follows:

\noindent \carola{(1), (2) and (4): the definition of $\Psi^f_{\mu+\nu}(\tau)$ as a conditional probability, the decomposition according to $G$ and $G^c$, and the triangle inequality together with equation~\eqref{S:eq:sr-chain3}.} \\
(3): on $G$ the clade is $\{0\}$ and its lineage at height $\tau$ is the stem of leaf $0$, of length $\tau$. Hence $A=\{0\}$ if no loss point lies on this stem, and $A=\emptyset$ otherwise. The first event has probability $e^{-\nu\tau}$ and is independent of the tree, the marks and the cascade. This gives $\pr(A\cap S_t(\mathcal K^\tau)\ne\emptyset,\ G)=e^{-\nu\tau}a$ and $\pr(A\ne\emptyset,\ G)=e^{-\nu\tau}b$. The terms on $G^c$ are $e^{-\nu\tau}r_1$ and $e^{-\nu\tau}r_2$ by the definition of $r_1$ and $r_2$. \\
(5): for the first term, $\bigl|\frac{a+r_1}{b+r_2}-\frac ab\bigr|=\frac{|b\,r_1-a\,r_2|}{b(b+r_2)}\le\frac{r_1}{b}+\frac{a\,r_2}{b(b+r_2)}\le\frac{r_1+r_2}{b}$, because $a\le b$. For the second term, $a=\pr(0\in S_t)-\pr(0\in S_t,\ G^c)$ and $b=1-\pr(G^c)$ give $|a-b\,\pr(0\in S_t)|\le\pr(G^c)$. \\
(6): $b\ge\tfrac12$, and $0\le r_1\le r_2\le\eta(\tau)$. The last bound holds because, given all depths and marks, each leaf of $C$ is a carrier with probability $e^{-\nu\tau}$, its root path having length $\tau$, so that the conditional probability of $\{A\ne\emptyset\}$ is at most $|C|\,e^{-\nu\tau}$, and $G^c$ is determined by the depths. \\
(7): $\pr(G^c)\to0$ by equation~\eqref{S:eq:sr-Gc}. By the Cauchy--Schwarz inequality, $\eta(\tau)\le(\E(|C|^2))^{1/2}\,\pr(G^c)^{1/2}$, and $\E(|C|^2)=(2-q)/q^2$ with $q=1/W(\tau)\to1$ (Lemma~\ref{S:pf:cpp2}\ref{S:pf:cpp-b}), so $\eta(\tau)\to0$.

\noindent The function $\rho$ does not depend on $\nu$. Setting $\rho(\tau):=1$ for the remaining values of $\tau$, we obtain equation~\eqref{S:eq:sr-unif}, and in particular $\Psi^f_{\mu+\nu}(\tau)\to\pr(0\in S_t)=\varphi^f_{SR}(t)$ as $\tau\downarrow0$.
\end{proof}
Since older units survive better under a catalyst (Lemma~\ref{S:pf:age}), the unit of age zero survives worst. Averaging over the ages of branch points gives the comparison of species richness with phylogenetic diversity.

\begin{theorem}[Species richness and phylogenetic diversity, Theorem~\ref{thm:sr-pd} of the main text]\label{S:thm:sr-pd-supp}
Let $f$ be a catalyst \carola{and let the initial rates be equal or i.i.d.} Then for every $t>0$,
\[
\varphi^f_{SR}(t)\le\varphi^f_{PD}(t),
\]
with strict inequality if $\Pi_0<\infty$ almost surely.
\end{theorem}

\begin{proof}
By Lemma~\ref{S:pf:age}, $\tau\mapsto\Psi^f_\mu(\tau)$ is non-decreasing, so for every $\tau>0$ and every $0<\tau'<\tau$ we have $\Psi^f_\mu(\tau)\ge\Psi^f_\mu(\tau')$. Letting $\tau'\downarrow0$ and using Lemma~\ref{S:lem:sr-rep-supp} gives $\Psi^f_\mu(\tau)\ge\varphi^f_{SR}(t)$ for every $\tau>0$. By Lemma~\ref{S:pf:repr}, $\varphi^f_{PD}(t)=\langle\Psi^f_\mu\rangle_{\pi_\mu}$ is an average of $\Psi^f_\mu$ against the probability density $\pi_\mu/\int\pi_\mu$, hence $\varphi^f_{PD}(t)\ge\varphi^f_{SR}(t)$.

\emph{Strictness.} Assume $\Pi_0<\infty$ a.s.\ and fix $\tau>0$. Let $C$ be a randomly chosen clade of age $\tau$ with configuration $\mathcal K_C$ and leaves $1,\dots,|C|$ from left to right, and let $\mathcal K_0$ be the configuration of the randomly chosen species $0$ of Section~\ref{S:sec:typical}. We show $\Psi^f_\mu(\tau)>\varphi^f_{SR}(t)$. Since $\pi_\mu$ is a positive density on $(0,\infty)$, the average is then strictly larger than $\varphi^f_{SR}(t)$ as well.

First, $\pr(1\in S_t(\mathcal K_C))\ge\pr(0\in S_t(\mathcal K_0))=\varphi^f_{SR}(t)$. Indeed, by Lemma~\ref{S:pf:cpp2}\ref{S:pf:cpp-b} the configuration $\mathcal K_C$ seen from leaf $1$ differs from $\mathcal K_0$ seen from leaf $0$ only in the depth to the left of the reference leaf, which has the law of $H$ given $H\ge\tau$ in $\mathcal K_C$ and the law in equation~\eqref{eq:W} in $\mathcal K_0$. By \citet[Thm.~1.A.1]{shaked2007} these can be coupled so that the depth in $\mathcal K_C$ is the larger one, which enlarges every distance across the left boundary of the reference leaf and leaves all other distances unchanged. By Lemma~\ref{S:pf:comparison}(ii), applied on finite windows (Remark~\ref{S:pf:rem-windows}), leaf $1$ dies in $\mathcal K_C$ no earlier than leaf $0$ in $\mathcal K_0$.

Second, $\Psi^f_\mu(\tau)>\pr(1\in S_t(\mathcal K_C))$. Indeed,
\begin{align}
\Psi^f_\mu(\tau)-\pr\bigl(1\in S_t(\mathcal K_C)\bigr)
&\overset{(1)}{=}\pr\bigl(C\cap S_t(\mathcal K_C)\ne\emptyset,\ 1\notin S_t(\mathcal K_C)\bigr)\notag\\
&\overset{(2)}{\ge}\pr\bigl(|C|\ge2,\ 1\notin S_t(\mathcal K_C),\ 2\in S_t(\mathcal K_C)\bigr)\notag\\
&\overset{(3)}{=}\E\bigl(\mathbf 1\{|C|\ge2\}\,\pr(1\notin S_t(\mathcal K_C),\ 2\in S_t(\mathcal K_C)\mid\mathcal F)\bigr)\notag\\
&\overset{(4)}{>}0 .\notag
\end{align}
\noindent \carola{Here (1) uses $\{1\in S_t(\mathcal K_C)\}\subseteq\{C\cap S_t(\mathcal K_C)\ne\emptyset\}$, (2) that leaf $2$ belongs to $C$ if $|C|\ge2$, and (3) the $\sigma$-field $\mathcal F$ of Lemma~\ref{S:pf:dies-survives}, which contains the event $\{|C|\ge2\}$. For (4), the conditional probability is strictly positive by Lemma~\ref{S:pf:dies-survives} with $x=1$ and $y=2$, and $|C|\ge2$ has positive probability by Lemma~\ref{S:pf:cpp2}\ref{S:pf:cpp-b}.}
\end{proof}

\subsection{Feature diversity interpolates}

Proposition~\ref{S:prop:fd-interp-supp} places feature diversity between the two other measures. For small $\nu$ a feature is carried by its whole clade and behaves like a branch point. For large $\nu$ only features of age close to zero are alive, and these behave like species.

\begin{proposition}[Feature diversity interpolates, Proposition~\ref{prop:fd-interp}(i),(ii) of the main text]\label{S:prop:fd-interp-supp}
Let $f\ge1$ and let the initial rates be equal or i.i.d.
\begin{enumerate}\renewcommand{\theenumi}{(\roman{enumi})}\renewcommand{\labelenumi}{\theenumi}
\item\label{S:interp-i-supp} As $\nu\downarrow0$, $\varphi^f_{FD}(t)\to\varphi^f_{PD}(t)$.
\item\label{S:interp-ii-supp} As $\nu\to\infty$, $\varphi^f_{FD}(t)\to\varphi^f_{SR}(t)$.
\end{enumerate}
\end{proposition}

\begin{proof}
\ref{S:interp-i-supp} Let $C$ be a randomly chosen clade of age $\tau$ with configuration $\mathcal K$, and let $\ell(C)$ be the total length of the edges of the tree below the lineage of $C$ at height $\tau$, which is finite because $|C|$ is finite. We first show that $\Psi^f_{\mu+\nu}(\tau)\to\Psi^f_\mu(\tau)$ for every $\tau>0$. For this,
\begin{equation}\label{S:eq:interp-sandwich}
\E\bigl(e^{-\nu\ell(C)}\,\mathbf 1\{C\cap S_t\ne\emptyset\}\bigr)
\overset{(1)}{=}\pr\bigl(A=C,\ C\cap S_t\ne\emptyset\bigr)
\overset{(2)}{\le}\pr\bigl(A\cap S_t\ne\emptyset\bigr)
\overset{(3)}{\le}\pr\bigl(C\cap S_t\ne\emptyset\bigr)=\Psi^f_\mu(\tau),
\end{equation}
and, in the same way, $\E\bigl(e^{-\nu\ell(C)}\bigr)=\pr(A=C)\le\pr(A\ne\emptyset)\le1$. Since 
$$\Psi^f_{\mu+\nu}(\tau)=\pr(A\cap S_t\ne\emptyset)/\pr(A\ne\emptyset),$$  these bounds give
\begin{equation}\label{S:eq:interp-bounds}
\E\bigl(e^{-\nu\ell(C)}\,\mathbf 1\{C\cap S_t\ne\emptyset\}\bigr)\ \overset{(4)}{\le}\ \Psi^f_{\mu+\nu}(\tau)\ \overset{(5)}{\le}\ \frac{\Psi^f_\mu(\tau)}{\E\bigl(e^{-\nu\ell(C)}\bigr)},
\end{equation}
and both sides of equation~\eqref{S:eq:interp-bounds} converge to $\Psi^f_\mu(\tau)$ as $\nu\downarrow0$ (6). Then
\begin{align}
\lim_{\nu\downarrow0}\varphi^f_{FD}(t)
&\overset{(7)}{=}\lim_{\nu\downarrow0}\frac{\int_0^\infty\pi_{\mu+\nu}(\tau)\,\Psi^f_{\mu+\nu}(\tau)\dd\tau}{\int_0^\infty\pi_{\mu+\nu}(\tau)\dd\tau}
\overset{(8)}{=}\frac{\int_0^\infty\pi_{\mu}(\tau)\,\Psi^f_{\mu}(\tau)\dd\tau}{\int_0^\infty\pi_{\mu}(\tau)\dd\tau}
\overset{(9)}{=}\varphi^f_{PD}(t).\notag
\end{align}
\noindent The justification of these steps is as follows:

\noindent (1): the feature is carried by every leaf of $C$ if and only if no loss point lies on the edges below the lineage of $C$, so $\pr(A=C\mid\mathcal K)=e^{-\nu\ell(C)}$, and the loss points are independent of the cascade. \\
\carola{(2) and (3): $\{A=C\}\cap\{C\cap S_t\ne\emptyset\}\subseteq\{A\cap S_t\ne\emptyset\}$, and $A\subseteq C$.} \\
\carola{(4) and (5): by equation~\eqref{S:eq:interp-sandwich} the numerator of $\Psi^f_{\mu+\nu}(\tau)$ lies between the left-hand side of equation~\eqref{S:eq:interp-sandwich} and $\Psi^f_\mu(\tau)$, and its denominator lies between $\E(e^{-\nu\ell(C)})$ and $1$.} \\
(6): $e^{-\nu\ell(C)}\uparrow1$ as $\nu\downarrow0$ for every realisation, so both expectations converge by dominated convergence. \\
(7) and (9): Lemma~\ref{S:pf:repr}. \\
(8): $\pi_{\mu+\nu}(\tau)=e^{-(\lambda-\mu)\tau}R^1_\tau(\lambda,\mu+\nu)\to\pi_\mu(\tau)$ pointwise by equation~\eqref{S:pf:eq-R}, and $\Psi^f_{\mu+\nu}(\tau)\to\Psi^f_\mu(\tau)$ by (6). Moreover $\pi_{\mu+\nu}\le\pi_\mu$, because the survival probability $R^1_\tau(\lambda,\theta)$ of a birth--death process is non-increasing in its death rate $\theta$ (couple the two processes by thinning the deaths), and $0\le\Psi^f_{\mu+\nu}\le1$. Dominated convergence with the integrable majorant $\pi_\mu$ applies to the numerator and to the denominator.

\medskip
\ref{S:interp-ii-supp} Write $\theta:=\mu+\nu$ and $\hat\pi_{\theta}:=\pi_{\theta}/\int_0^\infty\pi_{\theta}\dd\tau$ for the normalised weight, and let $\rho$ be the function of equation~\eqref{S:eq:sr-unif}. For every $\tau_0>0$ and every $\nu>\lambda-\mu$,
\begin{align}
\bigl|\varphi^f_{FD}(t)-\varphi^f_{SR}(t)\bigr|
&\overset{(1)}{=}\Bigl|\int_0^\infty\bigl(\Psi^f_{\theta}(\tau)-\varphi^f_{SR}(t)\bigr)\,\hat\pi_{\theta}(\tau)\dd\tau\Bigr|\notag\\
&\overset{(2)}{\le}\int_0^{\tau_0}\bigl|\Psi^f_{\theta}(\tau)-\varphi^f_{SR}(t)\bigr|\,\hat\pi_{\theta}(\tau)\dd\tau+\int_{\tau_0}^\infty\bigl|\Psi^f_{\theta}(\tau)-\varphi^f_{SR}(t)\bigr|\,\hat\pi_{\theta}(\tau)\dd\tau\notag\\
&\overset{(3)}{\le}\sup_{\tau\le\tau_0}\rho(\tau)+\int_{\tau_0}^\infty\hat\pi_{\theta}(\tau)\dd\tau\notag\\
&\overset{(4)}{\le}\sup_{\tau\le\tau_0}\rho(\tau)+\frac{e^{-(\theta-\mu)\tau_0}}{1-\lambda/\theta}.\notag
\end{align}
\noindent The justification of these steps is as follows:

\noindent \carola{(1) and (2): Lemma~\ref{S:pf:repr}, the fact that $\hat\pi_\theta$ is a probability density, and the triangle inequality.} \\
(3): on $[0,\tau_0]$ the integrand is bounded by $\rho(\tau)\,\hat\pi_\theta(\tau)$ by equation~\eqref{S:eq:sr-unif}, uniformly in $\nu$, and $\hat\pi_\theta$ integrates to at most $1$. On $[\tau_0,\infty)$ the difference of two probabilities is bounded by $1$. \\
(4): for $\theta>\lambda$, equation~\eqref{S:pf:eq-R} reads $R^1_\tau(\lambda,\theta)=(\theta-\lambda)/(\theta e^{(\theta-\lambda)\tau}-\lambda)$, and since $(\theta-\lambda)e^{(\theta-\lambda)\tau}\le\theta e^{(\theta-\lambda)\tau}-\lambda\le\theta e^{(\theta-\lambda)\tau}$,
\[
\Bigl(1-\frac\lambda\theta\Bigr)e^{-(\theta-\lambda)\tau}\le R^1_\tau(\lambda,\theta)\le e^{-(\theta-\lambda)\tau},
\qquad\text{hence}\qquad
\Bigl(1-\frac\lambda\theta\Bigr)e^{-(\theta-\mu)\tau}\le\pi_{\theta}(\tau)\le e^{-(\theta-\mu)\tau}.
\]
Therefore
\[
\int_{\tau_0}^\infty\hat\pi_{\theta}(\tau)\dd\tau\le\frac{\int_{\tau_0}^\infty e^{-(\theta-\mu)\tau}\dd\tau}{(1-\lambda/\theta)\int_0^\infty e^{-(\theta-\mu)\tau}\dd\tau}=\frac{e^{-(\theta-\mu)\tau_0}}{1-\lambda/\theta}.
\]

\noindent As $\nu\to\infty$ the last term in (4) tends to $0$, so $\limsup_{\nu\to\infty}\bigl|\varphi^f_{FD}(t)-\varphi^f_{SR}(t)\bigr|\le\sup_{\tau\le\tau_0}\rho(\tau)$ for every $\tau_0>0$. Letting $\tau_0\downarrow0$ proves the claim, because $\rho(\tau)\to0$ as $\tau\downarrow0$.
\end{proof}

Part (iii) of Proposition~\ref{prop:fd-interp} of the main text, the strict inequalities $\varphi_{SR}(s)<\varphi_{FD}(s)<\varphi_{PD}(s)$ under the field-of-bullets, is proved there from the explicit form of $\varphi_\theta$.

\subsection{The catalytic load and the finiteness of \texorpdfstring{$\Pi_0$}{Pi0}}\label{S:sec:sr-cascade}

Recall $\Pi_0$ of equation~\eqref{S:eq:Pi0} and $K$ of equation~\eqref{S:eq:K}. With $a_x:=f(d(0,x))-1\ge0$ for $x\ne0$ they read
\[
\Pi_0=\prod_{x\ne0}(1+a_x),\qquad K=\E\Bigl(\sum_{x\ne0}a_x\Bigr).
\]
Since $1+a\le e^{a}$, we have $\Pi_0\le\exp\bigl(\sum_{x\ne0}a_x\bigr)$, so $\Pi_0<\infty$ a.s.\ whenever $K<\infty$.

Lemma~\ref{S:lem:K} computes $K$ from the number of species within a given distance of the randomly chosen species, and shows for the exponential catalyst that $\Pi_0$ is finite when $K$ is.

\begin{lemma}[Computation of $K$]\label{S:lem:K}
Let $f$ be continuous and non-increasing with $f\ge1$, and let $N(z):=\#\{x\ne0:d(0,x)\le2z\}$. Then $\E(N(z))=2\bigl(W(z)-1\bigr)$, and
\[
K=2\int_0^\infty\bigl(f(2z)-1\bigr)\,W'(z)\dd z\in[0,\infty] .
\]
For $f(d)=1+ce^{-d/D}$, $K=\dfrac{2c\lambda}{2/D-(\lambda-\mu)}$ and $\Pi_0<\infty$ a.s.\ if $D<2/(\lambda-\mu)$, and $K=\infty$ otherwise.
\end{lemma}

\begin{proof}
For $x\ge1$, $d(0,x)\le2z$ if and only if $H_1,\dots,H_x\le z$. So the number of leaves to the right of $0$ within distance $2z$ is the number of initial depths $\le z$ in the i.i.d.\ sequence $H_1,H_2,\dots$, which is geometric on $\{0,1,\dots\}$ with $\pr(\cdot\ge k)=\pr(H\le z)^k=(1-1/W(z))^k$ and mean $W(z)-1$. The same holds to the left, giving $\E(N(z))=2(W(z)-1)$. Write $g(d):=f(d)-1$, non-increasing with $g\ge0$. \carola{If $g(2z)$ does not tend to $0$ as $z\to\infty$, then $a_x$ is bounded away from $0$ and both $K$ and the integral in the statement are infinite, so we may assume that $g(2z)\to0$.} Since $a_x=g(d(0,x))=\int_{[d(0,x)/2,\infty)}(-\dd g(2z))$ as a Lebesgue--Stieltjes integral, Tonelli's theorem gives
\[
\sum_{x\ne0}a_x=\int_{(0,\infty)}N(z)\,(-\dd g(2z)),\qquad K=\int_{(0,\infty)}2\bigl(W(z)-1\bigr)(-\dd g(2z)).
\]
If $K<\infty$ then $(W(z)-1)g(2z)\to0$ as $z\to\infty$ (otherwise the integral over $[z,\infty)$ would be bounded below by a positive constant), and integration by parts gives $K=2\int_0^\infty g(2z)W'(z)\dd z$. If the right-hand side is infinite, so is $K$, by the same integration by parts on finite intervals. For the exponential catalyst, $W'(z)=\lambda e^{(\lambda-\mu)z}$ and $g(2z)=ce^{-2z/D}$, and $2c\lambda\int_0^\infty e^{-(2/D-(\lambda-\mu))z}\dd z$ is as stated. If $D<2/(\lambda-\mu)$ then $K<\infty$, hence $\sum_{x\ne0}a_x<\infty$ a.s.\ and $\Pi_0\le\exp(\sum_{x\ne0}a_x)<\infty$ a.s.

\end{proof}

\end{document}